\documentclass[
  aps,
  prx,
  reprint,
  superscriptaddress,
  amsmath,
  amssymb,
  floatfix
]{revtex4-2}

\usepackage[T1]{fontenc}
\usepackage{bm}
\usepackage[hidelinks]{hyperref}
\usepackage{graphicx}

\DeclareMathOperator{\Tr}{Tr}
\DeclareMathOperator{\tr}{tr}
\newcommand{\Id}{I_2}
\newcommand{\G}{\mathcal G}
\newcommand{\Obs}{\mathcal C_{\mathcal O}}
\newcommand{\Dual}{\mathcal D}

\begin{document}

\title{Decoupling Measurement from Sampling: Loop-Trace Estimators for General Space-Time Correlations in Quantum Monte Carlo}
\author{Jiarui Zhao}
\email{jiaruizhao@cuhk.edu.hk}
\affiliation{Department of Physics, The Chinese University of Hong Kong,
Sha Tin, Hong Kong SAR, China}
\date{\today}

\begin{abstract}
Measuring off-diagonal, unequal-time correlations and reduced density
matrices (RDMs) in quantum Monte Carlo (QMC) usually requires modifying
the sampled ensemble (via worms, open cuts, or replicas), coupling
measurement to sampling at the cost of symmetry and statistical
efficiency. We develop the loop-trace estimator (LTE) for stochastic
series expansion simulations with sign-free, nonbranching loop
representations, analytically contracting local insertions into
closed-loop matrix traces to decouple measurement from periodic
partition-function sampling. Combined with exact time slicing, LTE
evaluates general noncommuting multipoint correlators and finite-angle
rotations at a cost linear in the number of insertions, and reconstructs
RDMs directly from closed loops while preserving unit trace, exact
$\mathrm{SU}(2)$ invariance, and translation symmetry. On Heisenberg
chains, LTE matches exact diagonalization for 32-insertion rotation
correlators and 16th-order unequal-time Green's functions obtained from a
single ensemble. At equal sweep counts, translation-averaged LTE achieves substantially
higher RDM precision than loop-improved open-boundary sampling while extracting the mutual information across all separations in a single periodic simulation. At the $(2+1)\mathrm{D}$ $O(3)$ critical point of the Heisenberg
bilayer, LTE resolves unequal-time charge-density and spatial
spin-current three-point functions, confirming parameter-free conformal
Ward-identity scaling and emergent space-time rotational symmetry. On
the same bilayer, direct 12-spin RDM reconstruction resolves the
entanglement spectrum down to relative eigenvalues of $5\times 10^{-5}$,
identifying clear features of the N\'eel Anderson tower, non-rotor critical spectrum,
and an isolated six-triplet band in the rung-singlet phase. Finally, a
local tensor-factorization condition extends LTE to higher-spin,
$\mathrm{SU}(q)$, XXZ, and longitudinal-field models, broadly enabling future studies of multipoint
correlations, criticality, and entanglement.
\end{abstract}

\maketitle

\section{Introduction}
\label{sec:introduction}

Imaginary-time correlation functions provide a central bridge between
lattice Hamiltonians and excitation spectra, critical scaling, and
dynamical response. Yet even at the two-point level, unbiased
measurements of general off-diagonal imaginary-time correlations remain
nontrivial in quantum Monte Carlo (QMC) simulations, while current
questions in strongly correlated matter increasingly demand observables
well beyond this setting. Multipoint space-time correlations probe
non-Gaussian fluctuations, effective interactions, and nonlinear
response~\cite{KuglerLeeVonDelft2021,WanArmitage2019}. At quantum
critical points, they can reveal emergent symmetries and test
conformal field theory (CFT)~\cite{Patil2017,Patil2018}. For example,
conformal symmetry and the Ward identity fix the space-time profile
of the normalized three-point function of two N\'eel fields and the
conserved spin current~\cite{OsbornPetkou1994}. The
reduced density matrix (RDM) provides a complementary window: it encodes
every observable supported on a subsystem, while its entanglement
spectrum~\cite{LiHaldane2008} reveals symmetry-breaking tower-of-states
structures, critical reorganization, and low-energy collective degrees
of freedom~\cite{MetlitskiGrover2011,KolleyEtAl2013,MaoEtAl2026CriticalES}. Finite-angle spin rotations extend the same perspective to
nonlocal probes, generating full counting statistics and defining
disorder operators that diagnose critical fluctuations and symmetry
structure~\cite{KadanoffCeva1971,Song2012,Collura2017,
zhaohigherform2021,WangChengMeng2021,WangEtAl2022Disorder}. These
observables share a common computational demand: accurate, unbiased
evaluation of extended, often noncommuting, off-diagonal insertions
across space and imaginary time.

This measurement problem remains a bottleneck even when the partition
function itself is sign-free and can be sampled efficiently by QMC in
the stochastic series expansion (SSE)
framework~\cite{Sandvik2010Computational}. Existing approaches are
powerful, but they typically encode part of the target observable into
the sampled configuration space. Worm methods introduce worldline discontinuities or defect sectors to
access off-diagonal Green's functions not directly represented by
Hamiltonian vertices even at the two-point level; multi-worm extensions
address higher orders~\cite{Prokofev1998,Gunacker2015,Lingua2018}. Direct
RDM and general-observable schemes instead open imaginary-time boundaries,
embed prescribed insertions in extended ensembles, introduce replicas, or
construct reweighting
paths~\cite{Mao2025RDM,Chincholi2026CDM,TarabungaDing2025,Wang2026BRA,Wang2026GRDM}.
Permutation-matrix expansions offer a distinct route outside standard SSE
loop sampling~\cite{EzzellHen2026}. The common tradeoff is a direct coupling
between what is measured and how configurations are generated. As the number of operators or time slices grows, sector switching,
normalization, and ensemble overlap become increasingly hard to control.
Moreover, incorporating operators with negative or complex matrix
elements, such as $S^y$ or finite-angle rotations, into the sampled
weight can induce a sign or phase problem even when $Z$ is sign-free.
In addition, fixing boundary cuts or operator positions breaks lattice
translation symmetry, preventing translation averaging and requiring
separate simulations for different geometries.
These limitations naturally raise the question of whether measurement
can be decoupled from sampling altogether, allowing general multipoint
imaginary-time correlations and RDMs to be extracted efficiently from a
single unmodified partition-function ensemble.

Loop representations provide a direct answer. In loop algorithms,
local Hamiltonian vertices decompose into pairwise graph connections
forming closed loops of internal spin or color
indices~\cite{EvertzLanaMarcu1993,Sandvik1999,Evertz2003}. Earlier
quantum-cluster and loop-algorithm studies introduced graph-trace
ratios for general operators with explicit off-diagonal two-point
implementations~\cite{BCW1998}, and developed ordered-loop rules for
off-diagonal spin $n$-point correlators~\cite{AG2000}. Building on
this principle, we develop the loop-trace estimator (LTE) as a unified
SSE tensor framework that decouples measurement from periodic
partition-function sampling for both general space-time correlators
and full RDM reconstruction. By analytically summing internal states
along each closed loop, LTE contracts arbitrary complex local matrices
directly into one ordered matrix trace per affected loop, leaving the
loop graphs and Monte Carlo weights unchanged and keeping the sampling
ensemble sign-free even for negative or complex operator insertions.
Combined with Trotter-free time-sliced
SSE~\cite{FlynnEtAl2026TimeSliced}, this allows a single unmodified
periodic ensemble to evaluate general unequal-time correlators of
noncommuting operators and finite-angle rotations on a prescribed time
grid at an $\mathcal O(K)$ contraction cost for $K$ insertions,
avoiding an exponential expansion into elementary spin components.
Crucially, because RDM matrix elements are equal-time products of
local matrix units, the same closed-loop contraction reconstructs an
$N_A$-spin RDM directly on the periodic ensemble without opening
imaginary-time boundaries. On each periodic loop graph, the RDM estimator
has exactly $2^{N_A}$ nonzero entries and preserves both unit trace and
$\mathrm{SU}(2)$ invariance. Periodic boundary conditions allow us to
average over translations and point-group operations that leave the
Hamiltonian invariant. Decoupling measurement from sampling lets us
reconstruct RDMs for multiple subsystem geometries simultaneously
from the same loop graphs.

We demonstrate the accuracy, efficiency, and broad applicability of LTE on
both one- and two-dimensional quantum magnets. On periodic spin-$1/2$
Heisenberg chains, a single unmodified ensemble reproduces exact
diagonalization across $203$ data points covering 32-insertion
noncollinear rotation correlators, same-site noncommuting three-time
correlators, and 16th-order unequal-time Green's functions spanning
five orders of magnitude. For RDM reconstruction at equal Monte Carlo
sweep counts, fixed-subsystem LTE matches the precision of open-boundary
sampling equipped with a loop improved estimator~\cite{Chincholi2026CDM},
with both methods strongly outperforming direct open-boundary
sampling~\cite{Mao2025RDM}. Keeping the periodic ensemble intact gives LTE
two further advantages. Translation averaging improves precision as the
chain length grows at fixed $N_A$. Relative to improved open-boundary
sampling, it reduces the statistical error by $4.6\times$ at $N_A=10$
($L=32$) and by $15.0\times$ at $L=128$ ($N_A=6$). In addition, decoupling
measurement from sampling allows a single periodic simulation to
reconstruct RDMs for multiple subsystem geometries at once. We demonstrate
this by computing the mutual information across all $31$ block separations
of an $L=64$ chain in one run.
 We then apply LTE to the square-lattice Heisenberg bilayer,
whose transition between the N\'eel and rung-singlet phases realizes
the $(2+1)\mathrm{D}$ $O(3)$ quantum critical point. Moving beyond
standard two-point critical probes, we measure both the purely
imaginary unequal-time three-spin charge-density correlator and the
equal-time four-spin spatial spin-current correlator. Normalized by
the order-parameter two-point function, both channels collapse onto the
same parameter-free scaling function predicted by conformal invariance
and the conserved-current Ward identity~\cite{OsbornPetkou1994}, while
their midpoint ratio reproduces the independently determined critical
velocity~\cite{SenSuwaSandvik2015}, directly confirming emergent
three-dimensional Euclidean rotational symmetry. On the same bilayer, reconstructing a $12$-spin RDM on a
$32\times 32\times 2$ lattice from standard periodic simulations
directly resolves the entanglement spectrum across the phase diagram
down to relative eigenvalues of $5\times 10^{-5}$.  Exact
$\mathrm{SU}(2)$ symmetry keeps spin multiplets strictly degenerate
despite finite statistics, cleanly distinguishing the Anderson tower
of states in the N\'eel phase, a non-rotor critical spectrum at the
transition, and an isolated band of six rung-triplet excitations deep
in the rung-singlet phase.

Importantly, the decoupling of measurement from sampling is governed by
the graph structure rather than by $\mathrm{SU}(2)$ symmetry alone. We
establish a sufficient local condition based on a nonnegative
factorization of each Hamiltonian vertex into nonbranching two-leg
tensors, together with an unbiased local breakup assignment for
multi-breakup vertices, which guarantees that internal-index sums
factorize into closed-loop traces without modifying the underlying
sampling updates. Guided by this criterion, we derive explicit
algebraic extensions to longitudinal Zeeman fields, higher-spin
systems, $\mathrm{SU}(q)$ loop models, and anisotropic XXZ
models~\cite{TodoKato2001,Kaul2015,SyljuasenSandvik2002}, as detailed
in Appendix~\ref{app:extensions}.

The rest of the paper is organized as follows.
Section~\ref{sec:methods} formulates LTE in a tensor-network
representation, establishing the exact time-sliced construction for
unequal-time correlators, the closed-loop estimator for
symmetry-preserving RDM reconstruction, and the local factorization
criterion for decoupling measurement from sampling.
Section~\ref{sec:results} presents the exact-diagonalization
benchmarks and RDM efficiency comparison on the one-dimensional
Heisenberg chain, followed by conserved-current CFT tests and
entanglement spectroscopy on the Heisenberg bilayer. Finally,
Sec.~\ref{sec:discussion} discusses the scope, limitations, and
broader outlook of the framework, while Appendix~\ref{app:extensions}
details the algebraic extensions beyond $\mathrm{SU}(2)$-invariant
spin-$1/2$ models.

\section{Methods}
\label{sec:methods}

We first formulate LTE for $\mathrm{SU}(2)$-invariant spin-$1/2$
models with a sign-free, nonbranching SSE loop
representation~\cite{EvertzLanaMarcu1993,Sandvik1999,Evertz2003},
where fixing the graph connectivity leaves every closed loop with two
independent, equally weighted spin states. We begin with the general
$K$-point local-operator observable

\begin{equation}
\begin{aligned}
\Obs
&=\left\langle\mathcal T_\tau
\prod_{a=1}^{K}\widehat O_a(j_a,\tau_a)\right\rangle_\beta\\
&=\frac{1}{Z}\Tr\left[e^{-\beta H}\mathcal T_\tau
\prod_{a=1}^{K}\widehat O_a(j_a,\tau_a)\right],
\end{aligned}
\label{eq:observable}
\end{equation}
where
$\widehat O_a(j_a,\tau_a)=e^{\tau_aH}\widehat O_a(j_a)e^{-\tau_aH}$,
$0\leq\tau_a<\beta$, and site labels may repeat. Operators at the same
space-time point are kept in their prescribed physical order. In the
spin-$1/2$ reference problem, each $\widehat O_a$ is represented by an
arbitrary complex $2\times2$ matrix $O_a$ in the chosen local basis.
Throughout this work, $\widehat O_a$ denotes the Hilbert-space operator,
whereas $O_a$ denotes its local matrix in the chosen basis.

For a bare SSE graph $\G$, write its partition-function contribution as
$W_0(\G)$ and define
\begin{equation}
Z=\sum_{\G}W_0(\G),
\qquad
P_0(\G)=\frac{W_0(\G)}{Z}.
\label{eq:sampling_distribution}
\end{equation}
An observable-dependent contraction $X_{\mathcal O}(\G)$ is defined by
\begin{equation}
\Obs=\left\langle X_{\mathcal O}(\G)\right\rangle_{P_0}.
\label{eq:graph_estimator_average}
\end{equation}
Equations~\eqref{eq:sampling_distribution} and
\eqref{eq:graph_estimator_average} state the separation explicitly. The
Hamiltonian and Monte Carlo updates generate $P_0$, whereas the
observable is evaluated afterward on the sampled graph. The next two
subsections derive this structure in tensor-network language, first for
the bare SSE graph and then for operator-dressed loop contractions.

\subsection{Tensor-network representation of SSE loop graphs}
\label{subsec:loop_review}

We begin with the ordinary partition-function SSE and recast its graph
structure as a contraction of local tensors. We use the
antiferromagnetic spin-$1/2$ Heisenberg model on a bipartite lattice,
\begin{equation}
H=J\sum_{\langle i,j\rangle}\bm S_i\cdot\bm S_j,
\qquad J>0.
\label{eq:heisenberg_reference}
\end{equation}
After the usual bond-energy shift,
\begin{equation}
H=E_0-\sum_b \mathcal B_b,
\qquad
\mathcal B_b=J\left(\frac14-\bm S_i\cdot\bm S_j\right),
\label{eq:hamiltonian_decomposition}
\end{equation}
where $b=(i,j)$ labels a nearest-neighbor bond and $E_0=JN_b/4$ for
$N_b$ bonds. The common factor $e^{-\beta E_0}$ cancels from
normalized expectation values and is omitted below. We continue to use
$Z$ for the partition function with this factor removed.

A conventional sign-free SSE implementation resolves the shifted bond
operator into diagonal and off-diagonal components,
\begin{equation*}
\mathcal B_b=\sum_t H_{b,t},
\end{equation*}
and retains the label $t$ in the sampled operator string. For the tensor
formulation, the sums over the local labels are performed first. At
fixed bond positions,
\begin{equation*}
\sum_{t_1,\ldots,t_n}
\prod_{p=1}^{n}
\langle\alpha_p|H_{b_p,t_p}|\alpha_{p-1}\rangle
=
\prod_{p=1}^{n}
\langle\alpha_p|\mathcal B_{b_p}|\alpha_{p-1}\rangle,
\end{equation*}
so the same SSE expansion can be written directly in terms of the
complete four-leg bond tensor. Expanding the shifted Boltzmann operator gives
\begin{equation}
\begin{aligned}
Z
&=\sum_{n=0}^{\infty}\frac{\beta^n}{n!}
\sum_{b_1,\ldots,b_n}
\sum_{\alpha_0,\ldots,\alpha_{n-1}}\\
&\qquad\times
\prod_{p=1}^{n}
\langle\alpha_p|\mathcal B_{b_p}|\alpha_{p-1}\rangle,
\end{aligned}
\label{eq:sse_expansion}
\end{equation}
where $\alpha_p$ is a many-body $S^z$-basis state and
$\alpha_n=\alpha_0$ closes the thermal trace.

In the physical spin basis, the shifted bond operator is the singlet
projector,
\begin{equation}
\mathcal B_b=J|s_{ij}\rangle\langle s_{ij}|,
\label{eq:shifted_bond_projector}
\end{equation}
where
\begin{equation}
|s_{ij}\rangle=\frac{1}{\sqrt2}
\left(|\uparrow_i\downarrow_j\rangle-|\downarrow_i\uparrow_j\rangle\right)
=\frac{1}{\sqrt2}\sum_{\alpha,\beta}
E_{\alpha\beta}|\alpha_i\rangle|\beta_j\rangle,
\label{eq:singlet_state_tensor}
\end{equation}
and
\begin{equation}
E=\begin{pmatrix}0&1\\-1&0\end{pmatrix}=i\sigma_y,
\qquad
E^{\mathsf T}=E^{-1}=-E.
\label{eq:singlet_tensor}
\end{equation}
The four-leg matrix element factorizes into a pair of two-leg tensors,
\begin{equation}
\langle\alpha'\beta'|\mathcal B_b|\alpha\beta\rangle
=\frac{J}{2}E_{\alpha'\beta'}E_{\alpha\beta}.
\label{eq:bond_tensor_factorization}
\end{equation}

Because $\mathcal B_b$ acts only on sites $i$ and $j$, its many-body
matrix element is
\begin{equation}
\langle\bm\sigma'|\mathcal B_b|\bm\sigma\rangle
=
\frac{J}{2}
E_{\sigma_i'\sigma_j'}
E_{\sigma_i\sigma_j}
\prod_{k\neq i,j}
\delta_{\sigma_k'\sigma_k}.
\label{eq:manybody_bond_tensor}
\end{equation}
The two $E$ tensors connect the outgoing and incoming legs of the bond
vertex, respectively, while all spectator sites propagate through
identity tensors. Each Hamiltonian event therefore contributes a scalar
factor $J/2$ and a network of two-leg connections.

For a fixed set of bond events, the scalar factors separate from the
remaining index network,
\begin{equation}
w(\G)=\frac{\beta^n}{n!}\prod_{v=1}^{n}w_v,
\qquad w_v=\frac{J_{b_v}}{2},
\label{eq:graph_weight}
\end{equation}
where $w_v=J/2$ for the uniform model and $w_v=J_{b_v}/2$ for
bond-dependent couplings. The remaining network contains only two-leg
Hamiltonian connections and identity propagation tensors. Every
internal index is shared by exactly two tensors, and the periodic
imaginary-time boundary closes the network into disjoint paths,
\begin{equation}
\G=\{\ell_1,\ell_2,\ldots,\ell_{N_\ell}\}.
\label{eq:graph_loops}
\end{equation}
The graph also includes vertical loops on sites untouched by the operator string.

Choose an orientation on each closed path. With the leg convention of
Eq.~\eqref{eq:bond_tensor_factorization}, a turn from forward to
backward imaginary-time propagation is represented by
$E^{\mathsf T}=E^{-1}$, and the reverse turn by $E$. The two turns
alternate around a closed loop. Hence $U_\ell^{(0)}=\Id$, including for
an untouched vertical loop, and $\tr U_\ell^{(0)}=2$. Consequently,
\begin{equation}
Z=\sum_{\G}w(\G)
\prod_{\ell\in\G}\tr U_\ell^{(0)}
=\sum_{\G}w(\G)\,2^{N_\ell(\G)}.
\label{eq:loop_partition}
\end{equation}
Equivalently, $\tr\Id=2$ sums the two independently assignable spin
states of a loop. This factorization is the basis of LTE: local
operator insertions leave the scalar graph weight $w(\G)$ unchanged and
modify only the contractions along the loops that contain them.

\subsection{Loop-trace estimator}
\label{subsec:loop_estimator}

\begin{figure}[t]
\centering
\includegraphics[width=\columnwidth]{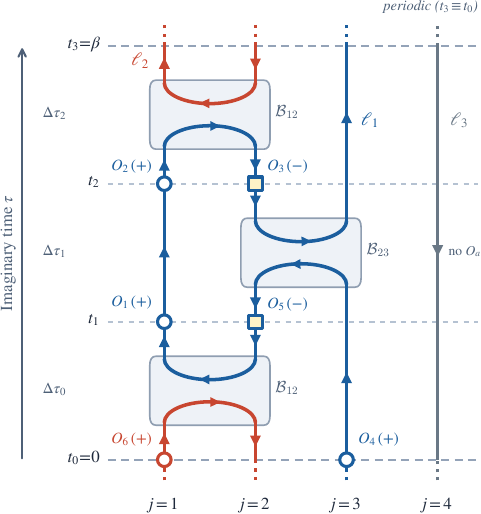}
\caption{Space-time loop-trace construction.
A four-site SSE graph is divided into three propagation intervals, with
six local insertions on the boundaries. The graph contains three closed
loops. Following $\ell_1$ (blue) from $O_1$ gives the raw tensor product
$E O_5^{\mathsf T}E^{-1}O_4E O_3^{\mathsf T}E^{-1}O_2O_1$ and the
normalized contribution is one half of the trace of this product. Loop $\ell_2$ (red)
crosses only $O_6$ and contributes $\frac12\tr O_6$, whereas the
untouched loop $\ell_3$ (gray) contributes $\frac12\tr\Id=1$. The
labels $+$ and $-$ denote forward and backward local traversal. The
singlet-turn tensors are absorbed into the effective crossing matrices
of Eq.~\eqref{eq:crossing_rules}. Matrix order follows loop traversal,
not global imaginary-time order.}
\label{fig:lte-schematic}
\end{figure}

We next fix the sampled Hamiltonian graph and modify only its internal
index contraction. Figure~\ref{fig:lte-schematic} shows a four-site loop
graph with six local insertions. The boundaries
$t_0=0<t_1<t_2<t_3=\beta$ define three intervals,
$\Delta\tau_0=t_1-t_0$, $\Delta\tau_1=t_2-t_1$, and
$\Delta\tau_2=\beta-t_2$. The lower and upper $\mathcal B_{12}$ vertices and the central
$\mathcal B_{23}$ vertex generate the loops $\ell_1,\ell_2,\ell_3$,
with $\ell_3$ an untouched vertical loop at $j=4$.

The graph in Fig.~\ref{fig:lte-schematic} represents
the six-point thermal correlation function
\begin{equation}
\begin{aligned}
C_6
&=
\big\langle
\widehat O_2(t_2)\widehat O_3(t_2)
\widehat O_1(t_1)\widehat O_5(t_1)
\widehat O_6(t_0)\widehat O_4(t_0)
\big\rangle_\beta\\
&=
\frac{1}{Z}\Tr\big[
e^{-\Delta\tau_2H}\widehat O_2\widehat O_3
e^{-\Delta\tau_1H}\widehat O_1\widehat O_5
e^{-\Delta\tau_0H}\widehat O_6\widehat O_4
\big].
\end{aligned}
\label{eq:six_point_corr}
\end{equation}
Here the hatted symbols denote Hilbert-space operators; the corresponding
local matrices are denoted by $O_a$ in the contractions below. Operators
on a common time slice act on distinct sites and therefore commute.

Each propagation factor is expanded independently and exactly,
\begin{equation}
\begin{aligned}
e^{-\Delta\tau_sH}
={}&e^{-\Delta\tau_sE_0}
\sum_{n_s=0}^{\infty}\frac{(\Delta\tau_s)^{n_s}}{n_s!}
\sum_{b_{s,1},\ldots,b_{s,n_s}}\\
&\times
\mathcal B_{b_{s,n_s}}\cdots\mathcal B_{b_{s,1}}.
\end{aligned}
\label{eq:interval_expansion}
\end{equation}
The interval factors $e^{-\Delta\tau_sE_0}$ combine into the omitted
constant $e^{-\beta E_0}$. A fixed interval-resolved graph $\G_\tau$
then carries the scalar weight
\begin{equation}
w_\tau(\G_\tau)=
\left[\prod_{s=0}^{2}\frac{(\Delta\tau_s)^{n_s}}{n_s!}\right]
\left[\prod_v w_v\right].
\label{eq:six_point_graph_weight}
\end{equation}
The remaining sums are contractions over the internal spin indices.

Consider first the graph in Fig.~\ref{fig:lte-schematic}. The arrows fix
a traversal orientation for each loop. A local operator has the
canonical tensor orientation
\begin{equation}
(O_a)_{s_a^{\mathrm{out}}s_a^{\mathrm{in}}}
=\langle s_a^{\mathrm{out}}|O_a|s_a^{\mathrm{in}}\rangle,
\label{eq:operator_tensor_orientation}
\end{equation}
where $s_a^{\mathrm{in}}$ and $s_a^{\mathrm{out}}$ are the indices immediately
below and above the insertion. In a loop contraction, the first matrix
index is outgoing and the second incoming. A forward crossing therefore
reads $O_a$, whereas a backward crossing exchanges the two indices and
reads $O_a^{\mathsf T}$. With the convention of
Eq.~\eqref{eq:bond_tensor_factorization}, forward-to-backward and
backward-to-forward turns read $E^{-1}$ and $E$, respectively. Matrices
encountered later along the traversal multiply from the left.

For loop $\ell_1$, choose $O_1$ as the base point and follow the blue
arrow. The insertion-only event list is
\begin{equation}
\mathcal L_1=[(1,+),(2,+),(3,-),(4,+),(5,-)].
\label{eq:example_event_list}
\end{equation}
The full sequence of two-leg tensors encountered along the loop is
\begin{equation*}
O_1,\ O_2,\ E^{-1},\ O_3^{\mathsf T},\ E,\
O_4,\ E^{-1},\ O_5^{\mathsf T},\ E.
\end{equation*}
The closed index contraction is therefore
\begin{equation}
\widetilde w_{\ell_1}
=\tr\!\left[
E O_5^{\mathsf T}E^{-1}O_4
E O_3^{\mathsf T}E^{-1}O_2O_1
\right]
\equiv\tr U_{\ell_1,\mathrm{raw}}^{(\mathcal O)}.
\label{eq:example_loop_trace}
\end{equation}
Loop $\ell_2$ follows the red arrow and crosses only $O_6$ in the
positive imaginary-time direction. Loop $\ell_3$ contains no
insertion. Their contractions are
\begin{equation}
\widetilde w_{\ell_2}=\tr O_6,
\qquad
\widetilde w_{\ell_3}=\tr\Id=2.
\label{eq:single_insertion_trace}
\end{equation}
Since the three loops share no internal indices, the complete
fixed-graph contribution is the product
\begin{equation}
\begin{aligned}
\mathcal W_6(\G_\tau)
={}&w_\tau(\G_\tau)
\tr U_{\ell_1,\mathrm{raw}}^{(\mathcal O)}\\
&\times\tr O_6\,\tr\Id.
\end{aligned}
\label{eq:example_graph_contraction}
\end{equation}
The corresponding bare graph contains the same three loops and has
weight $w_\tau(\G_\tau)2^3$.

For a general paired graph, choose an arbitrary base point and
orientation on each loop $\ell$, and enumerate
all two-leg tensors encountered during the traversal as
$X_{\ell,1},\ldots,X_{\ell,r_\ell}$. For event $k$, let
$s_{k-1}$ and $s_k$ denote its incoming and outgoing loop indices and
define the matrix element as
$(X_{\ell,k})_{s_k s_{k-1}}$. The event matrix is $\Id$ for ordinary
propagation, $E^{-1}$ or $E$ for the two orientations of a singlet
turn, and $O_a$ or $O_a^{\mathsf T}$ for positive or negative
imaginary-time crossings of a local operator. Periodic closure imposes
$s_{r_\ell}=s_0$, so
\begin{equation}
\begin{aligned}
\widetilde w_\ell
&=\sum_{s_0,\ldots,s_{r_\ell-1}}
\prod_{k=1}^{r_\ell}(X_{\ell,k})_{s_k s_{k-1}}\\
&=\tr\!\left[X_{\ell,r_\ell}\cdots X_{\ell,1}\right]
\equiv\tr U_{\ell,\mathrm{raw}}^{(\mathcal O)}.
\end{aligned}
\label{eq:loop_spin_sum}
\end{equation}
Different loops contain disjoint index sets. The unnormalized numerator with the prescribed insertions factorizes as
\begin{equation}
Z_{\mathcal O}=\sum_{\G_\tau}w_\tau(\G_\tau)
\prod_{\ell\in\G_\tau}
\tr U_{\ell,\mathrm{raw}}^{(\mathcal O)}.
\label{eq:inserted_partition}
\end{equation}
Dividing by the bare contraction of each loop gives
\begin{equation}
\Obs=
\left\langle
\prod_{\ell\in\G_\tau}
\frac{\tr U_{\ell,\mathrm{raw}}^{(\mathcal O)}}
{\tr U_\ell^{(0)}}
\right\rangle_{\mathrm{SSE}}.
\label{eq:loop_trace_ratio}
\end{equation}
Here and below,
$\langle\cdots\rangle_{\mathrm{SSE}}\equiv
\langle\cdots\rangle_{P_0}$ for the reference model.
Changing the base point cyclically permutes the product. Reversing the
orientation reverses the order and transposes each two-leg tensor, so
the raw product becomes its transpose up to a cyclic permutation. The
trace is invariant under both choices.

Equation~\eqref{eq:loop_spin_sum} can be evaluated with every $E$
tensor explicit, or simplified by absorbing the singlet turns into
reverse-oriented segments. Because each backward-traversed insertion
appears inside $E O^{\mathsf T}E^{-1}$, we define the effective
crossing matrix
\begin{equation}
M(O,\epsilon)=
\begin{cases}
O, & \epsilon=+1,\\[2pt]
\Dual(O)\equiv E O^{\mathsf T}E^{-1}, & \epsilon=-1,
\end{cases}
\label{eq:crossing_rules}
\end{equation}
where $\epsilon=\pm 1$ is the local imaginary-time traversal
direction. For several insertions on the same reverse-oriented
segment, inserting $E^{-1}E=\Id$ between adjacent transposed matrices
gives $\Dual(AB)=\Dual(B)\Dual(A)$, preserving their physical order;
Eq.~\eqref{eq:crossing_rules} applies directly to arbitrary local
matrices, including noninvertible operators such as $S^\pm$.

After this compression, each loop $\ell$ carrying $m_\ell$ insertions
reduces to the ordered product
$U_\ell^{(\mathcal O)}=M_{\ell,m_\ell}\cdots M_{\ell,1}$ (for example,
Eq.~\eqref{eq:example_loop_trace} for $\ell_1$ in
Fig.~\ref{fig:lte-schematic} simplifies to
$U_{\ell_1}^{(\mathcal O)}=\Dual(O_5)O_4\Dual(O_3)O_2O_1$). Since
$U_\ell^{(0)}=\Id$ and $\tr U_\ell^{(0)}=2$ in the singlet-loop
representation, Eq.~\eqref{eq:loop_trace_ratio} becomes
\begin{equation}
\Obs=
\left\langle
\prod_{\ell\in\G_\tau}\frac12\tr U_\ell^{(\mathcal O)}
\right\rangle_{\mathrm{SSE}}.
\label{eq:loop_estimator}
\end{equation}

In this singlet-loop representation, the estimator preserves global
$\mathrm{SU}(2)$ symmetry graph by graph. For any
$u\in\mathrm{SU}(2)$ in the local spin-$1/2$ representation, the singlet
tensor satisfies
$\Dual(u)=Eu^{\mathsf T}E^{-1}=u^\dagger=u^{-1}$, so
$\Dual(AB)=\Dual(B)\Dual(A)$ gives
$\Dual(uOu^\dagger)=u\,\Dual(O)\,u^\dagger$. Under the common rotation
$O_a\mapsto uO_au^\dagger$ of all local insertions, every crossing matrix
transforms by the same conjugation,
$M(O_a,\epsilon)\mapsto uM(O_a,\epsilon)u^\dagger$. Consequently,
$U_\ell^{(\mathcal O)}\mapsto uU_\ell^{(\mathcal O)}u^\dagger$, and every
single-graph trace $\tr U_\ell^{(\mathcal O)}$ is strictly invariant.

\subsection{Implementation and exact time slicing}
\label{subsec:implementation}
\label{subsec:imaginary_time}

For unequal-time measurements, we use exact time-sliced
SSE~\cite{FlynnEtAl2026TimeSliced} and partition imaginary time into
$N_\tau$ intervals with boundaries
\begin{equation}
0=t_0<t_1<\cdots<t_{N_\tau}=\beta,
\qquad
\Delta\tau_s=t_{s+1}-t_s,
\label{eq:time_boundaries}
\end{equation}
chosen so that every desired insertion time coincides with a boundary.
The factorization
\begin{equation}
e^{-\beta H}=e^{-\Delta\tau_{N_\tau-1}H}\cdots e^{-\Delta\tau_0H}
\label{eq:time_factorization}
\end{equation}
is exact and introduces no Trotter error. Expanding each factor
independently as in Eq.~\eqref{eq:interval_expansion} gives the complete
scalar weight of an interval-resolved graph,
\begin{equation}
w_\tau(\G_\tau)
=
\left[
\prod_{s=0}^{N_\tau-1}
\frac{(\Delta\tau_s)^{n_s}}{n_s!}
\right]
\prod_{v=1}^{n}w_v,
\qquad
n=\sum_{s=0}^{N_\tau-1}n_s.
\label{eq:sliced_coefficient}
\end{equation}
Here $w_v$ is the scalar weight of Hamiltonian event $v$, as in
Eq.~\eqref{eq:graph_weight}. Uniform slices define a regular time grid,
whereas unequal slices accommodate any prescribed finite set of
measurement times. In a fixed-length implementation, the operator string
in interval $s$ is padded with $L_s-n_s$ identity operators to a cutoff
length $L_s$. Dividing Eq.~\eqref{eq:sliced_coefficient} by the
$\binom{L_s}{n_s}=L_s!/[n_s!(L_s-n_s)!]$ equivalent placements of the
$n_s$ Hamiltonian events among the $L_s$ slots gives the scalar weight
of each padded graph,
\begin{equation}
w_\tau^{\mathrm{pad}}(\G_\tau)
=
\left[
\prod_{s=0}^{N_\tau-1}
\frac{(\Delta\tau_s)^{n_s}(L_s-n_s)!}{L_s!}
\right]
\prod_{v=1}^{n}w_v.
\label{eq:sliced_padded_weight}
\end{equation}
The cutoffs $L_s$ are increased dynamically during equilibration until
the probability of reaching them is negligible. Composite Hamiltonian
terms, when present, remain single events assigned to one interval.

To illustrate the sampling updates, consider the reference spin-$1/2$
antiferromagnetic Heisenberg model on a bipartite lattice
[Eq.~\eqref{eq:hamiltonian_decomposition}]. In the Marshall-rotated
sampling basis (obtained by a $\pi$ rotation about the $z$ axis on one
sublattice), the matrix representation of each shifted bond operator
decomposes into diagonal and off-diagonal parts,
$\mathcal B_b = H_{b,1} + H_{b,2}$, with
$H_{b,1}=J(\frac14-S_i^zS_j^z)$ and
$H_{b,2}=\frac{J}{2}(S_i^+S_j^-+S_i^-S_j^+)$, so every allowed vertex
matrix element equals $J/2$. Each Monte Carlo sweep alternates a
diagonal update with an operator-loop update~\cite{Sandvik2019SSE}.
In the diagonal update, the padded strings are scanned interval by
interval, using the corresponding $\Delta\tau_s$, $n_s$, and $L_s$,
while the propagated many-body $S^z$-basis state $|\alpha\rangle$ is
carried continuously across the slice boundaries. Whenever an
off-diagonal vertex $H_{b,2}$ is encountered, it is left unchanged and
applied to $|\alpha\rangle$. At an identity slot, a bond $b$ is drawn
uniformly from the $N_b$ bonds and inserting $H_{b,1}$ is accepted with
Metropolis probability $P_{\mathrm{ins}}(s)$; at a diagonal vertex
$H_{b,1}$, removal to an identity slot is accepted with probability
$P_{\mathrm{rem}}(s)$, where
\begin{equation}
\begin{aligned}
P_{\mathrm{ins}}(s)
&=\min\!\left[
1,\;
\frac{N_b\,\Delta\tau_s\,\langle\alpha|H_{b,1}|\alpha\rangle}
     {L_s - n_s}
\right],\\
P_{\mathrm{rem}}(s)
&=\min\!\left[
1,\;
\frac{L_s - n_s + 1}
     {N_b\,\Delta\tau_s\,\langle\alpha|H_{b,1}|\alpha\rangle}
\right].
\end{aligned}
\label{eq:diagonal_update_probabilities}
\end{equation}
Here $\langle\alpha|H_{b,1}|\alpha\rangle = J/2$ for antiparallel spins
on bond $b$ and vanishes otherwise.

The subsequent loop update skips all identity slots and links the
remaining bond vertices into one global linked-vertex structure
spanning all intervals and closed through the periodic boundary at
$\beta$. Vertical links connect successive vertices on each site, while
the two incoming legs and the two outgoing legs of every bond vertex
are paired horizontally, decomposing the configuration into closed,
nonbranching loops, including untouched vertical worldlines. Because
all allowed diagonal and off-diagonal vertex states carry the same
matrix element $J/2$, flipping all spins along any loop preserves the
configuration weight while interchanging $H_{b,1}\leftrightarrow H_{b,2}$
at every vertex where only one of the two horizontal pairs is flipped.
Each loop is therefore flipped independently with probability $1/2$,
updating both the spin configuration and vertex types across all
intervals without altering the bond sequence $\{b_p\}$ or the interval
expansion orders $\{n_s\}$.

This update structure explains why SSE sampling distinguishes diagonal
from off-diagonal vertices whereas the loop representation and LTE do
not. The Markov chain evolves a spin-colored configuration in the $S^z$
basis: during the diagonal update, only $H_{b,1}$ can be inserted or
removed without breaking worldline spin continuity, while the loop
update alters spin colors and interconverts $H_{b,1}$ and $H_{b,2}$ at
fixed bond positions. Splitting $\mathcal B_b=H_{b,1}+H_{b,2}$ is thus
an algorithmic device for sampling. For measurement, the operator-type
labels and explicit spin colors are analytically marginalized: summing
over the local labels reconstructs the unsplit bond operators
$\mathcal B_{b_p}$ (Sec.~\ref{subsec:loop_review}), while summing over
the internal loop colors produces the uncolored loop contraction.
Because diagonal and off-diagonal vertex states share the same local
pairing topology, the uncolored loop graph $\G_\tau$ retains no
distinction between them, and all compatible diagonal and off-diagonal
spin histories are instead summed analytically inside each closed-loop
trace. Measurement insertions therefore affect neither the
Hamiltonian-string weights nor the update acceptance probabilities.

At measurement, LTE places the prescribed local matrices on the
selected slice boundaries and identifies the loops in $\G_\tau$ passing
through those space-time points. Each affected loop $\ell$ is assigned
a deterministic base point and orientation, for example by starting
from its first insertion in a fixed global ordering, and its crossing
events are recorded as
\begin{equation}
\mathcal L_\ell=
[(a_{\ell,1},\epsilon_{\ell,1}),\ldots,
(a_{\ell,m_\ell},\epsilon_{\ell,m_\ell})],
\label{eq:multitime_list}
\end{equation}
where $a$ identifies the site, imaginary time, and local matrix, and
$\epsilon=\pm1$ specifies the local traversal direction. Multiple
insertions on the same site are kept as distinct events, coincident
noncommuting insertions are stored in their prescribed physical order,
and insertions on distinct sites at the same time commute. Initializing
$U_\ell=\Id$ and traversing the event list via
\begin{equation}
U_\ell\leftarrow
M(O_{a_{\ell,k}},\epsilon_{\ell,k})U_\ell,
\qquad k=1,\ldots,m_\ell,
\label{eq:multitime_accumulation}
\end{equation}
gives the single-graph estimator as the product of $\frac12\tr U_\ell$
over the affected loops, with Hamiltonian turns already absorbed into
$M(O,\epsilon)$ [Eq.~\eqref{eq:crossing_rules}]. Once the lists are
constructed, contracting $K$ nontrivial spin-$1/2$ insertions costs
$\mathcal O(K)$, independent of the operator-string length, and the
same lists can be reused for different local matrices, rotation angles,
and axes at the same insertion points.

\begin{figure*}[t]
\centering
\includegraphics[width=\textwidth]{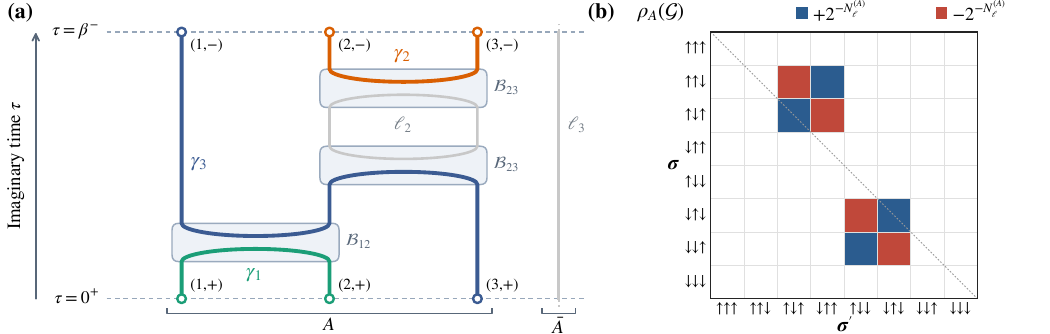}
\caption{Graph-wise RDM reconstruction in LTE for the
subsystem $A=\{1,2,3\}$ on a four-site periodic graph.
(a)~Cutting the single intersecting loop $\ell_1$ ($N_\ell^{(A)}=1$) at the
measurement slice divides it into $N_A=3$ independent open segments
$\gamma_1,\gamma_2,\gamma_3$ pairing the six boundary endpoints
$(j,\pm)\in\partial_A\G$; the internal loop $\ell_2$ and environment line
$\ell_3$ on $\bar{A}=\{4\}$ are shown in light gray.
(b)~Resulting sparse single-graph estimator $\rho_A(\G)$ in the
$S^z$-ordered basis. The $2^3=8$ nonzero entries have magnitude
$2^{-N_\ell^{(A)}}=1/2$ and lie within fixed-$S^z$ blocks: the two diagonal
entries sum to $\Tr\rho_A(\G)=1$, whereas the asymmetric off-diagonal entries
illustrate that $\rho_A(\G)$ is non-Hermitian before ensemble averaging.}

\label{fig:rdm_reconstruction}
\end{figure*}

\subsection{Reduced density matrix reconstruction}

For a subsystem $A$ of $N_A$ spins, the reduced density matrix
$\rho_A = Z^{-1}\Tr_{\bar A}e^{-\beta H}$ has matrix elements
\begin{equation}
\begin{aligned}
(\rho_A)_{\bm\sigma,\bm\sigma'}
&= \langle\bm\sigma|\rho_A|\bm\sigma'\rangle \\
&= \left\langle
\prod_{j\in A} |\sigma'_j\rangle\langle\sigma_j|
\right\rangle_\beta,
\end{aligned}
\label{eq:obs_rdm}
\end{equation}
where $\bm\sigma=(\sigma_j)_{j\in A}$ and $\bm\sigma'=(\sigma'_j)_{j\in A}$
label the row and column spin configurations on $A$, respectively. In
open-boundary RDM sampling (OB-RDM)~\cite{Mao2025RDM}, each sampled
configuration supplies one boundary pair $(\bm\sigma,\bm\sigma')$ and
increments a single entry among the $4^{N_A}$ matrix elements, although a
loop improved estimator can also average over open-segment spin
assignments on the fixed cut~\cite{Chincholi2026CDM}. By contrast, LTE evaluates the local matrix-unit
insertions $|\sigma'_j\rangle\langle\sigma_j|$ on an ordinary periodic SSE
graph $\G$ and analytically sums over the compatible loop-spin assignments.
Let $\G_A$ denote the set of $N_\ell^{(A)}$ loops intersecting $A$ on the
measurement slice. The graph-wise estimator reads
\begin{equation}
[\rho_A(\G)]_{\bm\sigma,\bm\sigma'}
=
\prod_{\ell\in\G_A}
\frac{1}{2}\tr U_\ell^{(\bm\sigma,\bm\sigma')},
\label{eq:graph_rdm_estimator}
\end{equation}
where $U_\ell^{(\bm\sigma,\bm\sigma')}$ is the ordered product of crossing
matrices encountered along loop $\ell$.

The nonzero entries of $\rho_A(\G)$ follow directly from the loop connectivity
without testing all $4^{N_A}$ index pairs. As shown in Fig.~\ref{fig:rdm_reconstruction}, cutting $\G$ at the $N_A$ equal-time insertions
produces $2N_A$ boundary endpoints, $\partial_A\G=\{(j,-),(j,+):j\in A\}$,
where $(j,-)$ lies immediately before the measurement slice and is fixed to
$\sigma_j$, while $(j,+)$ lies immediately after the slice and is fixed to
$\sigma'_j$. Cutting each loop $\ell\in\G_A$ at its $m_\ell$ crossings divides it into
$m_\ell$ open segments, yielding $\sum_{\ell\in\G_A} m_\ell = N_A$ open
segments $\gamma_1,\ldots,\gamma_{N_A}$ in total. Each segment
$\gamma_r=(p_r,q_r)$ pairs two boundary endpoints $p_r,q_r\in\partial_A\G$,
which may lie on the same side or on opposite sides of the measurement slice.
Contracting the identity and singlet connection tensors
along $\gamma_r$ defines a $2\times 2$ amplitude matrix $T_r$, which in the
reference spin-$1/2$ representation is a signed permutation matrix. Choosing a
spin $s_r\in\{\uparrow,\downarrow\}$ at $p_r$ therefore uniquely selects a
single spin $\widetilde s_r$ at $q_r$ satisfying
\begin{equation}
(T_r)_{\widetilde s_r s_r} \in \{+1,-1\},
\label{eq:rdm_segment_constraint}
\end{equation}
which simultaneously supplies the corresponding sign factor. Because the $N_A$
segment spins $(s_1,\ldots,s_{N_A})\in\{\uparrow,\downarrow\}^{N_A}$ are
independent, each assignment fixes all $2N_A$ boundary indices and determines
one compatible pair $(\bm\sigma,\bm\sigma')$. Each periodic graph
therefore yields exactly $2^{N_A}$ nonzero matrix elements before
Hermitian symmetrization.

For a prescribed pair $(\bm\sigma,\bm\sigma')$, each loop $\ell\in\G_A$ is
either incompatible (giving a vanishing trace) or compatible, in which case the
matrix-unit insertions uniquely fix the spin states along all segments of
$\ell$. Its unnormalized trace then has unit magnitude instead of the bare
weight $\tr\Id=2$, so every compatible entry satisfies
\begin{equation}
\left|[\rho_A(\G)]_{\bm\sigma,\bm\sigma'}\right|
=
2^{-N_\ell^{(A)}},
\label{eq:rdm_entry_magnitude}
\end{equation}
with its sign given by $\prod_{r=1}^{N_A}(T_r)_{\widetilde s_r s_r}$, while all
incompatible entries vanish. In particular, setting $\bm{\sigma}'=\bm{\sigma}$ glues the cuts back
into the original $N_\ell^{(A)}$ loops, yielding $2^{N_\ell^{(A)}}$
compatible diagonal entries, each equal to $+2^{-N_\ell^{(A)}}$.
Consequently, $\Tr\rho_A(\G)=1$ holds identically on every graph,
guaranteeing that the Monte Carlo average is automatically normalized
without requiring a separate normalization step or ratio estimator.
Furthermore, the graph-wise $\mathrm{SU}(2)$ invariance established in
Sec.~\ref{subsec:loop_estimator} carries over directly to $\rho_A(\G)$.
By linearity of the matrix-unit expansion, any equal-time product operator
$\widehat X_A=\bigotimes_{j\in A}\widehat O_j$ satisfies
$\Tr_A[\rho_A(\G)\widehat X_A]
=\prod_{\ell\in\G_A}\frac12\tr U_\ell^{(\mathcal O)}$.
Because the right-hand side is invariant under a common rotation
$O_j\mapsto uO_ju^\dagger$ ($u\in\mathrm{SU}(2)$) on all sites $j\in A$,
and product operators span the operator space on $A$, every graph satisfies
\begin{equation}
U_A(u)\,\rho_A(\G)\,U_A^\dagger(u)=\rho_A(\G),
\qquad
U_A(u)=\bigotimes_{j\in A}u_j,
\label{eq:graph_rdm_su2}
\end{equation}
where $u_j$ denotes the same rotation $u$ acting on site $j$.
Equivalently, $\rho_A(\G)$ is the normalized partial trace over $\bar A$ of
the ordered $\mathrm{SU}(2)$-invariant bond-operator product
$\mathcal B_{b_n}\cdots\mathcal B_{b_1}$ associated with the uncolored graph
$\G$. A single-graph estimate $\rho_A(\G)$ is nevertheless generally neither
Hermitian nor positive semidefinite because the bond projectors do not
mutually commute. The exact ensemble average is Hermitian and positive
semidefinite, while Hermiticity at finite statistics can be enforced without
bias by symmetrizing the raw Monte Carlo estimate as
$\frac{1}{2}[\hat\rho_A^{\mathrm{raw}}+
(\hat\rho_A^{\mathrm{raw}})^\dagger]$. Because
Eq.~\eqref{eq:graph_rdm_su2} is preserved by both averaging and Hermitian
symmetrization, the finite-sample Hermitian estimate $\hat\rho_A$ remains
strictly $\mathrm{SU}(2)$ invariant, and its eigenvalues occur in complete
$(2S_A+1)$-fold spin multiplets.

Because the partition-function ensemble remains periodic and preserves
lattice symmetries, the same graph can be reused for all translated copies
of $A$ and for multiple subsystem geometries simultaneously. For a
periodic chain of length $L$, accumulating all translations yields
$L\,2^{N_A}$ statistically correlated nonzero matrix-element contributions
per sampled graph before repeated entries are combined. In a fixed-cut
open-boundary ensemble, extending the measurement to all translations and
multiple cuts on the same graphs requires an additional step such as
reweighting.

\subsection{Conditions for separating measurement from sampling}
\label{subsec:scope_extensions}

A sufficient condition for separating measurement from sampling can be
stated directly in terms of the local tensors of the time-sliced
partition-function expansion. For each event $v$, let $\mathcal B_v$
denote the local Hamiltonian operator assigned to that event, with
$\mathcal B_v=\mathcal B_{b_v}$ in the reference model. Let
$\bm\lambda_v=(\lambda_{v,1},\lambda_{v,2}, \lambda_{v,3},\lambda_{v,4})$
denote its four local indices in the chosen sampling basis. We require
the four-leg matrix element $\mathcal B_v(\bm\lambda_v)$ to admit an
exact decomposition
\begin{equation}
\begin{aligned}
\mathcal B_v(\bm\lambda_v)
&=
\sum_{\kappa\in\mathcal K_v}
q_\kappa(\bm\lambda_v),\\
q_\kappa(\bm\lambda_v)
&=
w_\kappa\,
X^{(\kappa)}_{
\lambda_{v,a_\kappa}\lambda_{v,b_\kappa}}
Y^{(\kappa)}_{
\lambda_{v,c_\kappa}\lambda_{v,d_\kappa}}
\geq 0,
\qquad
w_\kappa>0.
\end{aligned}
\label{eq:general_vertex_factorization}
\end{equation}
Here $\kappa$ specifies a nonbranching local breakup with positive
scalar weight $w_\kappa$, partitioning the four legs into the ordered
pairs $(a_\kappa,b_\kappa)$ and $(c_\kappa,d_\kappa)$ with assigned
two-leg tensors $X^{(\kappa)}$ and $Y^{(\kappa)}$, respectively. The
set $\mathcal K_v$ contains all nonzero-weight breakups whose sum
reconstructs $\mathcal B_v(\bm\lambda_v)$. The condition
$q_\kappa(\bm\lambda_v)\geq 0$ is imposed in the sampling basis and
ensures that the local breakup probabilities introduced below are well
defined. Multispin interactions fit the same construction when all their
legs admit an analogous decomposition into disjoint two-leg tensors.

After assigning one breakup $\kappa_v$ to every vertex, the two-leg
connections join along imaginary time to form a set of disjoint,
nonbranching closed loops $\G$. The scalar time-sliced weight in
Eq.~\eqref{eq:sliced_coefficient} then generalizes to
\begin{equation}
w(\G)
=
\left[
\prod_{s=0}^{N_\tau-1}
\frac{(\Delta\tau_s)^{n_s}}{n_s!}
\right]
\prod_{v=1}^{n}w_{\kappa_v}.
\label{eq:general_graph_weight}
\end{equation}
In a fixed-length implementation, the interval factors are replaced by
the padded factors in Eq.~\eqref{eq:sliced_padded_weight}. The graph
$\G$ contains the operator positions and the selected breakups,
including any auxiliary labels carried by them. Summing the remaining
local indices yields the bare and operator-inserted graph weights, which
are invariant under consistent local basis transformations,
\begin{equation}
\begin{aligned}
W_0(\G)
&=
w(\G)
\prod_{\ell\in\G}
\tr U_\ell^{(0)},\\
W_{\mathcal O}(\G)
&=
w(\G)
\prod_{\ell\in\G}
\tr U_\ell^{(\mathcal O)}.
\end{aligned}
\label{eq:general_graph_factorization}
\end{equation}

A simple sufficient condition for sign-free sampling and an unbiased
inserted-to-bare ratio is that every graph $\G$ built from
$\mathcal K_v$ satisfies
\begin{equation}
w(\G)>0
\qquad\text{and}\qquad
\tr U_\ell^{(0)}>0
\quad
\text{for every }\ell\in\G.
\label{eq:positive_bare_loop_condition}
\end{equation}
The strict inequalities exclude graphs with $W_0(\G)=0$ but
$W_{\mathcal O}(\G)\neq 0$, which partition-function sampling would
never visit and would therefore bias the ratio estimator by losing
support. More generally, unbiased evaluation of a given observable
requires support coverage ($W_0(\G)>0$ whenever
$W_{\mathcal O}(\G)\neq 0$), which
Eq.~\eqref{eq:positive_bare_loop_condition} guarantees uniformly for
all local insertions. If the nonnegativity condition is relaxed so that
bare loop traces become negative, the tensor contraction remains
algebraically exact, but signed graph weights introduce a sampling sign
problem.

Under these conditions, observable measurements require no change to
the Monte Carlo sampling scheme. Loop updates, directed-loop updates,
or any other correct sign-free SSE method may be used to sample the
colored operator-string configurations of the original partition
function. The sampler evolves the bond sequence, operator types, and
propagated basis states in the usual way. The conversion from a colored
SSE configuration to an uncolored loop graph is carried out only when
the observable is evaluated.

The simplest case is $|\mathcal K_v|=1$ for every vertex. The reference
Heisenberg representation of Sec.~\ref{subsec:loop_review} has this
property. The sampled operator positions then determine all local
pairings uniquely, so no additional breakup variable must be drawn.
Unequal weights of the internal loop states, as in the presence of a
longitudinal field, modify the matrices entering the bare loop
propagator but do not introduce another pairing choice. Following the
fixed local pairings through the entire operator string produces the
closed loops of $\G$. The explicit spin colors and any sampled diagonal
or off-diagonal operator labels are then analytically marginalized. The
observable is evaluated as
\begin{equation}
\Obs
=
\left\langle
\prod_{\ell\in\G}
\frac{
\tr U_\ell^{(\mathcal O)}
}{
\tr U_\ell^{(0)}
}
\right\rangle_{P_0},
\qquad
P_0(\G)=\frac{W_0(\G)}{Z}.
\label{eq:general_loop_ratio_estimator}
\end{equation}

When $|\mathcal K_v|>1$, the sampled colored configuration does not by
itself select a unique static graph. This is particularly relevant when
the Monte Carlo update uses directed-loop trajectories that are not
retained after the sweep. A nonbranching graph can nevertheless be
generated by a local postprocessing step before the measurement. Let
$\bm\alpha$ denote the complete colored SSE configuration, including the
operator string and the propagated basis states. First fix $\bm\alpha$
and read the four local indices $\bm\lambda_v$ at every vertex. Every
vertex in a sampled nonzero-weight configuration satisfies
$\mathcal B_v(\bm\lambda_v)>0$, so the conditional probabilities below
have nonzero denominators. The compatible breakups are those for which
$q_\kappa(\bm\lambda_v)>0$. One breakup is then selected independently
at each vertex with conditional probability
\begin{equation}
p(\kappa_v\mid\bm\lambda_v)
=
\frac{
q_{\kappa_v}(\bm\lambda_v)
}{
\mathcal B_v(\bm\lambda_v)
}
=
\frac{
w_{\kappa_v}
X^{(\kappa_v)}_{
\lambda_{v,a_{\kappa_v}}\lambda_{v,b_{\kappa_v}}}
Y^{(\kappa_v)}_{
\lambda_{v,c_{\kappa_v}}\lambda_{v,d_{\kappa_v}}}
}{
\mathcal B_v(\bm\lambda_v)
}.
\label{eq:breakup_assignment}
\end{equation}
After every vertex has been assigned and locked to a breakup $\kappa_v$,
the resulting two-leg connections are linked globally. They form an
uncolored, nonbranching loop graph $\G$, on which the internal colors
can be summed and the loop traces evaluated.

The local assignment is unbiased because the joint distribution of the
colored configuration and breakup variables is
\begin{equation}
P(\bm\alpha,\bm\kappa)
=
P_{\mathrm{SSE}}(\bm\alpha)
\prod_v
p(\kappa_v\mid\bm\lambda_v),
\qquad
\bm\kappa=\{\kappa_v\}.
\label{eq:joint_breakup_distribution}
\end{equation}
For fixed $\bm\alpha$, the SSE weight contains the product
$\prod_v \mathcal B_v(\bm\lambda_v)$. Multiplication by the conditional
probabilities in Eq.~\eqref{eq:breakup_assignment} replaces each local
factor $\mathcal B_v(\bm\lambda_v)$ by the selected contribution
$q_{\kappa_v}(\bm\lambda_v)$. Summing over all colored configurations
$\bm\alpha$ compatible with the operator positions and breakup
assignment $\bm\kappa$ of $\G$ gives
\begin{equation}
\sum_{(\bm\alpha,\bm\kappa)\mapsto\G}
P(\bm\alpha,\bm\kappa)
=
P_0(\G)
=
\frac{W_0(\G)}{Z}.
\label{eq:breakup_graph_marginal}
\end{equation}
Thus, although each breakup $\kappa_v$ is drawn locally and
independently conditional on $\bm\alpha$, marginalizing the spin colors
recovers the exact uncolored-graph distribution with global weight
$W_0(\G)=w(\G)\prod_{\ell\in\G}\tr U_\ell^{(0)}$.

For a general model, the two-leg vertex tensors encountered at loop
turns need not cancel or reduce to the singlet dual map
$\Dual(O)=EO^{\mathsf T}E^{-1}$ used in the reference Heisenberg
representation, and the bare loop trace $\tr U_\ell^{(0)}$ need not
equal the constant $2$. The general rule is therefore to retain every
local factor explicitly. For each loop, one multiplies, in traversal
order, all two-leg vertex tensors, external insertion matrices, and any
single-site diagonal evolution factors along vertical segments (such as
those from a longitudinal Zeeman field,
Appendix~\ref{app:longitudinal_field}). Every factor is oriented
according to the chosen loop traversal. If the traversal crosses a
factor opposite to its defined index order, such as passing downward
through an insertion or traversing a two-leg tensor in reverse, the
corresponding matrix is transposed. The ordered product without external
insertions defines $U_\ell^{(0)}$, while the same product with the
prescribed insertions defines $U_\ell^{(\mathcal O)}$. Their traces
enter Eq.~\eqref{eq:general_loop_ratio_estimator} directly.

Appendix~\ref{app:extensions} develops this construction for
longitudinal Zeeman fields
(Appendix~\ref{app:longitudinal_field}), split-spin representations of
higher-spin systems (Appendix~\ref{app:split_spin}),
$\mathrm{SU}(q)$ loop models (Appendix~\ref{app:suq_loops}), and the
easy-plane and easy-axis regimes of the XXZ model
(Appendix~\ref{app:anisotropic_xxz}). The present framework does not
give a sign-free loop-trace estimator when unavoidable negative bare
loop weights produce a sign problem, or when no nonnegative,
support-preserving, nonbranching two-leg decomposition exists.
Branching graph representations require a more general tensor
contraction.

\section{Results}
\label{sec:results}

\subsection{Exact benchmarks and RDM efficiency on the one-dimensional Heisenberg chain}
\subsubsection{Exact-diagonalization benchmarks}
\label{app:numerical_validation}

We first validate the LTE formulation against exact diagonalization (ED)
on observables chosen to stress every component of the loop-trace
contraction. The benchmark suite combines long products of noncollinear
finite-angle rotations, multi-slice unequal-time insertions, repeated
noncommuting operators acting on the same site, and multipoint
correlators spanning five orders of magnitude down to the $10^{-6}$
scale. Expanding such composite operators into elementary spin
components generates exponentially many terms with alternating signs or
complex phases, while extending defect-sector or worm schemes to 16th
order requires tracking a rapidly proliferating set of sectors. LTE
instead evaluates all of these observables directly within a single,
unmodified periodic partition-function ensemble.

The benchmark model is the periodic spin-$1/2$ antiferromagnetic
Heisenberg chain,
\begin{equation}
H
=
J\sum_{j=1}^{L}
\bm S_j\cdot\bm S_{j+1},
\qquad
\bm S_{L+1}=\bm S_1,
\label{eq:app_benchmark_heisenberg}
\end{equation}
with $J=1$, $L=16$, and $\beta J=16$.
All total-magnetization sectors are retained.

\begin{figure}[t]
\centering
\includegraphics[width=\columnwidth]{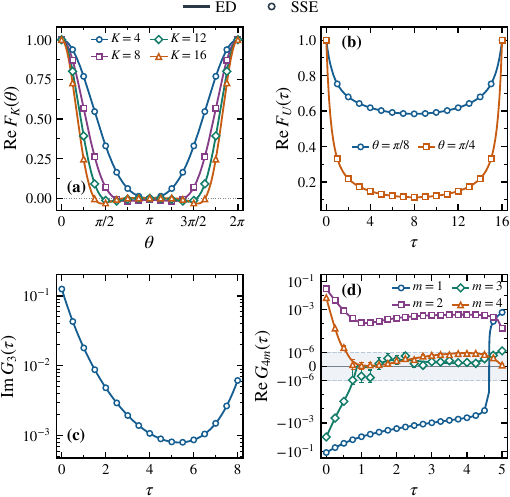}
\caption{LTE benchmarks against exact diagonalization.
Finite-temperature results for the periodic spin-$1/2$
Heisenberg chain with $L=16$ and $\beta J=16$.
Open symbols are SSE measurements, and solid lines connect
exact-diagonalization values.
(a) Equal-time noncollinear rotation correlators
$F_K(\theta)$ for $K=4,8,12,16$.
(b) Two-time rotation correlators $F_U(\tau)$ for
$\theta=\pi/8$ and $\pi/4$, each involving $32$ local
rotation insertions.
(c) Imaginary part of the site-averaged three-point
Green's function $G_3(\tau)$.
(d) Real part of $G_{4m}(\tau)$ for $m=1,2,3,4$,
corresponding to 4-, 8-, 12-, and 16-point functions.
Error bars denote one standard error and are smaller than
the symbols for most points.
The light-gray linear region in panel (d) denotes
$|\operatorname{Re}G_{4m}(\tau)|\leq10^{-6}$.
The unplotted components vanish identically by the
loop-matrix algebra.}
\label{fig:lte-manybody-benchmark}
\end{figure}

Panel~(a) evaluates equal-time products of local spin rotations,
\begin{equation}
F_K(\theta)
=
\left\langle U_K(\theta)\right\rangle_\beta,
\qquad
U_K(\theta)
=
\prod_{j=1}^{K}
e^{i\theta\bm n_j\cdot\bm S_j},
\label{eq:app_benchmark_fk}
\end{equation}
with $K=4,8,12,16$. The rotation axes repeat a four-site pattern,
\begin{equation}
\begin{aligned}
\bm n_{4p+1}&=\hat{\bm x},
&
\bm n_{4p+2}&=\hat{\bm y},\\
\bm n_{4p+3}&=\hat{\bm z},
&
\bm n_{4p+4}&=\hat{\bm e}_{111},
\end{aligned}
\qquad
\hat{\bm e}_{111}
=
\frac{\hat{\bm x}+\hat{\bm y}+\hat{\bm z}}{\sqrt3}.
\label{eq:app_benchmark_axes}
\end{equation}
Since $e^{i\theta\bm n_j\cdot\bm S_j}=\cos(\theta/2)I_2+
i\sin(\theta/2)\,\bm n_j\cdot\bm\sigma_j$, expanding one four-site
block in the local Pauli basis $\{I_2,\sigma^x,\sigma^y,\sigma^z\}$
produces $2\times 2\times 2\times 4=32$ strings, so $U_{16}(\theta)$
spans $32^4=2^{20}\approx 10^6$ Pauli terms (and still
$2^{16}=65{,}536$ terms in a site-adapted binary basis). LTE contracts
$U_K(\theta)$ directly using at most $K$ elementary $2\times 2$ matrix
multiplications per sampled graph.

Panel~(b) tests the same noncollinear product across imaginary time via
the two-time many-body rotation correlator
\begin{equation}
F_U(\tau)
=
\left\langle
U(\tau)U^\dagger(0)
\right\rangle_\beta,
\qquad
U
=
\prod_{j=1}^{L}
e^{i\theta\bm n_j\cdot\bm S_j},
\label{eq:app_benchmark_fu}
\end{equation}
for $\theta=\pi/8$ and $\pi/4$. Each measurement involves $32$ local
rotations on two time slices, corresponding to
$32^8=2^{40}\approx 10^{12}$ Pauli strings (or
$2^{32}\approx 4.3\times 10^9$ site-adapted terms) under explicit
expansion, yet requires only $32$ matrix multiplications per graph.

Panel~(c) probes operator ordering for mutually noncommuting insertions
acting repeatedly on the same site at three imaginary times,
\begin{equation}
G_3(\tau)
=
\frac{1}{L}
\sum_{j=1}^{L}
\left\langle
S_j^x(2\tau)
S_j^y(\tau)
S_j^z(0)
\right\rangle_\beta,
\label{eq:app_benchmark_g3}
\end{equation}
and panel~(d) measures distributed multipoint correlators across four
imaginary-time slices,
\begin{equation}
G_{4m}(\tau)
=
\left\langle
A_m(3\tau)
B_m(2\tau)
C_m(\tau)
D_m(0)
\right\rangle_\beta,
\label{eq:app_benchmark_g4m}
\end{equation}
with
\begin{equation}
\begin{aligned}
A_m&=\prod_{p=0}^{m-1}\sigma_{4p+1}^{x},
&
B_m&=\prod_{p=0}^{m-1}\sigma_{4p+2}^{z},\\
C_m&=\prod_{p=0}^{m-1}\sigma_{4p+3}^{x},
&
D_m&=\prod_{p=0}^{m-1}\sigma_{4p+4}^{z},
\end{aligned}
\label{eq:app_benchmark_pauli_strings}
\end{equation}
where $\sigma_j^\alpha=2S_j^\alpha$. The choices $m=1,2,3,4$ yield 4-,
8-, 12-, and 16-point unequal-time Green's functions, respectively.

The time-sliced SSE simulation uses $N_\tau=64$ equal intervals with
$\Delta\tau=0.25$, placing every measurement time in
panels~(b)--(d) exactly on a slice boundary with zero Trotter error.
Each interval is stored in a fixed-length operator string of length
$L_s=40$ padded with identity operators. Eight independent chains are
thermalized for $10^4$ sweeps and measured in $500$ bins of $10^5$
sweeps ($4\times 10^8$ measurement sweeps in total). All $203$ plotted
values across all four observable classes are accumulated
simultaneously from this single periodic partition-function ensemble,
demonstrating full reuse of the sampled loop graphs without
observable-specific resampling. The ED reference evaluates the exact
finite-temperature trace over the full $2^{16}=65{,}536$ dimensional
Hilbert space.

Figure~\ref{fig:lte-manybody-benchmark} shows quantitative agreement
between LTE and ED across all four benchmark classes. In panel~(a),
$\operatorname{Re}F_K(\theta)$ tracks the progressive sharpening from
$K=4$ to $K=16$, obeys the exact even-$K$ periodicity
$F_K(0)=F_K(2\pi)=1$ and symmetry about $\theta=\pi$, and accurately
captures the small negative excursion of $K=16$ near $\theta=\pi/2$ and
$3\pi/2$. In panel~(b), $\operatorname{Re}F_U(\tau)$ reproduces both
the exact unitary endpoints $F_U(0)=F_U(\beta)=1$ and the
imaginary-time reflection symmetry $F_U(\beta-\tau)=F_U(\tau)$ about
$\tau=\beta/2=8$ across all $32$ insertions, confirming consistent
forward and backward matrix ordering across the periodic thermal
boundary.

Panels~(c) and~(d) verify unbiased contraction for purely imaginary,
noncommuting, and high-order correlators spanning several orders of
magnitude. In panel~(c), $\operatorname{Im}G_3(\tau)$ matches the
exact equal-time value $\operatorname{Im}G_3(0)=1/8$ (from
$S_j^xS_j^yS_j^z=iI_2/8$), follows the decay by more than two orders of
magnitude, and captures the upturn toward $\tau=\beta/2=8$, where
cyclicity of the thermal trace reduces the three-point correlator to
the two-point function
$\operatorname{Im}G_3(\beta/2)
=(2L)^{-1}\sum_j\langle S_j^y(\beta/2)S_j^y(0)\rangle_\beta$.
In panel~(d), $\operatorname{Re}G_{4m}(\tau)$ agrees with ED over
roughly five orders of magnitude, from $\mathcal{O}(10^{-1})$ into the
$|\operatorname{Re}G_{4m}(\tau)|\leq 10^{-6}$ window. In particular,
LTE resolves the sharp sign reversal of the four-point function ($m=1$)
as $3\tau$ approaches the periodic boundary $\beta$, as well as the
rapid multi-decade decay of the 12- and 16-point functions ($m=3,4$)
down to the $10^{-6}$ scale, with statistical error bars smaller than
the symbols for most points.

Finally, the unplotted components vanish identically on every sampled
graph with zero statistical variance because of the loop-matrix algebra.
For $F_K$ and $F_U$, every rotation matrix $u$ and its dual
$\Dual(u)=u^{-1}$ belong to $\mathrm{SU}(2)$, whose products always
have real trace, enforcing $\operatorname{Im}F_K=\operatorname{Im}F_U=0$
graph by graph. For $G_3$, a graph gives a nonzero contribution only
when all three operators $S_j^x,S_j^y,S_j^z$ fall on the same loop, in
which case their ordered product is proportional to $iI_2$ and enforces
$\operatorname{Re}G_3=0$. For $G_{4m}$, all insertion matrices
$\sigma^x,\sigma^z$ and their duals $-\sigma^x,-\sigma^z$ are real,
enforcing $\operatorname{Im}G_{4m}=0$. Together, these tests confirm
exact matrix ordering, Trotter-free time slicing, and unbiased
high-order contraction on the unmodified SSE ensemble, establishing a
controlled foundation for the large-scale bilayer observables below
where ED is unavailable.

\begin{figure*}[t]
\centering
\includegraphics[width=\textwidth]{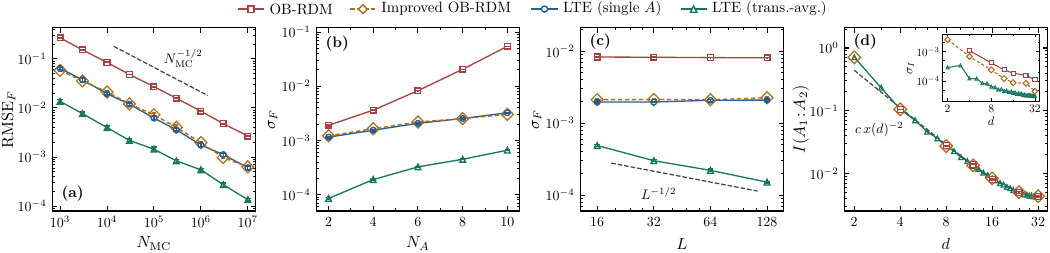}
\caption{Comparison of RDM estimators for the periodic spin-$1/2$
antiferromagnetic Heisenberg chain at $\beta J=L$. Squares and diamonds
denote OB-RDM and improved OB-RDM evaluated on the same open-boundary
configurations. Circles and triangles denote LTE for a fixed subsystem
$A$ [LTE (single $A$)] and translation-averaged LTE
[LTE (trans.-avg.)], respectively.
(a)~Root-mean-square Frobenius error $\mathrm{RMSE}_F$ relative to ED
versus sweeps per chain $N_{\mathrm{MC}}$ at $L=16$, $N_A=6$ ($32$
independent chains).
(b)~Statistical error $\sigma_F$ versus subsystem size $N_A$ at $L=32$.
(c)~$\sigma_F$ versus chain length $L$ at $N_A=6$. Each point in (b,c)
uses eight independent $10^6$-sweep runs ($40$ bins per run), and dashed
lines in (a,c) indicate $N_{\mathrm{MC}}^{-1/2}$ and $L^{-1/2}$ scaling,
respectively.
(d)~Mutual information $I(A_1\!:\!A_2)$ between two adjacent-site pairs
at start-to-start separation $d$ on an $L=64$ chain. A single
$10^6$-sweep translation-averaged LTE run yields all $31$ separations
simultaneously, whereas OB-RDM and improved OB-RDM are evaluated on the
same seven dedicated $10^6$-sweep runs, one per separation. At $d=2$,
statistical noise in OB-RDM produces a negative eigenvalue in
$\hat\rho_{A_1\cup A_2}$ and makes the von Neumann entropy ill-defined,
so the corresponding square is omitted. The dashed line is proportional
to $x(d)^{-2}$ with chord distance $x(d)=(L/\pi)\sin(\pi d/L)$, and the
inset compares the delete-one-bin jackknife standard error $\sigma_I$.
Error bars denote one standard error and are smaller than the symbols
when not visible.}
\label{fig:rdm_comparison}
\end{figure*}

\subsubsection{Efficiency comparison of RDM reconstruction}

RDM reconstruction provides a direct test of decoupling measurement from
partition-function sampling. Open-boundary RDM sampling (OB-RDM) cuts
the imaginary-time boundary on a chosen subsystem $A$ while keeping its
complement $\bar{A}$ periodic, thereby sampling the extended partition
function~\cite{Mao2025RDM}
\begin{equation}
Z_{\mathrm{OB}}
= \sum_{\bm\sigma,\bm\sigma'}
\langle\bm\sigma|\Tr_{\bar A}(e^{-\beta H})|\bm\sigma'\rangle
= Z \sum_{\bm\sigma,\bm\sigma'} (\rho_A)_{\bm\sigma,\bm\sigma'}.
\label{eq:ob_rdm_ensemble}
\end{equation}
In OB-RDM, each sampled configuration adds one count to the histogram
$N(\bm\sigma,\bm\sigma')$ of the open-boundary spins, and the estimate
is normalized by the diagonal counts via $\Tr\rho_A=1$ as
\begin{equation}
(\hat\rho_A^{\mathrm{OB}})_{\bm\sigma,\bm\sigma'}
= \frac{N(\bm\sigma,\bm\sigma')}{\sum_{\bm\tau} N(\bm\tau,\bm\tau)}.
\label{eq:ob_rdm_estimator}
\end{equation}
Following Chincholi, Capponi, and Alet~\cite{Chincholi2026CDM}, we also
evaluate improved OB-RDM on the same open-boundary configurations. For
the spin-$1/2$ chain considered here, the $2N_A$ open boundary endpoints
pair into $N_A$ independent open segments, each admitting two equally
weighted spin assignments. Averaging over all $2^{N_A}$ compatible
boundary pairs increments $N(\bm\sigma,\bm\sigma')$ by $2^{-N_A}$ for
every compatible pair in the Marshall-rotated basis before normalizing
by the total diagonal weight as in Eq.~\eqref{eq:ob_rdm_estimator}. By
contrast, LTE evaluates Eq.~\eqref{eq:graph_rdm_estimator} directly in
the unmodified periodic ensemble $Z$. Each periodic loop graph yields a
unit-trace estimate containing $2^{N_A}$ compatible matrix elements at
once, and because no open cut is built into the Markov chain, the same
equilibrium simulation can accumulate all translated placements of $A$
as well as multiple subsystem geometries.

We benchmark all four estimators on the periodic spin-$1/2$
antiferromagnetic Heisenberg chain at $J=1$ and $\beta J=L$.
We use standard periodic loop updates for LTE. For both OB-RDM
estimators, we independently flip each closed loop and each open
segment with probability $1/2$. Before computing errors, we apply the same Hermitian
symmetrization to every raw estimate $\hat\rho_A^{\mathrm{raw}}$,
\begin{equation}
\hat\rho_A
= \frac{1}{2}\!\left[\hat\rho_A^{\mathrm{raw}}
+ \bigl(\hat\rho_A^{\mathrm{raw}}\bigr)^\dagger\right].
\label{eq:rdm_hermitian}
\end{equation}
To quantify accuracy against ED and statistical precision at larger
system sizes, we evaluate the root-mean-square Frobenius error
\begin{equation}
\mathrm{RMSE}_F
= \left(\mathbb E\left\|\hat\rho_A-\rho_A^{\mathrm{ED}}\right\|_F^2
\right)^{1/2}
\label{eq:rdm_rmse}
\end{equation}
and the jackknife statistical error
\begin{equation}
\sigma_F
= \left(
\sum_{\bm\sigma,\bm\sigma'}
\operatorname{Var}\!\left[(\hat\rho_A)_{\bm\sigma,\bm\sigma'}\right]
\right)^{1/2}.
\label{eq:rdm_statistical_error}
\end{equation}

Figure~\ref{fig:rdm_comparison} compares the estimators at equal numbers
of Monte Carlo sweeps $N_{\mathrm{MC}}$. In panel~(a) ($L=16$, $N_A=6$),
all four estimates of $\mathrm{RMSE}_F$ decay as $N_{\mathrm{MC}}^{-1/2}$,
confirming that every estimator is unbiased relative to ED. Once loop
averaging is included, improved OB-RDM and fixed-$A$ LTE achieve nearly
identical accuracy, giving $\mathrm{RMSE}_F = 6.30(39)\times 10^{-4}$
and $6.09(54)\times 10^{-4}$, respectively, at $N_{\mathrm{MC}}=10^7$.
Panel~(b) ($L=32$) shows that these two fixed-subsystem estimators
remain closely matched up to $N_A=10$, since both analytically average
over all $2^{N_A}$ compatible boundary pairs per graph and avoid the
steep error growth of OB-RDM. Translation-averaged LTE, however, yields
much smaller uncertainties across all $N_A$. At $N_A=10$, it reduces
$\sigma_F$ by a factor of $82.5$ relative to OB-RDM and by $4.58(13)$
relative to improved OB-RDM. Panel~(c) isolates this spatial-averaging
gain at fixed $N_A=6$. While OB-RDM, improved OB-RDM, and fixed-$A$ LTE
all show almost no dependence on $L$, translation-averaged LTE improves
as $L^{-1/2}$ because distant translated subsystems become weakly
correlated. Relative to fixed-$A$ LTE, translation averaging lowers
$\sigma_F$ by factors of $4.04(16)$ at $L=16$ and $13.87(59)$ at
$L=128$, corresponding to reductions of $4.35(13)$ and $14.95(54)$
relative to improved OB-RDM.

Beyond translation averaging, decoupling measurement from sampling
enables a single periodic simulation to reconstruct RDMs for many
subsystem geometries simultaneously. Figure~\ref{fig:rdm_comparison}(d)
illustrates this capability through the mutual information between two
adjacent-site pairs $A_1$ and $A_2$ ($N_{A_1}=N_{A_2}=2$) separated by
a start-to-start distance $d$ on an $L=64$ chain,
\begin{equation}
I(A_1\!:\!A_2)
= S(\rho_{A_1}) + S(\rho_{A_2}) - S(\rho_{A_1\cup A_2}),
\label{eq:mutual_information}
\end{equation}
where $S(\rho)=-\Tr(\rho\ln\rho)$ is the von Neumann entropy. To
quantify the uncertainty of this nonlinear spectral functional, we
divide each $10^6$-sweep run into $B=40$ equal bins and compute the
delete-one-bin jackknife standard error
\begin{equation}
\sigma_I
= \left[
\frac{B-1}{B}\sum_{b=1}^{B}\bigl(I^{(-b)}-\bar I\bigr)^2
\right]^{1/2},
\label{eq:mutual_info_jackknife}
\end{equation}
where $I^{(-b)}$ is evaluated after omitting bin $b$ and
$\bar I = B^{-1}\sum_{b=1}^{B} I^{(-b)}$. A single $10^6$-sweep
translation-averaged LTE run simultaneously produces the single-block
and joint RDMs for all $31$ separations $d=2,3,\ldots,32$. The data
cleanly resolve both the short-distance parity oscillations and the
one-dimensional CFT scaling $I(A_1\!:\!A_2)\propto x(d)^{-4\Delta}=x(d)^{-2}$,
where $x(d)=(L/\pi)\sin(\pi d/L)$ and $\Delta=1/2$ is the lowest
nontrivial scaling dimension of the spin-$1/2$ Heisenberg
chain~\cite{FurukawaPasquierShiraishi2009,CalabreseCardyTonni2009,
CalabreseCardyTonni2011}. By contrast, because open-boundary sampling
fixes the cut for $A_1\cup A_2$ inside the Markov chain, each separation
requires an independent simulation. We perform seven separate
$10^6$-sweep runs at representative separations and evaluate both
OB-RDM and improved OB-RDM on the same open-boundary graphs. At $d=2$,
statistical noise in OB-RDM produces a negative eigenvalue in the
symmetrized estimate $\hat\rho_{A_1\cup A_2}$, making
$S(\hat\rho_{A_1\cup A_2})$ ill-defined. The OB-RDM point at $d=2$ is
therefore omitted in Fig.~\ref{fig:rdm_comparison}(d). Improved OB-RDM
suppresses this noise enough to resolve all seven separations and agrees
with translation-averaged LTE within $1.7$ combined standard errors at
every point. Even so, its jackknife error $\sigma_I^{\mathrm{imp}}$
remains $1.46$ to $8.66$ times larger than $\sigma_I^{\mathrm{LTE}}$
[inset of Fig.~\ref{fig:rdm_comparison}(d)], despite requiring seven
dedicated simulations instead of one periodic run.

Taken together, these benchmarks clarify both the fairness of the
comparison and the structural benefits of LTE. For a single fixed
subsystem $A$, improved OB-RDM and LTE both evaluate $2^{N_A}$
compatible entries per graph before Hermitian symmetrization and achieve
comparable precision. The main advantage of LTE arises from keeping the
periodic partition-function ensemble unmodified, which provides two
compounding gains unavailable to a fixed-cut open-boundary ensemble.
First, preserving lattice translation and point-group symmetries allows
each graph to contribute $L\,2^{N_A}$ entries across translated copies
on a chain, with the number of symmetry-equivalent placements scaling
with lattice volume in higher dimensions. On large lattices, sampling a
uniform subset of placements per sweep keeps the measurement cost modest
while retaining most of the variance reduction. Second, decoupling
measurement from sampling allows a single equilibrium run to extract
RDMs across arbitrary subsystem sizes, shapes, and separations alongside
general space-time correlators, avoiding separate simulations for each
target geometry.

\subsection{Critical and entanglement properties at a $(2+1)\mathrm{D}$ $O(3)$ quantum critical point}

\subsubsection{Conserved-current three-point functions at the $(2+1)\mathrm{D}$ $O(3)$ quantum critical point}
\label{sec:bilayer_cft}

\begin{figure}[t!]
    \centering
    \includegraphics[width=\linewidth]{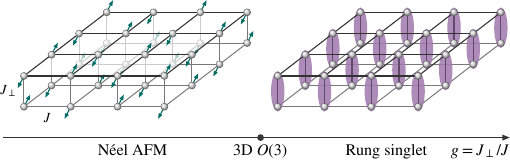}
    \caption{Ground-state phase diagram of the spin-$1/2$ square-lattice
 Heisenberg bilayer as a function of $g=J_\perp/J$, the ratio of
interlayer to intralayer exchange. Teal arrows show the staggered spin
pattern in the N\'eel phase, and purple ellipses depict singlets on
interlayer bonds in the rung-singlet phase. The black dot marks the
$(2+1)\mathrm{D}$ $O(3)$ quantum critical point at
$g_c=2.5220(1)$.}
\label{fig:bilayerHeisenberg}
\end{figure}

To demonstrate LTE in a two-dimensional interacting critical system, we
consider the spin-$1/2$ antiferromagnetic Heisenberg model on a periodic
$L\times L$ square-lattice bilayer (as shown in Fig.~\ref{fig:bilayerHeisenberg}),
\begin{equation}
H = J \sum_{\langle \bm r, \bm r' \rangle,\, m=1,2}
\bm S_{\bm r,m}\cdot\bm S_{\bm r',m}
+ J_\perp \sum_{\bm r} \bm S_{\bm r,1}\cdot\bm S_{\bm r,2},
\label{eq:bilayer_hamiltonian}
\end{equation}
where $\bm r = (r_x, r_y)$ labels the rungs, $m=1,2$ labels the two
layers, $J=1$ sets the energy unit, and $g = J_\perp/J > 0$ tunes the
interlayer coupling. As $g$ is varied, the ground state undergoes a
continuous quantum phase transition at $g_c = 2.5220(1)$ between an
antiferromagnetically ordered N\'eel phase ($g < g_c$) and a gapped
rung-singlet phase ($g > g_c$), described at long distances by the
$(2+1)\mathrm{D}$ $O(3)$ CFT~\cite{SandvikScalapino1994,WangBeachSandvik2006} with critical
excitation velocity $c = 1.9001(2)$ in lattice
units~\cite{SenSuwaSandvik2015}. Lattice QMC tests of $(2+1)\mathrm{D}$ quantum criticality have largely focused on
two-point scaling dimensions and static observables, whereas direct
unbiased measurements of dynamical multipoint current correlators remain
challenging.

At $g_c$, conformal invariance and spin conservation fix the space-time
structure of three-point correlations between the N\'eel order parameter
and the conserved spin current without any free amplitude
parameter~\cite{OsbornPetkou1994}. Testing this prediction directly on
the lattice requires off-diagonal, purely imaginary unequal-time
three-point correlators as well as equal-time four-spin spatial-current
correlators, making it a natural application of LTE on the unmodified
periodic partition-function ensemble.

On each rung $\bm r$, we define the local N\'eel order parameter (odd
under layer exchange) and the conserved spin-charge density (even under
layer exchange),
\begin{equation}
\bm\phi_{\bm r} = (-1)^{r_x+r_y}\left(\bm S_{\bm r,1} - \bm S_{\bm r,2}\right),
\qquad
J_{0,\bm r}^z = S_{\bm r,1}^z + S_{\bm r,2}^z,
\label{eq:bilayer_phi_j0}
\end{equation}
together with the spatial spin current on each intralayer nearest-neighbor
bond $(\bm r, \bm r+\hat{\bm x})$,
\begin{equation}
j_{x,\bm r}^z = J \sum_{m=1,2}
\left(S_{\bm r,m}^x S_{\bm r+\hat{\bm x},m}^y
    - S_{\bm r,m}^y S_{\bm r+\hat{\bm x},m}^x\right),
\label{eq:bilayer_jx}
\end{equation}
and analogously $j_{y,\bm r}^z$ along $\hat{\bm y}$. To compare temporal
and spatial components on an equal footing, we introduce a common
space-time half-separation scale $s$ in lattice units. Because the bond
current $j_{x,\bm r}^z$ is centered at the half-integer midpoint
$\bm r_0 + \tfrac{1}{2}\hat{\bm x}$, placing two N\'eel operators
symmetrically at
$\bm r_\pm = \bm r_0 + (\tfrac{1}{2}\pm s)\hat{\bm x}$ on lattice sites
requires $s$ to be a half-integer. In the temporal charge-density
channel, we use the same half-integer $s$ to set the imaginary-time
half-separation $\tau = s/c$ and measure the unequal-time three-point
and two-point correlators
\begin{align}
G_3^{(0)}(r; s) &=
\left\langle \mathcal T_\tau\,
\phi_{\bm r_0}^x(+\tau)\, J_{0,\bm r}^z(0)\, \phi_{\bm r_0}^y(-\tau)
\right\rangle_\beta\Big|_{\mathrm{dist}(\bm r,\bm r_0)=r},
\label{eq:bilayer_g30}\\
G_2(2s) &=
\left\langle \mathcal T_\tau\,
\phi_{\bm r_0}^z(+\tau)\, \phi_{\bm r_0}^z(-\tau)
\right\rangle_\beta,
\label{eq:bilayer_g2t}
\end{align}
where $r = \mathrm{dist}(\bm r,\bm r_0)$ is the shortest periodic
Euclidean distance on the $L\times L$ lattice. On the periodic
imaginary-time circle of length $\beta$, $-\tau$ is identified with
$\beta - \tau$; by imaginary-time translation invariance, we shift the
three insertion times to $(2\tau, \tau, 0)$ (and average over time
origins) in actual measurements. From Eqs.~\eqref{eq:bilayer_g30}
and~\eqref{eq:bilayer_g2t}, we form the normalized ratio
\begin{equation}
T(r; s) = \operatorname{Im}\frac{G_3^{(0)}(r; s)}{G_2(2s)}.
\label{eq:bilayer_T_def}
\end{equation}

\begin{figure}[t]
\centering
\includegraphics[width=\columnwidth]{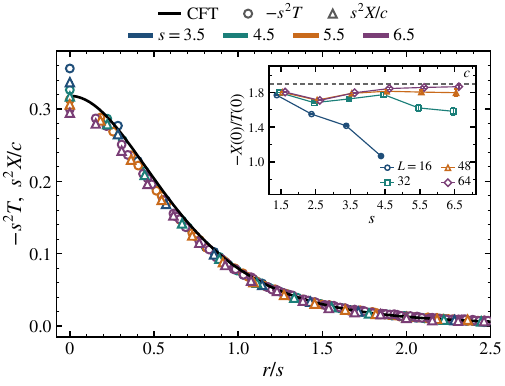}
\caption{Parameter-free CFT test of conserved-current three-point
functions at the $(2+1)\mathrm{D}$ $O(3)$ critical point ($g=2.5220$,
$c=1.9001$) of the square-lattice Heisenberg bilayer. Main panel:
rescaled unequal-time charge-density profile $-s^2 T(r; s)$ (circles)
and equal-time spatial-current profile $s^2 X(y; s)/c$ (triangles, with
transverse separation $y$ plotted on the same axis $r/s$) for
$s = 3.5, 4.5, 5.5, 6.5$ on the largest system ($L = 64$,
$\beta J = 3L$), compared against the zero-parameter flat-space CFT
prediction $\frac{1}{\pi}[1+(r/s)^2]^{-2}$ (solid black curve). Inset:
midpoint space-time rotation ratio $-X(0; s)/T(0; s)$ versus $s$ for
$L = 16, 32, 48, 64$ at $\beta J = 3L$, approaching the independent
critical velocity $c = 1.9001$ (dashed line) as $L$ increases. Error
bars denote one jackknife standard error and are smaller than the
symbols for most points.}
\label{fig:bilayer_ward_cft}
\end{figure}

In the spatial current channel, all operators act at equal imaginary
time on $\bm r_\pm$ and the bond
$(\bm r_0+y\hat{\bm y},\, \bm r_0+\hat{\bm x}+y\hat{\bm y})$, and we
measure
\begin{align}
G_3^{(x)}(y; s) &=
\left\langle
\phi_{\bm r_+}^x(0)\, \phi_{\bm r_-}^y(0)\, j_{x,\bm r_0+y\hat{\bm y}}^z(0)
\right\rangle_\beta,
\label{eq:bilayer_g3x}\\
G_2^{\mathrm{space}}(2s) &=
\left\langle
\phi_{\bm r_+}^z(0)\, \phi_{\bm r_-}^z(0)
\right\rangle_\beta,
\label{eq:bilayer_g2s}
\end{align}
averaged over both lattice axes and $\pm y$, and define the
corresponding normalized ratio
\begin{equation}
X(y; s) = \frac{G_3^{(x)}(y; s)}{G_2^{\mathrm{space}}(2s)}.
\label{eq:bilayer_X_def}
\end{equation}
Dividing by $G_2(2s)$ and $G_2^{\mathrm{space}}(2s)$ cancels the
nonuniversal lattice normalization of $\bm\phi_{\bm r}$ in both
channels.

In the zero-temperature, flat-space $(2+1)\mathrm{D}$ $O(3)$ CFT, the
conserved-current Ward identity and emergent three-dimensional Euclidean
space-time rotational symmetry uniquely determine both ratios without
any adjustable amplitude~\cite{OsbornPetkou1994}:
\begin{equation}
\begin{aligned}
-s^2 T_{\mathrm{flat}}(r; s)
&= \frac{1}{\pi\!\left[1 + (r/s)^2\right]^2}, \\[4pt]
\frac{s^2}{c}\, X_{\mathrm{flat}}(y; s)
&= \frac{1}{\pi\!\left[1 + (y/s)^2\right]^2}.
\end{aligned}
\label{eq:bilayer_cft_prediction}
\end{equation}
Thus, when rescaled by $s^2$ (and by $1/c$ for the spatial current),
both $-s^2 T(r; s)$ and $s^2 X(y; s)/c$ obey the same universal scaling
function $\frac{1}{\pi}(1+u^2)^{-2}$ of the dimensionless transverse
coordinate $u = r/s$ (or $y/s$). In particular, at the midpoint
($r = y = 0$), their ratio directly reproduces the critical velocity,
\begin{equation}
-\frac{X_{\mathrm{flat}}(0; s)}{T_{\mathrm{flat}}(0; s)} = c.
\label{eq:bilayer_velocity_ratio}
\end{equation}

We evaluate Eqs.~\eqref{eq:bilayer_g30}--\eqref{eq:bilayer_X_def} at
$g = 2.5220$ across periodic bilayers of linear sizes
$L = 16, 32, 48, 64$ with $\beta J = 3L$, using the fixed-velocity
conversion $\tau = s/c$ with the central value $c = 1.9001$ for
half-integer scales
$s \in \{1.5, 2.5, 3.5, 4.5, 5.5, 6.5\}$ (restricted to $s \le 4.5$ at
$L = 16$). Each parameter point uses $6.2\times10^5$ measurement
sweeps, with the correlators averaged over lattice translations.
Choosing $\beta J = 3L$ ensures $2\tau = 2s/c \ll \beta$
(since $c\beta \approx 5.7 L$), keeping all simulations well in the
low-temperature regime where thermal wrap-around across $\beta$ is
negligible. Following the exact time-sliced formulation of
Sec.~\ref{subsec:imaginary_time}, the boundaries at
$0, \tau, 2\tau$ are included explicitly without Trotter error. At fixed
total expansion order, the interval factors in
Eq.~\eqref{eq:sliced_coefficient} generate the multinomial distribution
of operator vertices among the three intervals. All two-, three-, and four-spin insertions are then
accumulated on the same Marshall-rotated periodic SSE loop ensemble via
loop-trace contractions, with delete-one-chain jackknife error analysis
preserving numerator--denominator covariances.

Figure~\ref{fig:bilayer_ward_cft} summarizes the results. In the main
panel, the rescaled temporal charge-density profiles $-s^2 T(r; s)$ and
equal-time spatial-current profiles $s^2 X(y; s)/c$ for
$s = 3.5, 4.5, 5.5, 6.5$ collapse closely onto the zero-parameter CFT
curve $\frac{1}{\pi}(1+u^2)^{-2}$ across the full plotted range
$0 \le r/s \le 2.5$. Although the temporal channel is a purely imaginary three-spin unequal-time
correlator whereas the spatial channel is a purely real four-spin equal-time
correlator, both channels follow the same scaling profile, directly confirming Eq.~\eqref{eq:bilayer_cft_prediction} and
the emergent three-dimensional space-time rotational symmetry at $g_c$.
Minor residual deviations near $r/s = 0$ reflect short-distance lattice
effects and finite-size corrections, which are mitigated by moving to
larger $s$ and larger $L$, respectively.

The inset of Fig.~\ref{fig:bilayer_ward_cft} tracks the finite-size
behavior of the midpoint ratio $-X(0; s)/T(0; s)$ from $L = 16$ to
$L = 64$. For smaller system sizes, periodic boundary conditions
suppress the spatial current once the separation $2s$ approaches $L/2$,
causing $-X(0)/T(0)$ to drop well below $c$ as $s$ increases (most
clearly at $L = 16$ and for $s \ge 5.5$ at $L = 32$). Increasing the
system size to $L = 48$ and $L = 64$ systematically removes this
suppression, bringing $-X(0)/T(0)$ closely in line with the independent
critical velocity $c = 1.9001$ across the larger scales $s$.

Beyond verifying the Ward-identity scaling profile and emergent
three-dimensional space-time rotational symmetry of the $(2+1)\mathrm{D}$ $O(3)$
critical point without free parameters, these results show that unbiased
lattice QMC can directly access purely imaginary, unequal-time multipoint
CFT correlators on large two-dimensional systems, providing a direct
route to operator-product-expansion coefficients and emergent-symmetry
diagnostics.

\begin{figure}
    \centering
    \includegraphics[width=\linewidth]{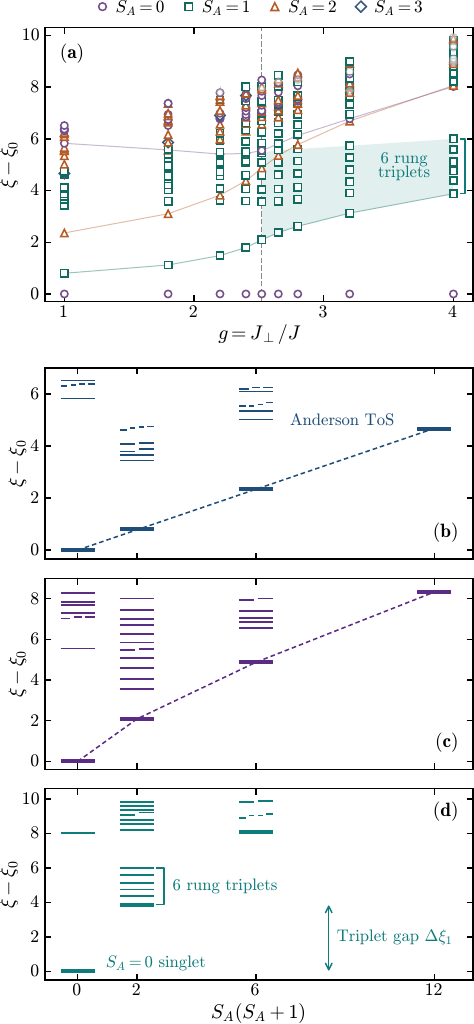}
    \caption{Entanglement spectrum of six intact rungs ($2\times 3\times 2$) in the periodic $32\times 32\times 2$ Heisenberg bilayer at $\beta J=96$. (a) Lowest 30 distinct spin multiplets versus $g=J_\perp/J$. Each symbol denotes one multiplet whose $(2S_A+1)$ magnetic components are exactly degenerate and therefore shown as a single level; pale gray symbols denote multiplets whose eigenvalues are not statistically nonzero (see text). Thin lines trace the lowest $S_A=1,2$ multiplets and the first excited $S_A=0$ multiplet, the vertical dashed line marks $g_c\approx 2.522$, and shading spans the lowest six triplets for $g\geq g_c$. (b)--(d) Statistically nonzero spin multiplets versus $S_A(S_A+1)$ at $g=1.0$ (b), $g=2.522$ (c), and $g=4.0$ (d), with bold bars marking the lowest multiplet in each spin sector. Distinct multiplets with nearly equal entanglement energies are offset horizontally for visibility. Dashed lines show a linear Anderson TOS fit at $g=1.0$ (b) and connect the sector minima at $g=2.522$ (c).}
    \label{fig:EntangleSpectra}
\end{figure}
\subsubsection{Entanglement spectrum of the Heisenberg bilayer}

We apply LTE to reconstruct the reduced density matrix $\rho_A$ of a
$2\times 3\times 2$ subsystem $A$ ($N_A=12$) consisting of six intact
rungs in the periodic $32\times 32\times 2$ Heisenberg bilayer at
$\beta J=96$, where the entanglement cut severs only intralayer bonds.
From standard periodic QMC runs of $5\times10^5$ measurement sweeps,
we average the LTE estimator over symmetry-equivalent placements of $A$
and diagonalize the resulting Monte Carlo estimate
$\hat\rho_A$ to obtain the entanglement energies
$\xi_k-\xi_0=-\ln(\lambda_k/\lambda_0)$. Because each sampled configuration contributes an $\mathrm{SU}(2)$-invariant
estimate of $\rho_A$ [Eq.~\eqref{eq:graph_rdm_su2}], the finite-sample
spectrum preserves exact $(2S_A+1)$-fold spin degeneracies, allowing
each level to be labeled by the total spin $S_A$.
To verify that
small eigenvalues are statistically nonzero rather than sampling noise,
we split the independent runs into two halves, extract the eigenvectors
$|\psi_k\rangle$ from one half, and evaluate
$\langle\psi_k|\hat\rho_A|\psi_k\rangle$ on the other (and vice versa). A
level is retained only if both cross-checks and the full-sample
estimate lie more than $3\sigma$ above zero.

Figure~\ref{fig:EntangleSpectra}(a) shows the lowest 30 distinct levels
up to $\xi-\xi_0 \approx 10$ as $g=J_\perp/J$ increases from $1.0$ to
$4.0$. We truncate the display at $\xi-\xi_0 = 10$ because this already
reaches relative eigenvalues down to
$\lambda_k/\lambda_0 \sim e^{-10} \approx 5\times 10^{-5}$, beyond which
higher levels are dominated by sampling noise. Throughout the scan, the
lowest $S_A=1$ (triplet) and $S_A=2$ levels, with gaps $\Delta\xi_1$
and $\Delta\xi_2$ above the $S_A=0$ singlet ground level, move steadily
upward, whereas the first excited $S_A=0$ level reaches a shallow
minimum near $g\approx 2.2$. At $g=1.0$
[Fig.~\ref{fig:EntangleSpectra}(b)], the lowest levels in the
$S_A=0,1,2,3$ sectors align closely along a straight line in
$S_A(S_A+1)$ with $\Delta\xi_2/\Delta\xi_1 = 2.952(4)$, consistent with
an Anderson tower of states [$\Delta\xi_{S_A} \propto S_A(S_A+1)$,
rigid-rotor ratio $3$]~\cite{MetlitskiGrover2011,KolleyEtAl2013}. At $g=2.522\approx g_c$
[Fig.~\ref{fig:EntangleSpectra}(c)], the lowest $S_A=1$ and $S_A=2$
levels lie at $\Delta\xi_1\approx 2.09$ and $\Delta\xi_2\approx 4.87$,
lowering their ratio to $\Delta\xi_2/\Delta\xi_1 = 2.330(4)$ for this
12-spin subsystem, well below the rigid-rotor value of $3$.
Correspondingly, the dashed line connecting the lowest levels in each
spin sector bends downward rather than remaining linear~\cite{YanMeng2023,LiuEtAl2026Worldline}.

On the rung-singlet side, the entanglement spectrum reflects the six
intact rungs in $A$. In the $g\to\infty$ limit, all six rungs lock into decoupled singlets,
so $\rho_A$ becomes pure and all excited entanglement energies diverge. At large finite $g$, intralayer couplings induce virtual excitations
that promote one of the six rungs into a triplet ($S_A=1$). Coupling among the six rungs in the rectangular $2\times 3$ geometry generically
lifts any orbital degeneracy, yielding six distinct $S_A=1$ multiplets.
At $g=4.0$
[Fig.~\ref{fig:EntangleSpectra}(d)], these six rung triplets form an
isolated band spanning $\xi-\xi_0\approx 3.88$ to $6.00$ above the
$S_A=0$ singlet ground level. The next group of levels appears only
above $\xi-\xi_0\approx 8.02$ and contains $S_A=0,1,2$ states. Since
forming an $S_A=2$ state requires exciting at least two rungs into
triplets (which couple into $S_A=0,1,2$), this higher band starts near
twice the triplet gap $\Delta\xi_1$, consistent with
$\Delta\xi_2/\Delta\xi_1 = 2.083(2)$. Note that the six-triplet band
becomes isolated only inside the rung-singlet phase: at $g=2.522\approx g_c$, the
lowest six $S_A=1$ levels still overlap in energy with the lowest
$S_A=2$ level ($\Delta\xi_2\approx 4.87$) and higher states. Together,
these results show that LTE directly resolves the entanglement spectrum
of a 12-spin two-dimensional subsystem across all three regimes from
unmodified periodic QMC ensembles.

\section{Discussion and Outlook}
\label{sec:discussion}

We have developed LTE to evaluate general
space-time observables on SSE graphs
without modifying the sampling ensemble for each measurement. In a
sign-free, nonbranching loop representation, fixing the graph separates
its scalar Monte Carlo weight from the internal spin or color indices
carried by the loops, allowing local operator insertions to contract
analytically into ordered matrix traces. Combined with exact time
slicing, LTE evaluates noncommuting operators at prescribed imaginary
times without Trotter error while leaving the periodic
partition-function updates untouched. Our numerical results demonstrate
both the accuracy and physical reach of this decoupling. On Heisenberg
chains, LTE agrees with exact diagonalization for high-order unequal-time
correlations and noncollinear rotations. For RDM reconstruction at equal
sweep counts, it matches improved OB-RDM for a fixed subsystem while
achieving significantly higher precision through lattice translation
averaging and extracting mutual information across all separations from a
single periodic simulation. At the
$(2+1)\mathrm{D}$ $O(3)$ quantum critical point of the Heisenberg
bilayer, temporal charge-density and spatial-current three-point
functions collapse onto the parameter-free scaling relation fixed by
conformal invariance and the conserved-current Ward identity, while
their ratio recovers the critical velocity and directly tests emergent
Euclidean space-time rotational symmetry. On the same bilayer, direct
RDM reconstruction yields refined entanglement spectra with high precision, preserving exact spin multiplets at finite sampling and
resolving the N\'eel Anderson tower, the non-rotor critical spectrum,
and an isolated six-triplet band in the strong-coupling rung-singlet
phase.

The scope of LTE is governed by the graph structure rather than by
$\mathrm{SU}(2)$ symmetry alone. Specifically, local Hamiltonian
vertices must admit a nonnegative decomposition into nonbranching
two-leg tensors so that internal-index sums factorize loop by loop;
models with branching cluster representations require more general
tensor contractions. Even when sampling weights are strictly
nonnegative, the measured loop traces can be signed or complex, so
very high-order or long-imaginary-time observables may still face
statistical cancellations. Full RDM reconstruction remains exponential in
the subsystem size $N_A$, and translation averaging adds measurement work
per sweep. On large lattices, sampling a uniform subset of
symmetry-equivalent placements per sweep keeps the measurement cost modest
while retaining most of the variance reduction. Finally, when a specialized ensemble is more efficient for a single target quantity, worm, open-boundary,
replica, and reweighting methods remain valuable complements to LTE.

Reusing a single equilibrium loop ensemble across many contractions
opens broad applications in quantum many-body physics. At quantum
critical points in two and higher spatial dimensions, LTE can extend
the conserved-current analysis demonstrated here to higher-point
critical correlators, operator-product-expansion coefficients,
stress-tensor correlations, and quantitative diagnostics of emergent
symmetries in $O(N)$ and deconfined quantum critical
theories~\cite{SenthilEtAl2004,Sandvik2007,WangEtAl2022Disorder}. In parallel, multi-time products
of noncommuting operators provide direct imaginary-time access to
nonlinear response kernels and multidimensional coherent spectroscopy,
where key signatures arise from four-point and higher-order
correlations beyond linear response~\cite{KuglerLeeVonDelft2021,
WanArmitage2019}. Reconstructing the full RDM with exact $\mathrm{SU}(2)$ symmetry
further enables quantitative entanglement studies in large two- and
higher-dimensional systems, including resolving spin-multiplet
structures across symmetry-breaking and critical regimes, extracting
microscopic entanglement Hamiltonians~\cite{Mao2025RDM}, and computing
nonlinear spectral functionals such as von Neumann entropy and
entanglement negativity. The same periodic ensemble can also provide RDMs
for many subsystem sizes, shapes, and separations, enabling
distance-dependent scans of mutual information, the correlation density
matrix~\cite{Chincholi2026CDM}, and multipartite entanglement without
separate geometry-specific simulations.

Beyond single-site operator products, the same decoupling principle
invites two further directions. First, extending local insertions to matrix-product operators (MPOs)
with auxiliary bond indices would enable direct measurement of non-factorizable observables, including nonlocal projectors, matrix-product unitaries, and non-invertible symmetry defects, on the same periodic loop ensemble. Second, unbiased high-order correlations, subsystem RDMs, and
symmetry-resolved entanglement spectra from sign-free QMC offer
stringent numerical benchmarks in two and higher dimensions, where
exact diagonalization and density-matrix renormalization group methods
are severely constrained. Such data can directly test, calibrate, and
inform variational and machine-learning wave-function approaches,
including projected entangled-pair states (PEPS) and neural quantum
states (NQS)~\cite{VerstraeteMurgCirac2008,CarleoTroyer2017}.

An immediate next step is to implement and benchmark the algebraic
extensions of Appendix~\ref{app:extensions} for longitudinal Zeeman
fields, higher-spin systems, $\mathrm{SU}(q)$ loop models, and
anisotropic XXZ magnets, assessing their statistical efficiency across
physical regimes. More broadly, the same loop-contraction scheme
applies directly to continuous-time worldline loop algorithms and other
graph-based QMC formulations whose configurations decompose into
nonbranching closed loops. By decoupling observable
evaluation from graph sampling, LTE turns a standard equilibrium QMC
simulation into a reusable platform for exploring multipoint
correlations, quantum criticality, and many-body entanglement.

\begin{acknowledgments}
We thank Meng Cheng for insightful discussions.
J.R.Z. acknowledges support from the Research Grants Council (RGC)
of the Hong Kong Special Administrative Region, China, through the
General Research Fund (Project No. 14302725), and from the Science
Panel of The Chinese University of Hong Kong through the Direct
Grant scheme (Project No. 4053733).
We thank Beijing PARATERA Tech Co., Ltd.~\cite{Paratera} for
providing high-performance computing resources used in this work.
\end{acknowledgments}

\section*{Data Availability}
All data and simulation codes that support the findings of this study
are available from the author upon reasonable request.

\section*{AI Use Disclosure}
During the preparation of this work, OpenAI's ChatGPT (5.6/6.0/6.2 Astra)
was used to assist with code testing, manuscript organization, and
language editing. The author independently verified all derivations,
numerical implementations, and results, and takes full responsibility
for the content of this manuscript.

\appendix

\section{Extensions beyond
\texorpdfstring{$\mathrm{SU}(2)$}{SU(2)}-invariant
spin-\texorpdfstring{$1/2$}{1/2} models}
\label{app:extensions}

This appendix gives algebraic examples in which partition-function
sampling and observable evaluation remain distinct while the bare loop
contraction changes. Longitudinal fields introduce single-site diagonal evolution factors or vertices,
split-spin representations replace one physical spin by several
auxiliary spin-$1/2$ lines, $\mathrm{SU}(q)$ models enlarge the color
space, and anisotropic XXZ models modify the turning tensors or require
weighted traces. Their numerical performance is not studied here.

\subsection{External longitudinal Zeeman fields}
\label{app:longitudinal_field}

Consider an external longitudinal Zeeman field applied to a Hamiltonian
$H_0$ that admits the nonnegative singlet-loop representation of
Sec.~\ref{subsec:loop_review},
\begin{equation}
H_h
=
H_0-
\sum_{j=1}^{N}h_jS_j^z,
\label{eq:field_hamiltonian}
\end{equation}
where the real field $h_j$ may be uniform or spatially varying, including
staggered patterns. We use the sampling basis of
Sec.~\ref{subsec:implementation}. For a bipartite antiferromagnetic
Heisenberg model, this is the Marshall-rotated $S^z$ basis obtained by a
$\pi$ rotation about the $z$ axis on one sublattice. This rotation
commutes with $S_j^z$, so the Zeeman term has exactly the same diagonal
form in the sampling and physical bases and introduces no additional
sign problem. The uncolored graph may therefore be evaluated in the
physical basis with the singlet crossing rule of
Eq.~\eqref{eq:crossing_rules}. Equivalently, all connection and
insertion matrices may be transformed consistently to the sampling
basis. We first treat a uniform field $h_j=h$ and then give an exact
time-sliced SSE construction for general $h_j$.

\paragraph*{Uniform longitudinal field.}
Let $S_{\mathrm{tot}}^z=\sum_jS_j^z$. Since
$[H_0,S_{\mathrm{tot}}^z]=0$, the propagator in each time slice
factorizes exactly as
\begin{equation}
e^{-\Delta\tau_s H_h}
=
e^{\Delta\tau_s hS_{\mathrm{tot}}^z}
e^{-\Delta\tau_s H_0}.
\label{eq:uniform_field_factorization}
\end{equation}
The field factor further separates as
$e^{\Delta\tau_s hS_{\mathrm{tot}}^z}
=\prod_{j=1}^{N}e^{\Delta\tau_s hS_j^z}$. We place these single-site
diagonal matrices on the upper boundary of slice $s$, immediately below
$t_{s+1}$. No single-site field vertex is introduced into the operator
string. The bond operators $\mathcal B_b$ retain their unique singlet
two-leg pairing, so $|\mathcal K_v|=1$ and their positions determine the
same set of disjoint, nonbranching loops $\G_\tau$ as at zero field.
Moreover, every $\mathcal B_b$ conserves $S_{\mathrm{tot}}^z$. At fixed
propagated spin state, the field factor is therefore unchanged when a
diagonal bond operator is inserted or removed, and the diagonal update
probabilities remain those of
Eq.~\eqref{eq:diagonal_update_probabilities}.

Choose a traversal orientation for each loop $\ell$ and define its
color $\sigma=\pm1$ such that the local spin satisfies
$2S^z=\epsilon_{\ell,c}\sigma$ at each crossing $c$, where
$\epsilon_{\ell,c}=\pm1$ denotes the local imaginary-time traversal
direction. The singlet connections preserve this relation along
the entire loop. Let $s(c)$ denote the slice immediately preceding
the boundary crossed at $c$ in increasing imaginary time.
Using $\Dual(S^z)=-S^z$, a forward crossing
contributes $e^{+\Delta\tau_{s(c)}hS^z}$, while a backward crossing
contributes
$\Dual(e^{+\Delta\tau_{s(c)}hS^z})=e^{-\Delta\tau_{s(c)}hS^z}$.
Excursions that remain within a slice or cross a slice boundary once in
each direction cancel in the signed sum. The total oriented time
displacement around a closed loop is therefore
$\sum_{c\in\ell}\epsilon_{\ell,c}\Delta\tau_{s(c)}=\beta W_\ell$,
where $W_\ell\in\mathbb Z$ is the net number of forward minus backward
crossings of the thermal boundary. The field weight of loop color
$\sigma$ is $e^{\sigma\beta hW_\ell/2}$, so the loop is recolored with
the heat-bath probability
\begin{equation}
p_\ell(\sigma)
=
\frac{
 e^{\sigma\beta hW_\ell/2}
}{
 2\cosh(\beta hW_\ell/2)
},
\qquad
\sigma=\pm1.
\label{eq:uniform_field_loop_probability}
\end{equation}
Thus the zero-field probability $1/2$ is modified only in the loop
recoloring step.

Multiplying the single-site factors around the loop gives the bare loop
propagator and trace
\begin{equation}
\begin{aligned}
U_\ell^{(0)}
&=
\exp\!\left(\beta hW_\ell S^z\right),\\
\tr U_\ell^{(0)}
&=
2\cosh\!\left(\frac{\beta hW_\ell}{2}\right)>0.
\end{aligned}
\label{eq:field_loop_weight}
\end{equation}
This verifies the positivity and support condition of
Eq.~\eqref{eq:positive_bare_loop_condition}. With
$w_\tau(\G_\tau)$ denoting the zero-field scalar time-sliced weight of
Eq.~\eqref{eq:sliced_coefficient}, the partition function and the
uncolored graph distribution are
\begin{equation}
\begin{aligned}
Z_h
&=
\sum_{\G_\tau}
w_\tau(\G_\tau)
\prod_{\ell\in\G_\tau}
2\cosh\!\left(\frac{\beta hW_\ell}{2}\right),\\
P_h(\G_\tau)
&=
\frac{w_\tau(\G_\tau)}{Z_h}
\prod_{\ell\in\G_\tau}
2\cosh\!\left(\frac{\beta hW_\ell}{2}\right).
\end{aligned}
\label{eq:field_partition}
\end{equation}

Now insert arbitrary local operators
$\{\widehat O_a(j_a,\tau_a)\}$ on the time-slice boundaries. Their
crossing matrices remain $M_a=M(O_a,\epsilon_a)$ from
Eq.~\eqref{eq:crossing_rules}. The field matrices cannot in general be
combined across a noncommuting insertion. Label the insertions on loop
$\ell$ in traversal order by $k=1,\ldots,m_\ell$, with periodic indexing
$m_\ell+1\equiv1$. The oriented time displacement from insertion $k$ to
insertion $k+1$ is the signed sum of the slice widths crossed by that
arc and can be written as
\begin{equation}
\begin{aligned}
\Delta t_{\ell;k,k+1}
&=
\tau_{\ell,k+1}-\tau_{\ell,k}
+\omega_{\ell;k,k+1}\beta,\\
D_{\ell;k,k+1}
&=
\exp\!\left(h\,\Delta t_{\ell;k,k+1}S^z\right),
\end{aligned}
\label{eq:field_arc_matrix}
\end{equation}
where $\omega_{\ell;k,k+1}\in\mathbb Z$ is the net number of forward
minus backward thermal-boundary crossings along that loop arc. The
slice contributions between the two insertions telescope, and
$\sum_k\omega_{\ell;k,k+1}=W_\ell$. Starting immediately before
insertion $1$, the ordered loop product is
\begin{equation}
\begin{aligned}
U_\ell^{(\mathcal O)}
={}&
D_{\ell;m_\ell,1}M_{\ell,m_\ell}
\cdots D_{\ell;1,2}M_{\ell,1}.
\end{aligned}
\label{eq:field_inserted_product}
\end{equation}
Substitution into the general ratio formula,
Eq.~\eqref{eq:general_loop_ratio_estimator}, gives
\begin{equation}
\begin{aligned}
&\left\langle
\mathcal T_\tau
\prod_{a=1}^{K}\widehat O_a(j_a,\tau_a)
\right\rangle_{H_h}\\
&\qquad=
\left\langle
\prod_{\ell\in\G_\tau}
\frac{
\tr U_\ell^{(\mathcal O)}
}{
2\cosh(\beta hW_\ell/2)
}
\right\rangle_{P_h}.
\end{aligned}
\label{eq:field_loop_estimator}
\end{equation}
Reversing the loop traversal reverses the matrix order and replaces
each factor by its dual, mapping the complete product to
$\Dual(U_\ell^{(\mathcal O)})$ up to a cyclic permutation. Its trace is
unchanged, while $W_\ell\to-W_\ell$ leaves the denominator invariant.
The estimator is therefore independent of the starting point and loop
orientation. No continuous vertex timestamps are required, and the
matrices between consecutive insertions are determined by the slice
boundaries and winding data. The contraction cost remains
$\mathcal O(K)$, independent of the operator-string length.

\paragraph*{Spatially varying longitudinal field.}
For spatially varying fields, the Zeeman term generally does not
commute with $H_0$. An exact construction that
remains entirely within time-sliced SSE is obtained by writing
\begin{equation}
\begin{aligned}
H_h
&=
E_0'
-
\sum_b\mathcal B_b
-
\sum_{j=1}^{N}\mathcal V_j,\\
\mathcal V_j
&=
c_j\Id+h_jS_j^z,
\qquad
E_0'=E_0+\sum_{j=1}^{N}c_j.
\end{aligned}
\label{eq:inhomogeneous_field_decomposition}
\end{equation}
We choose $c_j>|h_j|/2$ at every site. In the Marshall-rotated
$S^z$ basis, each $\mathcal V_j$ is diagonal with strictly positive
diagonal entries $c_j\pm h_j/2$. It is a vertical
two-leg vertex connecting the lower and upper legs on the same site,
with $|\mathcal K_v|=1$. These vertices do not change the connectivity
fixed by the bond operators, so the full configuration still decomposes
into disjoint, nonbranching loops.

The diagonal update in interval $s$ now proposes uniformly from the
$N_b$ diagonal bond operators $H_{b,1}$ and the $N$ single-site
operators $\mathcal V_j$. The acceptance probabilities follow
Eq.~\eqref{eq:diagonal_update_probabilities}, with $N_b$ replaced by
$N_b+N$ and with the diagonal matrix element of the selected operator.
The count $n_s$ includes every nonidentity event in the interval, both
bond vertices and single-site vertices. When the scan encounters either
$H_{b,1}$ or $\mathcal V_j$, removal to an identity slot is proposed
using its corresponding diagonal matrix element. Off-diagonal bond
vertices are handled by the usual loop update.

For a fixed uncolored graph, let $v\in\ell$ label the single-site
vertices encountered by loop $\ell$, with site $j_v$ and traversal
direction $\epsilon_v=\pm1$. If $\sigma=\pm1$ is the loop color, their
combined weight and heat-bath probability are
\begin{equation}
\begin{aligned}
w_\ell(\sigma)
&=
\prod_{v\in\ell}
\left(
 c_{j_v}
 +
 \frac{\sigma\epsilon_v h_{j_v}}{2}
\right)>0,\\
p_\ell(\sigma)
&=
\frac{w_\ell(\sigma)}
{w_\ell(+)+w_\ell(-)}.
\end{aligned}
\label{eq:inhomogeneous_loop_color_weight}
\end{equation}
Thus each loop can again be recolored independently, now with a weight
determined by the single-site vertices that it contains.

After the explicit spin colors and the sampled diagonal or off-diagonal
bond labels are marginalized, a single-site vertex contributes
\begin{equation}
D_v
=
c_{j_v}\Id
+
\epsilon_v h_{j_v}S^z.
\label{eq:inhomogeneous_field_vertex_matrix}
\end{equation}
The sign $\epsilon_v$ follows from $\Dual(S^z)=-S^z$ when the vertex is
traversed opposite to its defined index orientation. Since all $D_v$
are diagonal, the bare loop product and trace are
\begin{equation}
\begin{aligned}
U_\ell^{(0)}
&=
\prod_{v\in\ell}D_v,\\
\tr U_\ell^{(0)}
&=
w_\ell(+)+w_\ell(-)>0.
\end{aligned}
\label{eq:inhomogeneous_field_loop_weight}
\end{equation}
The strict inequality $c_j>|h_j|/2$ is a simple sufficient condition
that preserves support for arbitrary local insertions. For $h_j\neq 0$,
setting $c_j=|h_j|/2$ makes $\mathcal V_j$ proportional to a
rank-one projector. A loop that encounters incompatible projectors
can then have zero bare trace, while suitable off-diagonal insertions
reconnect the two spin sectors. Writing
$P_\uparrow=|\uparrow\rangle\langle\uparrow|$ and
$P_\downarrow=|\downarrow\rangle\langle\downarrow|$, for example,
$\tr(P_\downarrow S^-P_\uparrow S^+)=1$ although
$\tr(P_\downarrow P_\uparrow)=0$. Such a graph contributes to the
inserted numerator but is absent from partition-function sampling,
violating Eq.~\eqref{eq:positive_bare_loop_condition}.

For general insertions, the matrices $M_a$ and $D_v$ are multiplied in
their loop traversal order to form $U_\ell^{(\mathcal O)}$. Applying
Eq.~\eqref{eq:general_loop_ratio_estimator} gives
\begin{equation}
\begin{aligned}
&\left\langle
\mathcal T_\tau
\prod_{a=1}^{K}\widehat O_a(j_a,\tau_a)
\right\rangle_{H_h}\\
&\qquad=
\left\langle
\prod_{\ell\in\G_\tau}
\frac{
\tr U_\ell^{(\mathcal O)}
}{
\tr U_\ell^{(0)}
}
\right\rangle_{P_h^{\mathrm{site}}},
\end{aligned}
\label{eq:inhomogeneous_field_estimator}
\end{equation}
where $P_h^{\mathrm{site}}$ is the normalized uncolored-graph
distribution generated by the bond and single-site vertices. In the
scalar time-sliced factor of Eq.~\eqref{eq:sliced_coefficient}, bond
events carry $w_v=J_{b_v}/2$, while single-site events carry $w_v=1$;
their complete local matrices are retained in $D_v$. The contraction
cost on an affected loop also depends on the number of single-site
field vertices encountered between external insertions and is not
determined solely by $K$.

An alternative interaction-representation resummation treats the
spatially varying field through continuous vertical-segment factors
$D_s=\exp(\epsilon_sh_{j_s}\delta\tau_sS^z)$. It gives
$\tr U_\ell^{(0)}=2\cosh(A_\ell/2)$ with
$A_\ell=\sum_{s\in\ell}\epsilon_sh_{j_s}\delta\tau_s$, but requires
continuous vertex timestamps or an exact integration over the segment
lengths. The explicit single-site-vertex construction above remains
within fixed-length time-sliced SSE, introduces no Trotter error, and
requires no continuous-time variables. Strong fields can make the two
loop-color weights highly unequal, so long products of diagonal factors
may require numerical rescaling and some noncommuting observables may
have a reduced signal-to-noise ratio. When all $h_j$ vanish, the
single-site vertices can be omitted and the construction reduces to the
zero-field estimator.

\subsection{Higher-spin models via split-spin representations}
\label{app:split_spin}

The split-spin representation extends the construction to arbitrary
integer or half-integer spin magnitude $S$~\cite{TodoKato2001}. We
consider an unfrustrated antiferromagnetic Heisenberg model on a
bipartite lattice,
\begin{equation}
H = \sum_{\langle ij\rangle} J_{ij}\,\bm S_i\cdot\bm S_j,
\qquad J_{ij}>0.
\label{eq:high_spin_hamiltonian}
\end{equation}
Each physical spin is represented by $\nu=2S$ auxiliary spin-$1/2$
degrees of freedom,
\begin{equation}
\begin{aligned}
\bm S_i &= \sum_{\alpha=1}^{\nu} \bm s_{i,\alpha},
\qquad \nu=2S,\\
P_i^{\mathrm{sym}} &= \frac{1}{\nu!}
\sum_{\pi\in\mathfrak S_\nu} U_i(\pi),
\qquad
P^{\mathrm{sym}}=\prod_i P_i^{\mathrm{sym}},
\end{aligned}
\label{eq:split_spin_decomposition}
\end{equation}
where $U_i(\pi)$ permutes the $\nu$ auxiliary spins at site $i$.
The $2^{2S}$-dimensional auxiliary Hilbert space contains not only
the maximal-spin sector $S$, but also lower-spin sectors
$S-1,S-2,\ldots,S_{\min}$, with $S_{\min}=0$ for integer $S$ and
$S_{\min}=1/2$ for half-integer $S$. The group average
$P_i^{\mathrm{sym}}$ projects exactly onto the fully symmetric sector
of total spin $S$, whose dimension is $2S+1$, and removes all lower-spin
sectors. Thus the auxiliary representation has precisely the physical
spin-$S$ Hilbert space after projection, for both integer and
half-integer $S$.

For example, when $S=1$, two auxiliary spin-$1/2$ degrees of freedom
span a four-dimensional space with
$\frac12\otimes\frac12=1\oplus0$. The projector is
$P_i^{\mathrm{sym}}=\frac12(I_4+U_i^{\mathrm{swap}})$, which removes
the antisymmetric singlet and retains the three-dimensional symmetric
triplet. The physical bond interaction then expands as
$\bm S_i\cdot\bm S_j=\sum_{\alpha,\gamma=1}^{2}
\bm s_{i,\alpha}\cdot\bm s_{j,\gamma}$, giving four auxiliary
spin-$1/2$ antiferromagnetic bonds for each spin-$1$ bond.

For general $S$, the auxiliary Hamiltonian is
\begin{equation}
\widetilde H = \sum_{\langle ij\rangle} J_{ij}
\sum_{\alpha,\gamma=1}^{\nu}
\bm s_{i,\alpha}\cdot\bm s_{j,\gamma}.
\label{eq:split_spin_hamiltonian}
\end{equation}
Because $[\widetilde H,P^{\mathrm{sym}}]=0$ and
$(P^{\mathrm{sym}})^2=P^{\mathrm{sym}}$, repeated projections during
imaginary-time evolution are unnecessary. A single insertion of the
projector at the periodic imaginary-time boundary gives the exact
physical partition function,
$Z=\Tr_{\mathrm{aux}}[P^{\mathrm{sym}}e^{-\beta\widetilde H}]$.
The bulk evolution is therefore entirely expressed in terms of
spin-$1/2$ bond operators, while the physical spin-$S$ subspace is
selected at the boundary.

\paragraph*{Time-sliced SSE sampling and boundary permutations.}
We use the Marshall-rotated $S^z$ sampling basis of
Sec.~\ref{subsec:implementation}, applying the same $\pi$ rotation
about the $z$ axis to all $\nu=2S$ auxiliary spins on every site of
sublattice $B$. This collective rotation commutes with every on-site
permutation $U_i(\pi)$, so $P_i^{\mathrm{sym}}$ is unchanged. In the
physical spin basis, the shifted auxiliary bond operator is the
singlet projector
$\mathcal B_{i\alpha,j\gamma}
=J_{ij}(\frac14-\bm s_{i,\alpha}\cdot\bm s_{j,\gamma})$.
The Marshall rotation brings its matrix representation to the
sampling form of Sec.~\ref{subsec:implementation}, in which every
allowed diagonal and off-diagonal matrix element equals $J_{ij}/2$.
The boundary projector is a sum of permutation
connections, each with coefficient $1/\nu!>0$ and no permutation-parity
sign. The auxiliary bond vertices and boundary connections therefore
have nonnegative weights for both integer and half-integer $S$.

Each physical bond produces $\nu^2=(2S)^2$ auxiliary bonds, so the
diagonal update has $(2S)^2N_b$ candidate bonds. It follows
Sec.~\ref{subsec:implementation} and
Eq.~\eqref{eq:diagonal_update_probabilities}, with $N_b$ replaced by
$(2S)^2N_b$ and the diagonal matrix element taken from the selected
auxiliary bond operator. For antiparallel auxiliary spins, this matrix
element is $J_{ij}/2$ in the Marshall-rotated basis.

The on-site projector is implemented by a permutation
$\pi_i\in\mathfrak S_\nu$ at the periodic imaginary-time boundary
$\tau=\beta\equiv0$. Compatibility requires
\begin{equation*}
s_{i,\alpha}^z(\beta^-)
=s_{i,\pi_i(\alpha)}^z(0^+),
\qquad \alpha=1,\ldots,\nu.
\end{equation*}
For a compatible boundary spin configuration, all allowed permutations
have the same weight $1/\nu!$. If there are $n_\uparrow$ up spins and
$n_\downarrow$ down spins at the boundary, the compatible permutations
are precisely the $n_\uparrow!n_\downarrow!$ bijections that separately
match the up-spin lines and the down-spin lines. Thus, before each loop
update, $\pi_i$ can be resampled without rejection by independently
randomizing the matching of the up-spin lines and the matching of the
down-spin lines.

Each auxiliary bond vertex has a unique breakup, $|\mathcal K_v|=1$,
while each sampled boundary permutation specifies a unique set of
nonbranching connections. Once the boundary permutations are fixed,
no additional breakup assignment is required for measurement.
The full auxiliary space-time configuration therefore decomposes into
disjoint, nonbranching spin-$1/2$ loops. Each bare loop has
$U_\ell^{(0)}=\Id$ and $\tr U_\ell^{(0)}=2>0$, satisfying
Eq.~\eqref{eq:positive_bare_loop_condition}. Its two spin colors have
equal weight, so each loop can be flipped independently with
probability $1/2$. As in the reference model, we omit the common
Boltzmann factor associated with the energy shift
$E_0=S^2\sum_{\langle ij\rangle}J_{ij}$.
The resulting uncolored-graph partition function is
\begin{equation}
Z=\sum_{\G}w(\G)\,2^{N_\ell(\G)},
\label{eq:split_spin_loop_partition}
\end{equation}
where $w(\G)\geq0$ includes the time-sliced SSE coefficients, auxiliary
bond weights, and the boundary factor $(1/\nu!)^N$ from the $N$ on-site
symmetrizers.

\paragraph*{Loop-trace measurements.}
A physical spin-$S$ rotation factorizes exactly into $2S$ elementary
spin-$1/2$ rotations because auxiliary spin operators with distinct
labels commute,
\begin{equation}
R_j(\theta,\bm n)
=e^{i\theta\bm n\cdot\bm S_j}
=\prod_{\alpha=1}^{2S}
 e^{i\theta\bm n\cdot\bm s_{j,\alpha}}.
\label{eq:split_spin_rotation}
\end{equation}
Moreover, $[R_j(\theta,\bm n),P_j^{\mathrm{sym}}]=0$, so a single
boundary symmetrization suffices for multitime correlation functions.
Inserting a physical rotation at $(j,\tau)$ therefore amounts to
placing the same local matrix $e^{i\theta\bm n\cdot\bm s}$ (with
$\bm s=\bm\sigma/2$) on all $2S$ auxiliary-spin lines at that
space-time point, without constructing a
$(2S+1)\times(2S+1)$ matrix.

Every auxiliary bond is an antiferromagnetic singlet vertex, so each
auxiliary loop follows the spin-$1/2$ crossing rule of
Eq.~\eqref{eq:crossing_rules}. Forward and backward crossings of a
rotation contribute $M_a=e^{i\theta_a\bm n_a\cdot\bm s}$ and
$\Dual(M_a)=e^{-i\theta_a\bm n_a\cdot\bm s}$, respectively. Closed-loop
traces are invariant under a consistent local basis transformation,
so the contraction can be evaluated using the physical-basis crossing
rule even though the graph is sampled in the Marshall-rotated basis.
Accumulating the ordered product
$U_\ell=M_{\ell,m_\ell}\cdots M_{\ell,1}$ along each auxiliary loop
and applying Eq.~\eqref{eq:general_loop_ratio_estimator} gives
\begin{equation}
\begin{aligned}
&\left\langle
\mathcal T_\tau\prod_{a=1}^{K}
R_{j_a}(\theta_a,\bm n_a;\tau_a)
\right\rangle_\beta\\
&\qquad=
\left\langle
\prod_{\ell\in\G}\frac12\tr U_\ell
\right\rangle_{\mathrm{SSE}}.
\end{aligned}
\label{eq:split_spin_estimator}
\end{equation}
Each physical rotation generates at most $2S$ auxiliary insertions.
Thus $K$ rotations require at most $2SK$ elementary $2\times2$
matrix multiplications, giving an $\mathcal O(SK)$ contraction cost
independent of the SSE operator-string length.

More generally, any physical local spin-$S$ operator can be extended
to an auxiliary-space operator that preserves the symmetric subspace
and commutes with $P_j^{\mathrm{sym}}$. Such operators can be expressed
as finite linear combinations of products of auxiliary spin-$1/2$
operators. In particular, $\bm S_j=\sum_{\alpha=1}^{2S}
\bm s_{j,\alpha}$, and polynomials in $\bm S_j$ can be expanded in
products of the $\bm s_{j,\alpha}$. Every term can therefore be
evaluated on the same uncolored auxiliary-loop graph.

For $S>1/2$, a $\pi$ rotation is not proportional to a single spin
component. General $K$-point spin Green's functions can instead be
obtained by differentiating the rotation generating function,
\begin{equation}
\begin{aligned}
&\left\langle
\mathcal T_\tau\prod_{a=1}^{K}
\bm n_a\cdot\bm S_{j_a}(\tau_a)
\right\rangle_\beta\\
&=\left.i^{-K}
\Bigl(\prod_{b=1}^{K}\partial_{\theta_b}\Bigr)
\left\langle
\mathcal T_\tau\prod_{a=1}^{K}
R_{j_a}(\theta_a,\bm n_a;\tau_a)
\right\rangle_\beta
\right|_{\bm\theta=0}.
\end{aligned}
\label{eq:split_spin_correlator}
\end{equation}
Alternatively, expanding each
$\bm S_{j_a}=\sum_{\alpha=1}^{2S}\bm s_{j_a,\alpha}$ explicitly
produces up to $(2S)^K$ auxiliary spin-$1/2$ loop estimators. The
$\mathcal O(SK)$ contraction cost therefore applies directly to
finite-angle rotation products, but not generally to high-order spin
correlators evaluated through this explicit expansion.

\paragraph*{More general higher-spin interactions.}
The split-spin construction can also be considered for more general
$\mathrm{SU}(2)$-invariant higher-spin interactions, including the
spin-$1$ bilinear-biquadratic model
\begin{equation}
H_{\mathrm{BB}}=
\sum_{\langle ij\rangle}
\left[J_1\,\bm S_i\cdot\bm S_j
+J_2(\bm S_i\cdot\bm S_j)^2\right].
\label{eq:split_spin_biquadratic}
\end{equation}
For two spin-$1$ sites, the total-spin sectors
$S_{\mathrm{tot}}=0,1,2$ are selected by two-site projectors
$P_{ij}^{(S_{\mathrm{tot}})}$, which are distinct from the on-site
symmetrizer $P_i^{\mathrm{sym}}$. In particular,
\begin{equation*}
\begin{aligned}
P_{ij}^{(0)}
&=\frac13\left[(\bm S_i\cdot\bm S_j)^2-I_{ij}\right],\\
P_{ij}^{(2)}
&=\frac13 I_{ij}
+\frac12\bm S_i\cdot\bm S_j
+\frac16(\bm S_i\cdot\bm S_j)^2,
\end{aligned}
\end{equation*}
where $I_{ij}$ is the identity on the two-site spin-$1$ Hilbert space.
The sum $\sum_{\langle ij\rangle}P_{ij}^{(2)}$ penalizes the
$S_{\mathrm{tot}}=2$ bond sector and, up to an additive constant and
a positive overall scale, gives the Affleck--Kennedy--Lieb--Tasaki
(AKLT) Hamiltonian at $J_1>0$ and $J_2/J_1=1/3$~\cite{AffleckKennedyLiebTasaki1987}.

A split-spin rewriting alone does not guarantee the conditions
required by the loop-trace estimator. For general $(J_1,J_2)$,
including near the AKLT point, one must separately verify the
nonnegative, nonbranching two-leg decomposition of
Eq.~\eqref{eq:general_vertex_factorization} and the positive bare-loop
condition of Eq.~\eqref{eq:positive_bare_loop_condition}. Even if a
sign-free QMC representation exists in another basis, its compatibility
with the present loop-trace construction must be established for each
model.

\subsection{\texorpdfstring{$\mathrm{SU}(q)$}{SU(q)} loop models}
\label{app:suq_loops}

Relative to the spin-$1/2$ reference model, the bipartite
antiferromagnetic $\mathrm{SU}(q)$ loop construction makes three
direct replacements: the antiparallel singlet becomes a $q$-color
same-color singlet, the probability-$1/2$ loop flip becomes uniform
recoloring with probability $1/q$, and the reverse-crossing map
$\Dual(O)$ becomes the pure transpose $O^{\mathsf T}$.
We first derive the local vertex and sampling rules, then state the
loop-trace estimator, and finally collect implementation checks and
the limits of the construction.

\paragraph*{Model and time-sliced SSE sampling.}

We consider an $\mathrm{SU}(q)$ antiferromagnet on a bipartite
lattice, with the fundamental representation $\bm q$ on sublattice
$A$ and the conjugate representation $\overline{\bm q}$ on
sublattice $B$. Let $T^\mu$ ($\mu=1,\ldots,q^2-1$) denote the
Hermitian fundamental generators normalized by
$\tr(T^\mu T^\nu)=\delta^{\mu\nu}/2$, and let
$\overline T^\mu=-(T^\mu)^*$ denote the conjugate generators.
The nearest-neighbor Hamiltonian is
\begin{equation}
H_J =
J_H\sum_{\langle ij\rangle}
\sum_{\mu=1}^{q^2-1}
T_i^\mu\overline T_j^\mu,
\qquad J_H>0,
\label{eq:suq_heisenberg}
\end{equation}
where $i\in A$ and $j\in B$. For the singlet
$|\Omega_{ij}\rangle=q^{-1/2}\sum_{\alpha=1}^{q}
|\alpha\rangle_i|\bar\alpha\rangle_j$
and its projector
$P_{ij}^{(0)}=|\Omega_{ij}\rangle\langle\Omega_{ij}|$,
the $\mathrm{SU}(q)$ completeness relation gives
\begin{equation}
\sum_{\mu=1}^{q^2-1}
T_i^\mu\overline T_j^\mu
=
-\frac{q}{2}P_{ij}^{(0)}
+\frac{1}{2q}I_{ij},
\label{eq:suq_projector_identity}
\end{equation}
where $I_{ij}$ is the two-site identity. The shifted bond
operator is $\mathcal B_{ij}=JP_{ij}^{(0)}$, with
$J=J_Hq/2$. We omit the common Boltzmann factor associated
with the additive energy shift $E_0=J_HN_b/(2q)$.

In the local color bases $\{|\alpha\rangle\}$ and
$\{|\bar\beta\rangle\}$, the bond tensor factorizes as
\begin{equation}
\langle\alpha'\bar\beta'|\mathcal B_{ij}|
\alpha\bar\beta\rangle
=
\frac{J}{q}
\delta_{\alpha'\beta'}\delta_{\alpha\beta}.
\label{eq:suq_local_factorization}
\end{equation}
Every nonzero matrix element is strictly positive in this basis, so
no Marshall rotation is required. Relative to
Eq.~\eqref{eq:bond_tensor_factorization}, the antisymmetric turning
tensor $E$ is replaced by
$(I_q)_{\alpha\beta}=\delta_{\alpha\beta}$.
The vertex therefore satisfies
Eq.~\eqref{eq:general_vertex_factorization} with a unique
nonbranching horizontal pairing, $|\mathcal K_v|=1$.

The time-sliced SSE sampler follows
Sec.~\ref{subsec:implementation} with two changes.
First, the diagonal update of
Eq.~\eqref{eq:diagonal_update_probabilities} allows a bond insertion
when its endpoint colors match, $\alpha_i=\beta_j$, and every allowed
matrix element equals $J/q$. A diagonal vertex retains the common
pair color, $\alpha=\beta=\alpha'=\beta'$, whereas an off-diagonal
vertex changes it, $\alpha=\beta\ne\alpha'=\beta'$.
For $q>2$, an off-diagonal label does not uniquely determine the
outgoing color, so the outgoing color pair must be stored while the
color configuration is propagated. Second, the loop update assigns
each closed loop $\ell$ a new color
$\alpha_\ell\in\{1,\ldots,q\}$ independently and uniformly with
probability $1/q$. The vertex states and periodic-boundary colors are
then updated from these loop colors.

After marginalizing the explicit colors and the diagonal or
off-diagonal labels, every bare loop satisfies
$U_\ell^{(0)}=I_q$ and
$\tr U_\ell^{(0)}=q>0$, verifying
Eq.~\eqref{eq:positive_bare_loop_condition}. For the unrestricted
thermal trace, the uncolored graph distribution is
\begin{equation}
\begin{aligned}
Z&=\sum_{\G}w(\G)\,q^{N_\ell(\G)},\\
P(\G)&=\frac{w(\G)\,q^{N_\ell(\G)}}{Z},
\end{aligned}
\label{eq:suq_loop_partition}
\end{equation}
where $w(\G)\geq0$ is the scalar time-sliced weight of
Eq.~\eqref{eq:general_graph_weight}, with
$w_{\kappa_v}=J/q$. The factor $q^{N_\ell(\G)}$ sums the
independent colors of all closed loops.

\paragraph*{Loop-trace estimator.}

For arbitrary $q\times q$ matrices $A$ and $B$ acting in the
fundamental and conjugate representations, respectively, the local
singlet contraction is
\begin{equation}
\langle\Omega|A\otimes B|\Omega\rangle
=
\frac{1}{q}\tr(AB^{\mathsf T}).
\label{eq:suq_singlet_contraction}
\end{equation}
All Hamiltonian turning tensors are $I_q$, so reverse traversal only
exchanges the incoming and outgoing indices of an insertion:
\begin{equation}
M(O_a,\epsilon_a)
=
\begin{cases}
O_a, & \epsilon_a=+1,\\[2pt]
O_a^{\mathsf T}, & \epsilon_a=-1.
\end{cases}
\label{eq:suq_crossing_rules}
\end{equation}
Here $\epsilon_a$ is the local imaginary-time traversal direction.
Since every singlet connection changes both the sublattice and the
traversal direction, one may equivalently orient each loop forward on
sublattice $A$ and backward on sublattice $B$. This convention gives
$M_a=O_a$ for $j_a\in A$ and
$M_a=O_a^{\mathsf T}$ for $j_a\in B$, with each matrix expressed in
the local color basis of its representation.

For
$U_\ell=M_{\ell,m_\ell}\cdots M_{\ell,1}$, the inserted-to-bare
trace ratio is $\tr U_\ell/q$.
Equation~\eqref{eq:general_loop_ratio_estimator} therefore gives
\begin{equation}
\begin{aligned}
&\left\langle
\mathcal T_\tau
\prod_{a=1}^{K}\widehat O_a(j_a,\tau_a)
\right\rangle_\beta\\
&\qquad =
\left\langle
\prod_{\ell\in\G}
\frac{1}{q}\tr U_\ell
\right\rangle_{\mathrm{SSE}}.
\end{aligned}
\label{eq:suq_loop_estimator}
\end{equation}
Unaffected loops contribute $\tr I_q/q=1$ and need not be
contracted. Unequal-time insertions are evaluated by the exact
time-sliced construction without Trotter error. Changing the starting
point cyclically permutes $U_\ell$, while reversing the traversal
direction sends it to $U_\ell^{\mathsf T}$ up to a cyclic permutation.
The identity $\tr U_\ell^{\mathsf T}=\tr U_\ell$ makes the estimator
independent of both choices. For $q>2$, individual loop traces can be
complex, while the sampling probability $P(\G)$ remains nonnegative.
Once the connectivity and crossing lists are recorded, contracting
$K$ dense $q\times q$ matrices costs at most $\mathcal O(Kq^3)$,
with a lower cost for sparse matrices and no dependence on the SSE
operator-string length.

\paragraph*{Implementation details, checks, and scope.}

The event-list implementation of
Eqs.~\eqref{eq:multitime_list}--\eqref{eq:multitime_accumulation}
applies directly after initializing $U_\ell=I_q$ and replacing
$\Dual(O_a)$ by $O_a^{\mathsf T}$. For coincident noncommuting
insertions with prescribed product $O_r\cdots O_1$, forward traversal
encounters $O_1$ first and $O_r$ last, whereas backward traversal
encounters $O_r$ first and $O_1$ last. Left multiplication then gives
$O_1^{\mathsf T}\cdots O_r^{\mathsf T}
=(O_r\cdots O_1)^{\mathsf T}$.

For $q=2$, the conjugate basis satisfies
$|\bar\alpha\rangle_B=\sum_\beta
E_{\alpha\beta}|\beta\rangle_B$.
The change-of-basis matrix is $C=E^{\mathsf T}=E^{-1}$, so
$O_a^{(\mathrm{col})}=C^\dagger
O_a^{(\mathrm{phys})}C
=EO_a^{(\mathrm{phys})}E^{-1}$ and
\begin{equation*}
\bigl(O_a^{(\mathrm{col})}\bigr)^{\mathsf T}
=
E\bigl(O_a^{(\mathrm{phys})}\bigr)^{\mathsf T}E^{-1}.
\end{equation*}
This recovers the dual map of Eq.~\eqref{eq:crossing_rules}.
For a symmetry transformation $U\in\mathrm{SU}(q)$,
$R_A(U)=U$ and $R_B(U)=U^*$, hence
\begin{equation}
[R_B(U)]^{\mathsf T}=U^\dagger=U^{-1},
\qquad
(\overline T^\mu)^{\mathsf T}=-T^\mu.
\label{eq:suq_conjugate_rotation}
\end{equation}
These identities are specific to group elements and generators.
General complex matrices, nonunitary raising and lowering operators,
and matrix units used in RDM reconstruction require the pure transpose
$O_a^{\mathsf T}$ rather than $O_a^\dagger$ or $O_a^{-1}$.

The construction extends to Marshall-positive $\mathrm{SU}(q)$
interactions with nonnegative, nonbranching, color-independent
two-leg decompositions, including suitable models discussed in
Ref.~\cite{Kaul2015}. The $q$-color specialization also requires
independent, equally weighted colors on the resulting loops.
More general nonidentity two-leg tensors must be retained explicitly
and treated with Eq.~\eqref{eq:general_loop_ratio_estimator}, together
with a separate check of their bare loop traces. Branching vertices
violate Eq.~\eqref{eq:general_vertex_factorization}, and negative
bare-loop traces violate Eq.~\eqref{eq:positive_bare_loop_condition}.
Global constraints such as a fixed total color-charge sector couple
the colors of distinct loops and invalidate independent recoloring
and trace factorization. Such cases require a more general tensor
contraction or a separate verification of sampling support.

\subsection{Anisotropic XXZ models}
\label{app:anisotropic_xxz}

The loop-trace construction does not require an
$\mathrm{SU}(2)$-invariant Hamiltonian. Consider the spin-$1/2$
XXZ model
\begin{equation}
H_{\mathrm{XXZ}}
= \sum_{\langle ij\rangle}
\left[
-J_{xy}(S_i^x S_j^x + S_i^y S_j^y) + J_z S_i^z S_j^z
\right],
\label{eq:xxz_hamiltonian}
\end{equation}
where $J_{xy}>0$ and $\Delta=J_z/J_{xy}$. The transverse
exchange has nonpositive off-diagonal matrix elements in the $S^z$
basis. Antiferromagnetic transverse exchange on a bipartite lattice
maps to the same form through a $\pi$ rotation about the $z$ axis on
sublattice $B$, under which local insertions transform as
$O_j\mapsto\sigma_zO_j\sigma_z$ on that sublattice.

The XXZ model provides an explicit realization of the multiple-breakup
construction, $|\mathcal K_v|>1$, introduced in
Sec.~\ref{subsec:scope_extensions}. In the easy-plane regime, each bond
is decomposed directly into two nonbranching connections and every bare
loop has trace $2$. In the easy-axis regime, a discrete auxiliary field
converts the longitudinal interaction into local diagonal factors,
producing weighted loops in direct analogy with
Appendix~\ref{app:longitudinal_field}.

\paragraph*{Easy-plane regime ($|\Delta|\leq 1$).}

For $|\Delta|\leq1$, the shifted bond operator
$\mathcal B_{ij}=J_{xy}I_{ij}/4-H_{ij}$ admits the nonnegative,
nonbranching decomposition
\begin{equation}
\begin{aligned}
\mathcal B_{ij}
&=w_{\mathrm{ex}}P_{ij}^{\mathrm{ex}}
+w_{\mathrm{turn}}Q_{ij},\\
w_{\mathrm{ex}}
&=\frac{J_{xy}-J_z}{4},
\qquad
w_{\mathrm{turn}}
=\frac{J_{xy}+J_z}{4}.
\end{aligned}
\label{eq:xxz_graph_decomposition}
\end{equation}
The exchange operator has matrix elements
$\langle\alpha'\beta'|P_{ij}^{\mathrm{ex}}|\alpha\beta\rangle
=\delta_{\alpha'\beta}\delta_{\beta'\alpha}$ and carries identity
two-leg tensors $\Id$ along the crossing connections. The second
operator is $Q_{ij}=|\chi\rangle\langle\chi|$, where
$|\chi\rangle=|\uparrow\downarrow\rangle+
|\downarrow\uparrow\rangle$ is unnormalized. Its matrix elements are
$\langle\alpha'\beta'|Q_{ij}|\alpha\beta\rangle
=F_{\alpha'\beta'}F_{\alpha\beta}$, with the symmetric turning tensor
$F=\sigma_x$. Equation~\eqref{eq:xxz_graph_decomposition} therefore
fits Eq.~\eqref{eq:general_vertex_factorization}. Both breakups have
positive weight for $|\Delta|<1$, so $|\mathcal K_v|=2$. At
$\Delta=1$ only the horizontal turning breakup remains, while at
$\Delta=-1$ only the exchange breakup remains. Both endpoints thus
reduce to $|\mathcal K_v|=1$.

Colored operator-string configurations are sampled by the time-sliced
SSE method of Sec.~\ref{subsec:implementation}, using sign-free
diagonal and directed-loop updates~\cite{SyljuasenSandvik2002}.
Before measurement, one static breakup is assigned to each sampled
vertex of nonzero weight according to
Eq.~\eqref{eq:breakup_assignment}. A parallel diagonal vertex admits
only the exchange breakup, while an antiparallel diagonal vertex admits
only the horizontal turning breakup. Both choices have probability
$1$. An off-diagonal vertex admits both breakups, with
\begin{equation*}
p(\mathrm{ex}\mid\bm\lambda_v)=\frac{1-\Delta}{2},
\qquad
p(\mathrm{turn}\mid\bm\lambda_v)=\frac{1+\Delta}{2}.
\end{equation*}
Linking the assigned connections and marginalizing the explicit spin
colors gives the exact graph distribution of
Eq.~\eqref{eq:breakup_graph_marginal}. Exchange connections carry
$\Id$, while horizontal turns carry
$F^{\mathsf T}=F=\sigma_x$. The turns occur in pairs around every
closed loop, and $F^2=\Id$. Hence an unrestricted thermal trace gives
$U_\ell^{(0)}=\Id$ and $\tr U_\ell^{(0)}=2>0$, verifying
Eq.~\eqref{eq:positive_bare_loop_condition}. The partition function is
$Z=\sum_{\G}w(\G)2^{N_\ell(\G)}$, where $w(\G)$ is the scalar weight
of Eq.~\eqref{eq:general_graph_weight} with the factor
$w_{\mathrm{ex}}$ or $w_{\mathrm{turn}}$ selected at each vertex.

Absorbing $F$ into reverse-oriented segments gives the crossing rule
\begin{equation}
M(O_a,\epsilon_a)=
\begin{cases}
O_a, & \epsilon_a=+1,\\[2pt]
\Dual_F(O_a)\equiv F O_a^{\mathsf T}F^{-1},
& \epsilon_a=-1.
\end{cases}
\label{eq:xxz_crossing_rules}
\end{equation}
For the ordered product
$U_\ell=M_{\ell,m_\ell}\cdots M_{\ell,1}$, changing the starting point
produces a cyclic permutation. Reversing the traversal orientation
maps the product to $\Dual_F(U_\ell)$ up to a cyclic permutation.
Since $\Dual_F(AB)=\Dual_F(B)\Dual_F(A)$ and
$\tr\Dual_F(U)=\tr U$, the loop trace is independent of both choices.
Equation~\eqref{eq:general_loop_ratio_estimator} immediately gives
\begin{equation}
\begin{aligned}
&\left\langle
\mathcal T_\tau\prod_{a=1}^{K}
\widehat O_a(j_a,\tau_a)
\right\rangle_\beta\\
&\qquad=
\left\langle
\prod_{\ell\in\G}\frac12\tr U_\ell
\right\rangle_{\mathrm{SSE}}.
\end{aligned}
\label{eq:xxz_easyplane_estimator}
\end{equation}
The event-list implementation of
Eqs.~\eqref{eq:multitime_list}--\eqref{eq:multitime_accumulation}
applies with $\Dual$ replaced by $\Dual_F$. The contraction cost
remains $\mathcal O(K)$ throughout $|\Delta|\leq1$.

The crossing map satisfies
$\Dual_F(S^x)=S^x$, $\Dual_F(S^y)=S^y$, and
$\Dual_F(S^z)=-S^z$. A local rotation
$R_j=e^{i\theta_j\bm n_j\cdot\bm S_j}$ therefore enters a backward
crossing as
\begin{equation}
\Dual_F(R_j)=
\exp\!\left[
\frac{i\theta_j}{2}
\left(
n_j^x\sigma_x+n_j^y\sigma_y-n_j^z\sigma_z
\right)
\right],
\label{eq:xxz_rotation_dual}
\end{equation}
which need not equal $R_j^{-1}$. At the bipartite isotropic
antiferromagnetic point $\Delta=1$, one has
$w_{\mathrm{ex}}=0$. Combining $\Dual_F$ with the sublattice-$B$
basis transformation gives
$F(\sigma_zO_j\sigma_z)^{\mathsf T}F^{-1}
=EO_j^{\mathsf T}E^{-1}$, exactly recovering
Eq.~\eqref{eq:crossing_rules}.

\paragraph*{Easy-axis regime ($|\Delta|>1$).}

For $|\Delta|>1$, one coefficient in
Eq.~\eqref{eq:xxz_graph_decomposition} becomes negative.
Conventional easy-axis cluster decompositions restore positivity with
four-leg freezing vertices~\cite{Evertz2003}, but those vertices branch
across sites and violate
Eq.~\eqref{eq:general_vertex_factorization}. A nonbranching positive
representation follows by writing
$H_{\mathrm{XXZ}}=H_\perp+
J_z\sum_{\langle ij\rangle}S_i^zS_j^z$, with
$H_\perp=-J_{xy}\sum_{\langle ij\rangle}
(S_i^xS_j^x+S_i^yS_j^y)$. The shifted transverse operator
$\mathcal B_{ij}^{\perp}=J_{xy}I_{ij}/4+
J_{xy}(S_i^xS_j^x+S_i^yS_j^y)$ uses the $\Delta=0$
decomposition of Eq.~\eqref{eq:xxz_graph_decomposition}, with
$w_{\mathrm{ex}}=w_{\mathrm{turn}}=J_{xy}/4$. The longitudinal
operator is $\mathcal B_{ij}^z=cI_{ij}-J_zS_i^zS_j^z$, with
$c>|J_z|/4$. The combined energy shift is
$E_0=N_b(J_{xy}/4+c)$, whose common Boltzmann factor is omitted from
normalized observables. The exact discrete auxiliary-field
decomposition is
\begin{equation}
\mathcal B_{ij}^z=
\frac{a_z}{2}
\sum_{\eta=\pm1}
e^{\eta\lambda\sigma_i^z}
e^{-\varsigma\eta\lambda\sigma_j^z},
\label{eq:xxz_auxiliary_decomposition}
\end{equation}
where
\begin{equation}
\begin{gathered}
a_z=c-\frac{|J_z|}{4}>0,
\qquad
\varsigma=\operatorname{sgn}(J_z),\\
\cosh(2\lambda)=
\frac{c+|J_z|/4}{c-|J_z|/4}.
\end{gathered}
\label{eq:xxz_auxiliary_parameters}
\end{equation}

Equation~\eqref{eq:xxz_auxiliary_decomposition} is exact at the
SSE bond-operator level and introduces no Trotter error. It realizes
Eq.~\eqref{eq:general_vertex_factorization} with
$|\mathcal K_v|=2$, labeled by $\eta=\pm1$, and scalar weight
$w_\eta=a_z/2>0$. The vertical two-leg tensors are
$X^{(\eta)}=e^{\eta\lambda\sigma_i^z}$ and
$Y^{(\eta)}=e^{-\varsigma\eta\lambda\sigma_j^z}$. Once $\eta$ is
fixed, these factors propagate independently on sites $i$ and $j$ and
do not create a branch. Their structural role is the same as that of
the single-site field vertices in
Appendix~\ref{app:longitudinal_field}.

Time-sliced SSE samples colored configurations of the separated
transverse and longitudinal operators, using diagonal and directed-loop
updates~\cite{SyljuasenSandvik2002}. Before measurement, local graph
variables are assigned independently according to
Eq.~\eqref{eq:breakup_assignment}. A transverse vertex uses the
easy-plane rule at $\Delta=0$, so either breakup is selected with
probability $1/2$ at an off-diagonal vertex. At a longitudinal vertex,
let $z_i,z_j=\pm1$ denote the local $2S^z$ eigenvalues. The auxiliary
field is drawn from
\begin{equation*}
p(\eta\mid z_i,z_j)=
\frac{
e^{\eta\lambda(z_i-\varsigma z_j)}
}{
2\cosh[\lambda(z_i-\varsigma z_j)]
},
\qquad
\eta=\pm1.
\end{equation*}
Connecting all assigned transverse pairings through the longitudinal
factors and marginalizing the explicit spin colors gives the exact
auxiliary-graph distribution $P$ of
Eq.~\eqref{eq:breakup_graph_marginal}.

For a forward traversal of a longitudinal factor, with
$\epsilon_r=+1$, site $i$ contributes
$e^{+\eta\lambda\sigma_z}$ and site $j$ contributes
$e^{-\varsigma\eta\lambda\sigma_z}$. A backward traversal has
$\epsilon_r=-1$. Since
$\Dual_F(e^{\alpha\sigma_z})=e^{-\alpha\sigma_z}$, it reverses the
sign of the exponent. Both cases are represented by
$D_{\ell,r}=e^{\epsilon_rs_r\lambda\sigma_z}$, with $s_r=\eta$ on
site $i$ and $s_r=-\varsigma\eta$ on site $j$. The bare loop product
and trace are
\begin{equation}
\begin{aligned}
U_\ell^{(0)}
&=\prod_rD_{\ell,r}
=e^{A_\ell\sigma_z},\\
w_\ell^{(0)}
&=\tr U_\ell^{(0)}
=2\cosh A_\ell>0,
\end{aligned}
\label{eq:xxz_weighted_loop}
\end{equation}
where $A_\ell=\lambda\sum_r\epsilon_rs_r$. This verifies
Eq.~\eqref{eq:positive_bare_loop_condition}. Interleaving the
insertion matrices from Eq.~\eqref{eq:xxz_crossing_rules} with the
diagonal factors in traversal order defines
$U_\ell^{(\mathcal O)}$ and gives
\begin{equation}
\begin{aligned}
&\left\langle
\mathcal T_\tau\prod_{a=1}^{K}
\widehat O_a(j_a,\tau_a)
\right\rangle_\beta\\
&\qquad=
\left\langle
\prod_{\ell\in\G}
\frac{\tr U_\ell^{(\mathcal O)}}{2\cosh A_\ell}
\right\rangle_P.
\end{aligned}
\label{eq:xxz_weighted_estimator}
\end{equation}
Here
$P(\G)\propto w(\G)\prod_{\ell\in\G}2\cosh A_\ell$
is the normalized nonnegative auxiliary-graph distribution.
Reversing the traversal orientation sends
$U_\ell^{(\mathcal O)}$ to
$\Dual_F(U_\ell^{(\mathcal O)})$ up to a cyclic permutation and sends
$A_\ell$ to $-A_\ell$. The loop ratio is therefore invariant.

Two practical considerations apply in the easy-axis regime. The
diagonal factors $D_{\ell,r}$ generally do not commute with
off-diagonal insertions, so their order between insertions must be
retained. The contraction cost consequently depends on both $K$ and
the number of traversed longitudinal vertices. Strong easy-axis
anisotropy can also produce large $|A_\ell|$ and highly unequal
loop-color weights. Long matrix products then require numerical
rescaling, and some observables may have a reduced signal-to-noise
ratio. One useful mitigation is to retain the isotropic contribution
$J_z=\varsigma J_{xy}$ in the transverse bond operator and decouple
only the residual longitudinal coupling
$J_z'=\varsigma(|J_z|-J_{xy})$. At fixed $c$, this reduces the
auxiliary-field strength $\lambda$.

\bibliography{reference}

\begin{thebibliography}{49}%
\makeatletter
\providecommand \@ifxundefined [1]{%
 \@ifx{#1\undefined}
}%
\providecommand \@ifnum [1]{%
 \ifnum #1\expandafter \@firstoftwo
 \else \expandafter \@secondoftwo
 \fi
}%
\providecommand \@ifx [1]{%
 \ifx #1\expandafter \@firstoftwo
 \else \expandafter \@secondoftwo
 \fi
}%
\providecommand \natexlab [1]{#1}%
\providecommand \enquote  [1]{``#1''}%
\providecommand \bibnamefont  [1]{#1}%
\providecommand \bibfnamefont [1]{#1}%
\providecommand \citenamefont [1]{#1}%
\providecommand \href@noop [0]{\@secondoftwo}%
\providecommand \href [0]{\begingroup \@sanitize@url \@href}%
\providecommand \@href[1]{\@@startlink{#1}\@@href}%
\providecommand \@@href[1]{\endgroup#1\@@endlink}%
\providecommand \@sanitize@url [0]{\catcode `\\12\catcode `\$12\catcode `\&12\catcode `\#12\catcode `\^12\catcode `\_12\catcode `\%12\relax}%
\providecommand \@@startlink[1]{}%
\providecommand \@@endlink[0]{}%
\providecommand \url  [0]{\begingroup\@sanitize@url \@url }%
\providecommand \@url [1]{\endgroup\@href {#1}{\urlprefix }}%
\providecommand \urlprefix  [0]{URL }%
\providecommand \Eprint [0]{\href }%
\providecommand \doibase [0]{https://doi.org/}%
\providecommand \selectlanguage [0]{\@gobble}%
\providecommand \bibinfo  [0]{\@secondoftwo}%
\providecommand \bibfield  [0]{\@secondoftwo}%
\providecommand \translation [1]{[#1]}%
\providecommand \BibitemOpen [0]{}%
\providecommand \bibitemStop [0]{}%
\providecommand \bibitemNoStop [0]{.\EOS\space}%
\providecommand \EOS [0]{\spacefactor3000\relax}%
\providecommand \BibitemShut  [1]{\csname bibitem#1\endcsname}%
\let\auto@bib@innerbib\@empty
\bibitem [{\citenamefont {Kugler}\ \emph {et~al.}(2021)\citenamefont {Kugler}, \citenamefont {Lee},\ and\ \citenamefont {von Delft}}]{KuglerLeeVonDelft2021}%
  \BibitemOpen
  \bibfield  {author} {\bibinfo {author} {\bibfnamefont {F.~B.}\ \bibnamefont {Kugler}}, \bibinfo {author} {\bibfnamefont {S.-S.~B.}\ \bibnamefont {Lee}},\ and\ \bibinfo {author} {\bibfnamefont {J.}~\bibnamefont {von Delft}},\ }\href {https://doi.org/10.1103/PhysRevX.11.041006} {\bibfield  {journal} {\bibinfo  {journal} {Phys. Rev. X}\ }\textbf {\bibinfo {volume} {11}},\ \bibinfo {pages} {041006} (\bibinfo {year} {2021})}\BibitemShut {NoStop}%
\bibitem [{\citenamefont {Wan}\ and\ \citenamefont {Armitage}(2019)}]{WanArmitage2019}%
  \BibitemOpen
  \bibfield  {author} {\bibinfo {author} {\bibfnamefont {Y.}~\bibnamefont {Wan}}\ and\ \bibinfo {author} {\bibfnamefont {N.~P.}\ \bibnamefont {Armitage}},\ }\href {https://doi.org/10.1103/PhysRevLett.122.257401} {\bibfield  {journal} {\bibinfo  {journal} {Phys. Rev. Lett.}\ }\textbf {\bibinfo {volume} {122}},\ \bibinfo {pages} {257401} (\bibinfo {year} {2019})}\BibitemShut {NoStop}%
\bibitem [{\citenamefont {Patil}\ \emph {et~al.}(2017)\citenamefont {Patil}, \citenamefont {Tang}, \citenamefont {Katz},\ and\ \citenamefont {Sandvik}}]{Patil2017}%
  \BibitemOpen
  \bibfield  {author} {\bibinfo {author} {\bibfnamefont {P.}~\bibnamefont {Patil}}, \bibinfo {author} {\bibfnamefont {Y.}~\bibnamefont {Tang}}, \bibinfo {author} {\bibfnamefont {E.}~\bibnamefont {Katz}},\ and\ \bibinfo {author} {\bibfnamefont {A.~W.}\ \bibnamefont {Sandvik}},\ }\href {https://doi.org/10.1103/PhysRevB.96.045140} {\bibfield  {journal} {\bibinfo  {journal} {Phys. Rev. B}\ }\textbf {\bibinfo {volume} {96}},\ \bibinfo {pages} {045140} (\bibinfo {year} {2017})}\BibitemShut {NoStop}%
\bibitem [{\citenamefont {Patil}\ \emph {et~al.}(2018)\citenamefont {Patil}, \citenamefont {Katz},\ and\ \citenamefont {Sandvik}}]{Patil2018}%
  \BibitemOpen
  \bibfield  {author} {\bibinfo {author} {\bibfnamefont {P.}~\bibnamefont {Patil}}, \bibinfo {author} {\bibfnamefont {E.}~\bibnamefont {Katz}},\ and\ \bibinfo {author} {\bibfnamefont {A.~W.}\ \bibnamefont {Sandvik}},\ }\href {https://doi.org/10.1103/PhysRevB.98.014414} {\bibfield  {journal} {\bibinfo  {journal} {Phys. Rev. B}\ }\textbf {\bibinfo {volume} {98}},\ \bibinfo {pages} {014414} (\bibinfo {year} {2018})}\BibitemShut {NoStop}%
\bibitem [{\citenamefont {Osborn}\ and\ \citenamefont {Petkou}(1994)}]{OsbornPetkou1994}%
  \BibitemOpen
  \bibfield  {author} {\bibinfo {author} {\bibfnamefont {H.}~\bibnamefont {Osborn}}\ and\ \bibinfo {author} {\bibfnamefont {A.}~\bibnamefont {Petkou}},\ }\href {https://doi.org/10.1006/aphy.1994.1045} {\bibfield  {journal} {\bibinfo  {journal} {Ann. Phys. (N.Y.)}\ }\textbf {\bibinfo {volume} {231}},\ \bibinfo {pages} {311} (\bibinfo {year} {1994})}\BibitemShut {NoStop}%
\bibitem [{\citenamefont {Li}\ and\ \citenamefont {Haldane}(2008)}]{LiHaldane2008}%
  \BibitemOpen
  \bibfield  {author} {\bibinfo {author} {\bibfnamefont {H.}~\bibnamefont {Li}}\ and\ \bibinfo {author} {\bibfnamefont {F.~D.~M.}\ \bibnamefont {Haldane}},\ }\href {https://doi.org/10.1103/PhysRevLett.101.010504} {\bibfield  {journal} {\bibinfo  {journal} {Phys. Rev. Lett.}\ }\textbf {\bibinfo {volume} {101}},\ \bibinfo {pages} {010504} (\bibinfo {year} {2008})}\BibitemShut {NoStop}%
\bibitem [{\citenamefont {Metlitski}\ and\ \citenamefont {Grover}(2011)}]{MetlitskiGrover2011}%
  \BibitemOpen
  \bibfield  {author} {\bibinfo {author} {\bibfnamefont {M.~A.}\ \bibnamefont {Metlitski}}\ and\ \bibinfo {author} {\bibfnamefont {T.}~\bibnamefont {Grover}},\ }\href {https://doi.org/10.48550/arXiv.1112.5166} {\bibinfo {title} {Entanglement entropy of systems with spontaneously broken continuous symmetry}} (\bibinfo {year} {2011}),\ \Eprint {https://arxiv.org/abs/1112.5166} {arXiv:1112.5166 [cond-mat.str-el]} \BibitemShut {NoStop}%
\bibitem [{\citenamefont {Kolley}\ \emph {et~al.}(2013)\citenamefont {Kolley}, \citenamefont {Depenbrock}, \citenamefont {McCulloch}, \citenamefont {Schollw{\"o}ck},\ and\ \citenamefont {Alba}}]{KolleyEtAl2013}%
  \BibitemOpen
  \bibfield  {author} {\bibinfo {author} {\bibfnamefont {F.}~\bibnamefont {Kolley}}, \bibinfo {author} {\bibfnamefont {S.}~\bibnamefont {Depenbrock}}, \bibinfo {author} {\bibfnamefont {I.~P.}\ \bibnamefont {McCulloch}}, \bibinfo {author} {\bibfnamefont {U.}~\bibnamefont {Schollw{\"o}ck}},\ and\ \bibinfo {author} {\bibfnamefont {V.}~\bibnamefont {Alba}},\ }\href {https://doi.org/10.1103/PhysRevB.88.144426} {\bibfield  {journal} {\bibinfo  {journal} {Phys. Rev. B}\ }\textbf {\bibinfo {volume} {88}},\ \bibinfo {pages} {144426} (\bibinfo {year} {2013})}\BibitemShut {NoStop}%
\bibitem [{\citenamefont {Mao}\ \emph {et~al.}(2026)\citenamefont {Mao}, \citenamefont {Wang}, \citenamefont {Chen},\ and\ \citenamefont {Yan}}]{MaoEtAl2026CriticalES}%
  \BibitemOpen
  \bibfield  {author} {\bibinfo {author} {\bibfnamefont {B.-B.}\ \bibnamefont {Mao}}, \bibinfo {author} {\bibfnamefont {Z.}~\bibnamefont {Wang}}, \bibinfo {author} {\bibfnamefont {B.-B.}\ \bibnamefont {Chen}},\ and\ \bibinfo {author} {\bibfnamefont {Z.}~\bibnamefont {Yan}},\ }\href {https://doi.org/10.1103/7j21-l3pg} {\bibfield  {journal} {\bibinfo  {journal} {Phys. Rev. Lett.}\ }\textbf {\bibinfo {volume} {136}},\ \bibinfo {pages} {046401} (\bibinfo {year} {2026})}\BibitemShut {NoStop}%
\bibitem [{\citenamefont {Kadanoff}\ and\ \citenamefont {Ceva}(1971)}]{KadanoffCeva1971}%
  \BibitemOpen
  \bibfield  {author} {\bibinfo {author} {\bibfnamefont {L.~P.}\ \bibnamefont {Kadanoff}}\ and\ \bibinfo {author} {\bibfnamefont {H.}~\bibnamefont {Ceva}},\ }\href {https://doi.org/10.1103/PhysRevB.3.3918} {\bibfield  {journal} {\bibinfo  {journal} {Phys. Rev. B}\ }\textbf {\bibinfo {volume} {3}},\ \bibinfo {pages} {3918} (\bibinfo {year} {1971})}\BibitemShut {NoStop}%
\bibitem [{\citenamefont {Song}\ \emph {et~al.}(2012)\citenamefont {Song}, \citenamefont {Rachel}, \citenamefont {Flindt}, \citenamefont {Klich}, \citenamefont {Laflorencie},\ and\ \citenamefont {Le~Hur}}]{Song2012}%
  \BibitemOpen
  \bibfield  {author} {\bibinfo {author} {\bibfnamefont {H.~F.}\ \bibnamefont {Song}}, \bibinfo {author} {\bibfnamefont {S.}~\bibnamefont {Rachel}}, \bibinfo {author} {\bibfnamefont {C.}~\bibnamefont {Flindt}}, \bibinfo {author} {\bibfnamefont {I.}~\bibnamefont {Klich}}, \bibinfo {author} {\bibfnamefont {N.}~\bibnamefont {Laflorencie}},\ and\ \bibinfo {author} {\bibfnamefont {K.}~\bibnamefont {Le~Hur}},\ }\href {https://doi.org/10.1103/PhysRevB.85.035409} {\bibfield  {journal} {\bibinfo  {journal} {Phys. Rev. B}\ }\textbf {\bibinfo {volume} {85}},\ \bibinfo {pages} {035409} (\bibinfo {year} {2012})}\BibitemShut {NoStop}%
\bibitem [{\citenamefont {Collura}\ \emph {et~al.}(2017)\citenamefont {Collura}, \citenamefont {Essler},\ and\ \citenamefont {Groha}}]{Collura2017}%
  \BibitemOpen
  \bibfield  {author} {\bibinfo {author} {\bibfnamefont {M.}~\bibnamefont {Collura}}, \bibinfo {author} {\bibfnamefont {F.~H.~L.}\ \bibnamefont {Essler}},\ and\ \bibinfo {author} {\bibfnamefont {S.}~\bibnamefont {Groha}},\ }\href {https://doi.org/10.1088/1751-8121/aa87dd} {\bibfield  {journal} {\bibinfo  {journal} {J. Phys. A: Math. Theor.}\ }\textbf {\bibinfo {volume} {50}},\ \bibinfo {pages} {414002} (\bibinfo {year} {2017})}\BibitemShut {NoStop}%
\bibitem [{\citenamefont {Zhao}\ \emph {et~al.}(2021)\citenamefont {Zhao}, \citenamefont {Yan}, \citenamefont {Cheng},\ and\ \citenamefont {Meng}}]{zhaohigherform2021}%
  \BibitemOpen
  \bibfield  {author} {\bibinfo {author} {\bibfnamefont {J.}~\bibnamefont {Zhao}}, \bibinfo {author} {\bibfnamefont {Z.}~\bibnamefont {Yan}}, \bibinfo {author} {\bibfnamefont {M.}~\bibnamefont {Cheng}},\ and\ \bibinfo {author} {\bibfnamefont {Z.~Y.}\ \bibnamefont {Meng}},\ }\href {https://doi.org/10.1103/PhysRevResearch.3.033024} {\bibfield  {journal} {\bibinfo  {journal} {Phys. Rev. Res.}\ }\textbf {\bibinfo {volume} {3}},\ \bibinfo {pages} {033024} (\bibinfo {year} {2021})}\BibitemShut {NoStop}%
\bibitem [{\citenamefont {Wang}\ \emph {et~al.}(2021)\citenamefont {Wang}, \citenamefont {Cheng},\ and\ \citenamefont {Meng}}]{WangChengMeng2021}%
  \BibitemOpen
  \bibfield  {author} {\bibinfo {author} {\bibfnamefont {Y.-C.}\ \bibnamefont {Wang}}, \bibinfo {author} {\bibfnamefont {M.}~\bibnamefont {Cheng}},\ and\ \bibinfo {author} {\bibfnamefont {Z.~Y.}\ \bibnamefont {Meng}},\ }\href {https://doi.org/10.1103/PhysRevB.104.L081109} {\bibfield  {journal} {\bibinfo  {journal} {Phys. Rev. B}\ }\textbf {\bibinfo {volume} {104}},\ \bibinfo {pages} {L081109} (\bibinfo {year} {2021})}\BibitemShut {NoStop}%
\bibitem [{\citenamefont {Wang}\ \emph {et~al.}(2022)\citenamefont {Wang}, \citenamefont {Ma}, \citenamefont {Cheng},\ and\ \citenamefont {Meng}}]{WangEtAl2022Disorder}%
  \BibitemOpen
  \bibfield  {author} {\bibinfo {author} {\bibfnamefont {Y.-C.}\ \bibnamefont {Wang}}, \bibinfo {author} {\bibfnamefont {N.}~\bibnamefont {Ma}}, \bibinfo {author} {\bibfnamefont {M.}~\bibnamefont {Cheng}},\ and\ \bibinfo {author} {\bibfnamefont {Z.~Y.}\ \bibnamefont {Meng}},\ }\href {https://doi.org/10.21468/SciPostPhys.13.6.123} {\bibfield  {journal} {\bibinfo  {journal} {SciPost Phys.}\ }\textbf {\bibinfo {volume} {13}},\ \bibinfo {pages} {123} (\bibinfo {year} {2022})}\BibitemShut {NoStop}%
\bibitem [{\citenamefont {Sandvik}(2010)}]{Sandvik2010Computational}%
  \BibitemOpen
  \bibfield  {author} {\bibinfo {author} {\bibfnamefont {A.~W.}\ \bibnamefont {Sandvik}},\ }\href {https://doi.org/10.1063/1.3518900} {\bibfield  {journal} {\bibinfo  {journal} {AIP Conf. Proc.}\ }\textbf {\bibinfo {volume} {1297}},\ \bibinfo {pages} {135} (\bibinfo {year} {2010})}\BibitemShut {NoStop}%
\bibitem [{\citenamefont {Prokof'ev}\ \emph {et~al.}(1998)\citenamefont {Prokof'ev}, \citenamefont {Svistunov},\ and\ \citenamefont {Tupitsyn}}]{Prokofev1998}%
  \BibitemOpen
  \bibfield  {author} {\bibinfo {author} {\bibfnamefont {N.~V.}\ \bibnamefont {Prokof'ev}}, \bibinfo {author} {\bibfnamefont {B.~V.}\ \bibnamefont {Svistunov}},\ and\ \bibinfo {author} {\bibfnamefont {I.~S.}\ \bibnamefont {Tupitsyn}},\ }\href {https://doi.org/10.1134/1.558661} {\bibfield  {journal} {\bibinfo  {journal} {J. Exp. Theor. Phys.}\ }\textbf {\bibinfo {volume} {87}},\ \bibinfo {pages} {310} (\bibinfo {year} {1998})}\BibitemShut {NoStop}%
\bibitem [{\citenamefont {Gunacker}\ \emph {et~al.}(2015)\citenamefont {Gunacker}, \citenamefont {Wallerberger}, \citenamefont {Gull}, \citenamefont {Hausoel}, \citenamefont {Sangiovanni},\ and\ \citenamefont {Held}}]{Gunacker2015}%
  \BibitemOpen
  \bibfield  {author} {\bibinfo {author} {\bibfnamefont {P.}~\bibnamefont {Gunacker}}, \bibinfo {author} {\bibfnamefont {M.}~\bibnamefont {Wallerberger}}, \bibinfo {author} {\bibfnamefont {E.}~\bibnamefont {Gull}}, \bibinfo {author} {\bibfnamefont {A.}~\bibnamefont {Hausoel}}, \bibinfo {author} {\bibfnamefont {G.}~\bibnamefont {Sangiovanni}},\ and\ \bibinfo {author} {\bibfnamefont {K.}~\bibnamefont {Held}},\ }\href {https://doi.org/10.1103/PhysRevB.92.155102} {\bibfield  {journal} {\bibinfo  {journal} {Phys. Rev. B}\ }\textbf {\bibinfo {volume} {92}},\ \bibinfo {pages} {155102} (\bibinfo {year} {2015})}\BibitemShut {NoStop}%
\bibitem [{\citenamefont {Lingua}\ \emph {et~al.}(2018)\citenamefont {Lingua}, \citenamefont {Capogrosso-Sansone}, \citenamefont {Safavi-Naini}, \citenamefont {Jahangiri},\ and\ \citenamefont {Penna}}]{Lingua2018}%
  \BibitemOpen
  \bibfield  {author} {\bibinfo {author} {\bibfnamefont {F.}~\bibnamefont {Lingua}}, \bibinfo {author} {\bibfnamefont {B.}~\bibnamefont {Capogrosso-Sansone}}, \bibinfo {author} {\bibfnamefont {A.}~\bibnamefont {Safavi-Naini}}, \bibinfo {author} {\bibfnamefont {A.~J.}\ \bibnamefont {Jahangiri}},\ and\ \bibinfo {author} {\bibfnamefont {V.}~\bibnamefont {Penna}},\ }\href {https://doi.org/10.1088/1402-4896/aadd7a} {\bibfield  {journal} {\bibinfo  {journal} {Phys. Scr.}\ }\textbf {\bibinfo {volume} {93}},\ \bibinfo {pages} {105402} (\bibinfo {year} {2018})}\BibitemShut {NoStop}%
\bibitem [{\citenamefont {Mao}\ \emph {et~al.}(2025)\citenamefont {Mao}, \citenamefont {Ding}, \citenamefont {Wang}, \citenamefont {Hu},\ and\ \citenamefont {Yan}}]{Mao2025RDM}%
  \BibitemOpen
  \bibfield  {author} {\bibinfo {author} {\bibfnamefont {B.-B.}\ \bibnamefont {Mao}}, \bibinfo {author} {\bibfnamefont {Y.-M.}\ \bibnamefont {Ding}}, \bibinfo {author} {\bibfnamefont {Z.}~\bibnamefont {Wang}}, \bibinfo {author} {\bibfnamefont {S.}~\bibnamefont {Hu}},\ and\ \bibinfo {author} {\bibfnamefont {Z.}~\bibnamefont {Yan}},\ }\href {https://doi.org/10.1038/s41467-025-58058-0} {\bibfield  {journal} {\bibinfo  {journal} {Nat. Commun.}\ }\textbf {\bibinfo {volume} {16}},\ \bibinfo {pages} {2880} (\bibinfo {year} {2025})}\BibitemShut {NoStop}%
\bibitem [{\citenamefont {Chincholi}\ \emph {et~al.}(2026)\citenamefont {Chincholi}, \citenamefont {Capponi},\ and\ \citenamefont {Alet}}]{Chincholi2026CDM}%
  \BibitemOpen
  \bibfield  {author} {\bibinfo {author} {\bibfnamefont {A.}~\bibnamefont {Chincholi}}, \bibinfo {author} {\bibfnamefont {S.}~\bibnamefont {Capponi}},\ and\ \bibinfo {author} {\bibfnamefont {F.}~\bibnamefont {Alet}},\ }\href {https://doi.org/10.1103/fn6m-fbw2} {\bibfield  {journal} {\bibinfo  {journal} {Phys. Rev. B}\ }\textbf {\bibinfo {volume} {113}},\ \bibinfo {pages} {035122} (\bibinfo {year} {2026})}\BibitemShut {NoStop}%
\bibitem [{\citenamefont {Tarabunga}\ and\ \citenamefont {Ding}(2025)}]{TarabungaDing2025}%
  \BibitemOpen
  \bibfield  {author} {\bibinfo {author} {\bibfnamefont {P.~S.}\ \bibnamefont {Tarabunga}}\ and\ \bibinfo {author} {\bibfnamefont {Y.-M.}\ \bibnamefont {Ding}},\ }\href {https://doi.org/10.1103/fq8z-y55j} {\bibfield  {journal} {\bibinfo  {journal} {Phys. Rev. Lett.}\ }\textbf {\bibinfo {volume} {135}},\ \bibinfo {pages} {200403} (\bibinfo {year} {2025})}\BibitemShut {NoStop}%
\bibitem [{\citenamefont {Wang}\ \emph {et~al.}(2026{\natexlab{a}})\citenamefont {Wang}, \citenamefont {Liu}, \citenamefont {Mao}, \citenamefont {Wang},\ and\ \citenamefont {Yan}}]{Wang2026BRA}%
  \BibitemOpen
  \bibfield  {author} {\bibinfo {author} {\bibfnamefont {Z.}~\bibnamefont {Wang}}, \bibinfo {author} {\bibfnamefont {Z.}~\bibnamefont {Liu}}, \bibinfo {author} {\bibfnamefont {B.-B.}\ \bibnamefont {Mao}}, \bibinfo {author} {\bibfnamefont {Z.}~\bibnamefont {Wang}},\ and\ \bibinfo {author} {\bibfnamefont {Z.}~\bibnamefont {Yan}},\ }\href {https://doi.org/10.1038/s41467-025-67324-0} {\bibfield  {journal} {\bibinfo  {journal} {Nat. Commun.}\ }\textbf {\bibinfo {volume} {17}},\ \bibinfo {pages} {679} (\bibinfo {year} {2026}{\natexlab{a}})}\BibitemShut {NoStop}%
\bibitem [{\citenamefont {Wang}\ \emph {et~al.}(2026{\natexlab{b}})\citenamefont {Wang}, \citenamefont {Wang}, \citenamefont {Mao},\ and\ \citenamefont {Yan}}]{Wang2026GRDM}%
  \BibitemOpen
  \bibfield  {author} {\bibinfo {author} {\bibfnamefont {Z.}~\bibnamefont {Wang}}, \bibinfo {author} {\bibfnamefont {Z.}~\bibnamefont {Wang}}, \bibinfo {author} {\bibfnamefont {B.-B.}\ \bibnamefont {Mao}},\ and\ \bibinfo {author} {\bibfnamefont {Z.}~\bibnamefont {Yan}},\ }\href {https://doi.org/10.48550/arXiv.2603.10948} {\bibinfo {title} {Generalized reduced-density-matrix quantum {Monte Carlo} gives access to more}} (\bibinfo {year} {2026}{\natexlab{b}}),\ \Eprint {https://arxiv.org/abs/2603.10948} {arXiv:2603.10948 [cond-mat.str-el]} \BibitemShut {NoStop}%
\bibitem [{\citenamefont {Ezzell}\ and\ \citenamefont {Hen}(2026)}]{EzzellHen2026}%
  \BibitemOpen
  \bibfield  {author} {\bibinfo {author} {\bibfnamefont {N.}~\bibnamefont {Ezzell}}\ and\ \bibinfo {author} {\bibfnamefont {I.}~\bibnamefont {Hen}},\ }\href {https://doi.org/10.1016/j.cpc.2026.110019} {\bibfield  {journal} {\bibinfo  {journal} {Comput. Phys. Commun.}\ }\textbf {\bibinfo {volume} {321}},\ \bibinfo {pages} {110019} (\bibinfo {year} {2026})}\BibitemShut {NoStop}%
\bibitem [{\citenamefont {Evertz}\ \emph {et~al.}(1993)\citenamefont {Evertz}, \citenamefont {Lana},\ and\ \citenamefont {Marcu}}]{EvertzLanaMarcu1993}%
  \BibitemOpen
  \bibfield  {author} {\bibinfo {author} {\bibfnamefont {H.~G.}\ \bibnamefont {Evertz}}, \bibinfo {author} {\bibfnamefont {G.}~\bibnamefont {Lana}},\ and\ \bibinfo {author} {\bibfnamefont {M.}~\bibnamefont {Marcu}},\ }\href {https://doi.org/10.1103/PhysRevLett.70.875} {\bibfield  {journal} {\bibinfo  {journal} {Phys. Rev. Lett.}\ }\textbf {\bibinfo {volume} {70}},\ \bibinfo {pages} {875} (\bibinfo {year} {1993})}\BibitemShut {NoStop}%
\bibitem [{\citenamefont {Sandvik}(1999)}]{Sandvik1999}%
  \BibitemOpen
  \bibfield  {author} {\bibinfo {author} {\bibfnamefont {A.~W.}\ \bibnamefont {Sandvik}},\ }\href {https://doi.org/10.1103/PhysRevB.59.R14157} {\bibfield  {journal} {\bibinfo  {journal} {Phys. Rev. B}\ }\textbf {\bibinfo {volume} {59}},\ \bibinfo {pages} {R14157} (\bibinfo {year} {1999})}\BibitemShut {NoStop}%
\bibitem [{\citenamefont {Evertz}(2003)}]{Evertz2003}%
  \BibitemOpen
  \bibfield  {author} {\bibinfo {author} {\bibfnamefont {H.~G.}\ \bibnamefont {Evertz}},\ }\href {https://doi.org/10.1080/0001873021000049195} {\bibfield  {journal} {\bibinfo  {journal} {Adv. Phys.}\ }\textbf {\bibinfo {volume} {52}},\ \bibinfo {pages} {1} (\bibinfo {year} {2003})}\BibitemShut {NoStop}%
\bibitem [{\citenamefont {Brower}\ \emph {et~al.}(1998)\citenamefont {Brower}, \citenamefont {Chandrasekharan},\ and\ \citenamefont {Wiese}}]{BCW1998}%
  \BibitemOpen
  \bibfield  {author} {\bibinfo {author} {\bibfnamefont {R.}~\bibnamefont {Brower}}, \bibinfo {author} {\bibfnamefont {S.}~\bibnamefont {Chandrasekharan}},\ and\ \bibinfo {author} {\bibfnamefont {U.-J.}\ \bibnamefont {Wiese}},\ }\href {https://doi.org/10.1016/S0378-4371(98)00325-2} {\bibfield  {journal} {\bibinfo  {journal} {Physica A}\ }\textbf {\bibinfo {volume} {261}},\ \bibinfo {pages} {520} (\bibinfo {year} {1998})}\BibitemShut {NoStop}%
\bibitem [{\citenamefont {Alvarez}\ and\ \citenamefont {Gros}(2000)}]{AG2000}%
  \BibitemOpen
  \bibfield  {author} {\bibinfo {author} {\bibfnamefont {J.~V.}\ \bibnamefont {Alvarez}}\ and\ \bibinfo {author} {\bibfnamefont {C.}~\bibnamefont {Gros}},\ }\href {https://doi.org/10.1007/s100510051167} {\bibfield  {journal} {\bibinfo  {journal} {Eur. Phys. J. B}\ }\textbf {\bibinfo {volume} {15}},\ \bibinfo {pages} {641} (\bibinfo {year} {2000})}\BibitemShut {NoStop}%
\bibitem [{\citenamefont {Flynn}\ \emph {et~al.}(2026)\citenamefont {Flynn}, \citenamefont {Iaizzi}, \citenamefont {Yang}, \citenamefont {Kao},\ and\ \citenamefont {Sandvik}}]{FlynnEtAl2026TimeSliced}%
  \BibitemOpen
  \bibfield  {author} {\bibinfo {author} {\bibfnamefont {R.}~\bibnamefont {Flynn}}, \bibinfo {author} {\bibfnamefont {A.}~\bibnamefont {Iaizzi}}, \bibinfo {author} {\bibfnamefont {S.}~\bibnamefont {Yang}}, \bibinfo {author} {\bibfnamefont {Y.-J.}\ \bibnamefont {Kao}},\ and\ \bibinfo {author} {\bibfnamefont {A.~W.}\ \bibnamefont {Sandvik}},\ }\href {https://doi.org/10.48550/arXiv.2608.13477} {\bibinfo {title} {Imaginary-time correlations in time-sliced stochastic series expansion}} (\bibinfo {year} {2026}),\ \Eprint {https://arxiv.org/abs/2608.13477} {arXiv:2608.13477 [cond-mat.str-el]} \BibitemShut {NoStop}%
\bibitem [{\citenamefont {Sen}\ \emph {et~al.}(2015)\citenamefont {Sen}, \citenamefont {Suwa},\ and\ \citenamefont {Sandvik}}]{SenSuwaSandvik2015}%
  \BibitemOpen
  \bibfield  {author} {\bibinfo {author} {\bibfnamefont {A.}~\bibnamefont {Sen}}, \bibinfo {author} {\bibfnamefont {H.}~\bibnamefont {Suwa}},\ and\ \bibinfo {author} {\bibfnamefont {A.~W.}\ \bibnamefont {Sandvik}},\ }\href {https://doi.org/10.1103/PhysRevB.92.195145} {\bibfield  {journal} {\bibinfo  {journal} {Phys. Rev. B}\ }\textbf {\bibinfo {volume} {92}},\ \bibinfo {pages} {195145} (\bibinfo {year} {2015})}\BibitemShut {NoStop}%
\bibitem [{\citenamefont {Todo}\ and\ \citenamefont {Kato}(2001)}]{TodoKato2001}%
  \BibitemOpen
  \bibfield  {author} {\bibinfo {author} {\bibfnamefont {S.}~\bibnamefont {Todo}}\ and\ \bibinfo {author} {\bibfnamefont {K.}~\bibnamefont {Kato}},\ }\href {https://doi.org/10.1103/PhysRevLett.87.047203} {\bibfield  {journal} {\bibinfo  {journal} {Phys. Rev. Lett.}\ }\textbf {\bibinfo {volume} {87}},\ \bibinfo {pages} {047203} (\bibinfo {year} {2001})}\BibitemShut {NoStop}%
\bibitem [{\citenamefont {Kaul}(2015)}]{Kaul2015}%
  \BibitemOpen
  \bibfield  {author} {\bibinfo {author} {\bibfnamefont {R.~K.}\ \bibnamefont {Kaul}},\ }\href {https://doi.org/10.1103/PhysRevB.91.054413} {\bibfield  {journal} {\bibinfo  {journal} {Phys. Rev. B}\ }\textbf {\bibinfo {volume} {91}},\ \bibinfo {pages} {054413} (\bibinfo {year} {2015})}\BibitemShut {NoStop}%
\bibitem [{\citenamefont {Sylju{\aa}sen}\ and\ \citenamefont {Sandvik}(2002)}]{SyljuasenSandvik2002}%
  \BibitemOpen
  \bibfield  {author} {\bibinfo {author} {\bibfnamefont {O.~F.}\ \bibnamefont {Sylju{\aa}sen}}\ and\ \bibinfo {author} {\bibfnamefont {A.~W.}\ \bibnamefont {Sandvik}},\ }\href {https://doi.org/10.1103/PhysRevE.66.046701} {\bibfield  {journal} {\bibinfo  {journal} {Phys. Rev. E}\ }\textbf {\bibinfo {volume} {66}},\ \bibinfo {pages} {046701} (\bibinfo {year} {2002})}\BibitemShut {NoStop}%
\bibitem [{\citenamefont {Sandvik}(2019)}]{Sandvik2019SSE}%
  \BibitemOpen
  \bibfield  {author} {\bibinfo {author} {\bibfnamefont {A.~W.}\ \bibnamefont {Sandvik}},\ }in\ \href {https://www.cond-mat.de/events/correl19/manuscripts/sandvik.pdf} {\emph {\bibinfo {booktitle} {Many-Body Methods for Real Materials}}},\ \bibinfo {series} {Modeling and Simulation}, Vol.~\bibinfo {volume} {9},\ \bibinfo {editor} {edited by\ \bibinfo {editor} {\bibfnamefont {E.}~\bibnamefont {Pavarini}}, \bibinfo {editor} {\bibfnamefont {E.}~\bibnamefont {Koch}},\ and\ \bibinfo {editor} {\bibfnamefont {S.}~\bibnamefont {Zhang}}}\ (\bibinfo  {publisher} {Forschungszentrum J{\"u}lich},\ \bibinfo {year} {2019})\ Chap.~\bibinfo {chapter} {16}, pp.\ \bibinfo {pages} {16.1--16.32},\ \Eprint {https://arxiv.org/abs/1909.10591} {arXiv:1909.10591 [cond-mat.str-el]} \BibitemShut {NoStop}%
\bibitem [{\citenamefont {Furukawa}\ \emph {et~al.}(2009)\citenamefont {Furukawa}, \citenamefont {Pasquier},\ and\ \citenamefont {Shiraishi}}]{FurukawaPasquierShiraishi2009}%
  \BibitemOpen
  \bibfield  {author} {\bibinfo {author} {\bibfnamefont {S.}~\bibnamefont {Furukawa}}, \bibinfo {author} {\bibfnamefont {V.}~\bibnamefont {Pasquier}},\ and\ \bibinfo {author} {\bibfnamefont {J.}~\bibnamefont {Shiraishi}},\ }\href {https://doi.org/10.1103/PhysRevLett.102.170602} {\bibfield  {journal} {\bibinfo  {journal} {Phys. Rev. Lett.}\ }\textbf {\bibinfo {volume} {102}},\ \bibinfo {pages} {170602} (\bibinfo {year} {2009})}\BibitemShut {NoStop}%
\bibitem [{\citenamefont {Calabrese}\ \emph {et~al.}(2009)\citenamefont {Calabrese}, \citenamefont {Cardy},\ and\ \citenamefont {Tonni}}]{CalabreseCardyTonni2009}%
  \BibitemOpen
  \bibfield  {author} {\bibinfo {author} {\bibfnamefont {P.}~\bibnamefont {Calabrese}}, \bibinfo {author} {\bibfnamefont {J.}~\bibnamefont {Cardy}},\ and\ \bibinfo {author} {\bibfnamefont {E.}~\bibnamefont {Tonni}},\ }\href {https://doi.org/10.1088/1742-5468/2009/11/P11001} {\bibfield  {journal} {\bibinfo  {journal} {J. Stat. Mech.}\ ,\ \bibinfo {pages} {P11001}} (\bibinfo {year} {2009})}\BibitemShut {NoStop}%
\bibitem [{\citenamefont {Calabrese}\ \emph {et~al.}(2011)\citenamefont {Calabrese}, \citenamefont {Cardy},\ and\ \citenamefont {Tonni}}]{CalabreseCardyTonni2011}%
  \BibitemOpen
  \bibfield  {author} {\bibinfo {author} {\bibfnamefont {P.}~\bibnamefont {Calabrese}}, \bibinfo {author} {\bibfnamefont {J.}~\bibnamefont {Cardy}},\ and\ \bibinfo {author} {\bibfnamefont {E.}~\bibnamefont {Tonni}},\ }\href {https://doi.org/10.1088/1742-5468/2011/01/P01021} {\bibfield  {journal} {\bibinfo  {journal} {J. Stat. Mech.}\ ,\ \bibinfo {pages} {P01021}} (\bibinfo {year} {2011})}\BibitemShut {NoStop}%
\bibitem [{\citenamefont {Sandvik}\ and\ \citenamefont {Scalapino}(1994)}]{SandvikScalapino1994}%
  \BibitemOpen
  \bibfield  {author} {\bibinfo {author} {\bibfnamefont {A.~W.}\ \bibnamefont {Sandvik}}\ and\ \bibinfo {author} {\bibfnamefont {D.~J.}\ \bibnamefont {Scalapino}},\ }\href {https://doi.org/10.1103/PhysRevLett.72.2777} {\bibfield  {journal} {\bibinfo  {journal} {Phys. Rev. Lett.}\ }\textbf {\bibinfo {volume} {72}},\ \bibinfo {pages} {2777} (\bibinfo {year} {1994})}\BibitemShut {NoStop}%
\bibitem [{\citenamefont {Wang}\ \emph {et~al.}(2006)\citenamefont {Wang}, \citenamefont {Beach},\ and\ \citenamefont {Sandvik}}]{WangBeachSandvik2006}%
  \BibitemOpen
  \bibfield  {author} {\bibinfo {author} {\bibfnamefont {L.}~\bibnamefont {Wang}}, \bibinfo {author} {\bibfnamefont {K.~S.~D.}\ \bibnamefont {Beach}},\ and\ \bibinfo {author} {\bibfnamefont {A.~W.}\ \bibnamefont {Sandvik}},\ }\href {https://doi.org/10.1103/PhysRevB.73.014431} {\bibfield  {journal} {\bibinfo  {journal} {Phys. Rev. B}\ }\textbf {\bibinfo {volume} {73}},\ \bibinfo {pages} {014431} (\bibinfo {year} {2006})}\BibitemShut {NoStop}%
\bibitem [{\citenamefont {Yan}\ and\ \citenamefont {Meng}(2023)}]{YanMeng2023}%
  \BibitemOpen
  \bibfield  {author} {\bibinfo {author} {\bibfnamefont {Z.}~\bibnamefont {Yan}}\ and\ \bibinfo {author} {\bibfnamefont {Z.~Y.}\ \bibnamefont {Meng}},\ }\href {https://doi.org/10.1038/s41467-023-37756-7} {\bibfield  {journal} {\bibinfo  {journal} {Nat. Commun.}\ }\textbf {\bibinfo {volume} {14}},\ \bibinfo {pages} {2360} (\bibinfo {year} {2023})}\BibitemShut {NoStop}%
\bibitem [{\citenamefont {Liu}\ \emph {et~al.}(2026)\citenamefont {Liu}, \citenamefont {Wang}, \citenamefont {Yao},\ and\ \citenamefont {Yan}}]{LiuEtAl2026Worldline}%
  \BibitemOpen
  \bibfield  {author} {\bibinfo {author} {\bibfnamefont {Z.}~\bibnamefont {Liu}}, \bibinfo {author} {\bibfnamefont {Z.}~\bibnamefont {Wang}}, \bibinfo {author} {\bibfnamefont {D.-X.}\ \bibnamefont {Yao}},\ and\ \bibinfo {author} {\bibfnamefont {Z.}~\bibnamefont {Yan}},\ }\href {https://doi.org/10.1103/69gq-s9j8} {\bibfield  {journal} {\bibinfo  {journal} {Phys. Rev. B}\ }\textbf {\bibinfo {volume} {113}},\ \bibinfo {pages} {144425} (\bibinfo {year} {2026})}\BibitemShut {NoStop}%
\bibitem [{\citenamefont {Senthil}\ \emph {et~al.}(2004)\citenamefont {Senthil}, \citenamefont {Vishwanath}, \citenamefont {Balents}, \citenamefont {Sachdev},\ and\ \citenamefont {Fisher}}]{SenthilEtAl2004}%
  \BibitemOpen
  \bibfield  {author} {\bibinfo {author} {\bibfnamefont {T.}~\bibnamefont {Senthil}}, \bibinfo {author} {\bibfnamefont {A.}~\bibnamefont {Vishwanath}}, \bibinfo {author} {\bibfnamefont {L.}~\bibnamefont {Balents}}, \bibinfo {author} {\bibfnamefont {S.}~\bibnamefont {Sachdev}},\ and\ \bibinfo {author} {\bibfnamefont {M.~P.~A.}\ \bibnamefont {Fisher}},\ }\href {https://doi.org/10.1126/science.1091806} {\bibfield  {journal} {\bibinfo  {journal} {Science}\ }\textbf {\bibinfo {volume} {303}},\ \bibinfo {pages} {1490} (\bibinfo {year} {2004})}\BibitemShut {NoStop}%
\bibitem [{\citenamefont {Sandvik}(2007)}]{Sandvik2007}%
  \BibitemOpen
  \bibfield  {author} {\bibinfo {author} {\bibfnamefont {A.~W.}\ \bibnamefont {Sandvik}},\ }\href {https://doi.org/10.1103/PhysRevLett.98.227202} {\bibfield  {journal} {\bibinfo  {journal} {Phys. Rev. Lett.}\ }\textbf {\bibinfo {volume} {98}},\ \bibinfo {pages} {227202} (\bibinfo {year} {2007})}\BibitemShut {NoStop}%
\bibitem [{\citenamefont {Verstraete}\ \emph {et~al.}(2008)\citenamefont {Verstraete}, \citenamefont {Murg},\ and\ \citenamefont {Cirac}}]{VerstraeteMurgCirac2008}%
  \BibitemOpen
  \bibfield  {author} {\bibinfo {author} {\bibfnamefont {F.}~\bibnamefont {Verstraete}}, \bibinfo {author} {\bibfnamefont {V.}~\bibnamefont {Murg}},\ and\ \bibinfo {author} {\bibfnamefont {J.~I.}\ \bibnamefont {Cirac}},\ }\href {https://doi.org/10.1080/14789940801912366} {\bibfield  {journal} {\bibinfo  {journal} {Adv. Phys.}\ }\textbf {\bibinfo {volume} {57}},\ \bibinfo {pages} {143} (\bibinfo {year} {2008})}\BibitemShut {NoStop}%
\bibitem [{\citenamefont {Carleo}\ and\ \citenamefont {Troyer}(2017)}]{CarleoTroyer2017}%
  \BibitemOpen
  \bibfield  {author} {\bibinfo {author} {\bibfnamefont {G.}~\bibnamefont {Carleo}}\ and\ \bibinfo {author} {\bibfnamefont {M.}~\bibnamefont {Troyer}},\ }\href {https://doi.org/10.1126/science.aag2302} {\bibfield  {journal} {\bibinfo  {journal} {Science}\ }\textbf {\bibinfo {volume} {355}},\ \bibinfo {pages} {602} (\bibinfo {year} {2017})}\BibitemShut {NoStop}%
\bibitem [{\citenamefont {{Beijing PARATERA Tech Co., Ltd.}}()}]{Paratera}%
  \BibitemOpen
  \bibfield  {author} {\bibinfo {author} {\bibnamefont {{Beijing PARATERA Tech Co., Ltd.}}},\ }\href@noop {} {\bibinfo {title} {{Paratera} cloud platform}},\ \bibinfo {howpublished} {\url{https://cloud.paratera.com}}\BibitemShut {NoStop}%
\bibitem [{\citenamefont {Affleck}\ \emph {et~al.}(1987)\citenamefont {Affleck}, \citenamefont {Kennedy}, \citenamefont {Lieb},\ and\ \citenamefont {Tasaki}}]{AffleckKennedyLiebTasaki1987}%
  \BibitemOpen
  \bibfield  {author} {\bibinfo {author} {\bibfnamefont {I.}~\bibnamefont {Affleck}}, \bibinfo {author} {\bibfnamefont {T.}~\bibnamefont {Kennedy}}, \bibinfo {author} {\bibfnamefont {E.~H.}\ \bibnamefont {Lieb}},\ and\ \bibinfo {author} {\bibfnamefont {H.}~\bibnamefont {Tasaki}},\ }\href {https://doi.org/10.1103/PhysRevLett.59.799} {\bibfield  {journal} {\bibinfo  {journal} {Phys. Rev. Lett.}\ }\textbf {\bibinfo {volume} {59}},\ \bibinfo {pages} {799} (\bibinfo {year} {1987})}\BibitemShut {NoStop}%
\end{thebibliography}%

\end{document}